\documentclass[aps,prl,twocolumn,superscriptaddress,longbibliography,nofootinbib]{revtex4-2}
\usepackage{amsmath,amssymb,bm}
\IfFileExists{dsfont.sty}{\usepackage{dsfont}\newcommand{\idm}{\mathds{1}}}{\newcommand{\idm}{\mathbf{1}}}
\usepackage{amsthm}
\newtheorem{theorem}{Theorem}\newtheorem{proposition}{Proposition}\newtheorem{corollary}{Corollary}\newtheorem{lemma}{Lemma}
\usepackage{graphicx}
\usepackage{xcolor}
\usepackage[colorlinks=true,linkcolor=blue,citecolor=blue,urlcolor=blue]{hyperref}

\newcommand{\Tr}{\operatorname{Tr}}
\newcommand{\avg}[1]{\langle #1\rangle}
\newcommand{\nus}{\nu_\star}
\newcommand{\F}{\mathcal{F}}

\newcommand{\PSD}{\succeq 0}
\newcommand{\gtimes}{\mathbin{\widehat{\otimes}}}
\newcommand{\Ftri}{\F_{\triangle}}

\newcommand{\Ch}{\mathcal{C}}
\newcommand{\ChM}{\mathcal{C}_{\rm M}}
\newcommand{\tightpar}{\looseness=-1\relax}

\begin{document}

\title{Fermion network entanglement and its Gaussian solution}

\author{William Witczak-Krempa}
\affiliation{D\'epartement de physique, Universit\'e de Montr\'eal, Montr\'eal (Qu\'ebec), H3C 3J7, Canada}
\affiliation{Centre de Recherches Math\'ematiques, Universit\'e de Montr\'eal, Montr\'eal (Qu\'ebec), H3C 3J7, Canada}
\affiliation{Institut Courtois, Universit\'e de Montr\'eal, Montr\'eal (Qu\'ebec), H2V 0B3, Canada}
\affiliation{Department of Physics, McGill University, Montr\'eal (Qu\'ebec), H3A 2T8, Canada}

\date{\today}

\begin{abstract}
Which states can be built from sources shared by subsets of parties? Fermions raise this question: their two-point correlations require entanglement. We extend network entanglement to fermions and decide it for Gaussian states: on any network, such a state can be built from arbitrary sources iff its network load, computed by a semidefinite program on its covariance, is at most 1. Topology quantizes the load of 3 sectors of band insulators: its infimum over finite Gaussian rearrangements is $5/4$ with a Chern number, 1 without. For interacting fermions, a hierarchy of higher correlators reveals what a Hubbard ring's covariance hides.
\end{abstract}

\maketitle

\emph{Introduction.}---Correlations $\langle c_i^\dagger c_j\rangle$ between two regions of a fermionic system require entanglement \cite{Banuls2007}: by parity superselection, local operations and classical communication cannot create them. Entangled states shared between regions, called sources, must supply them, and the multipartite question becomes how many regions a source must span. A many-body state can be genuinely multipartite entangled even when all its entanglement comes from bipartite sources. Network entanglement singles out the states that cannot be assembled from a network of sources, each shared by a subset of the parties, using local operations and shared randomness, without communication (LOSR) \cite{Navascues2020,Kraft2021,Luo2021,Hansenne2022,Tavakoli2022}. It is genuine network multipartite entanglement (GNME) when no sources shared by fewer parties suffice. In quantum matter GNME isolates collective entanglement from short-range correlations across interfaces, but beyond graph states \cite{Hansenne2022} it has so far only been bounded numerically, in clusters of a few spins \cite{LyuLauand2026}. Deciding GNME is hard: the sources may have any dimension and the local channels are unrestricted. Pure three-qubit states are classified \cite{Smith2025}, but no general exact test is known for mixed states, even of three qubits; witnesses \cite{Kraft2021}, covariance and semidefinite tests \cite{Aberg2020,Kela2020,Beigi2022,Hansenne2023,Xu2023} and inflation hierarchies \cite{Wolfe2019,Wolfe2021,Ligthart2023} give only necessary conditions at any finite order.

\begin{figure*}[t]
\centering
\includegraphics{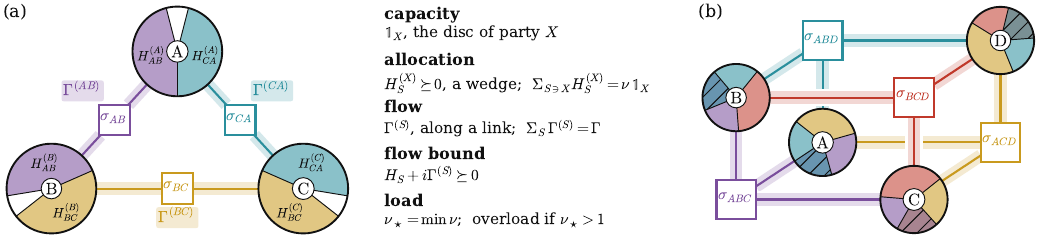}
\caption{Network-load program, Eq.~\eqref{eq:sdp}. Discs: parties; squares: sources; wedges: the allocations at the optimum (schematic). (a) Triangle, $\nus\le1$: the allocations fit (white: slack); the Gaussian state with this covariance is a network state (Theorem~\ref{thm:main}). (b) Four parties with a source on every triple, $\nus>1$: the allocations overlap (hatched); every state with this covariance is network entangled.}
\label{fig:flow}
\end{figure*}

Here we generalize network entanglement to fermions and decide it for free fermions, that is, for Gaussian states (Gibbs states of quadratic Hamiltonians) \cite{Bravyi2005}: to our knowledge, the first exact decision of network entanglement for mixed states beyond (anti)symmetric ones \cite{Hansenne2022}. Free fermions compose but do not mix: networks of Gaussian sources and channels yield Gaussian states, mixtures generally do not. Networks compose sources, whereas biseparable states mix over cuts: network entanglement is thus their natural multipartite entanglement, and two properties of fermions make it solvable. By parity superselection, odd operators have zero mean, so the covariance is the bare two-point function, linear in the state: classical mixing averages it, with no term from the means. Majorana anticommutation gives each party a fixed budget to split among its sources, and no source can correlate its parties beyond its allocation. Qubit and bosonic covariance criteria \cite{Aberg2020,Hansenne2023,DuBai2025} have neither. With these two facts a semidefinite program (SDP) of polynomial size characterizes the two-point functions of network states exactly (Theorem~\ref{thm:main}, Fig.~\ref{fig:flow}; compare the covariance decomposition \cite{Aberg2020,Kela2020,Beigi2022,Hansenne2023}). The networks are arbitrary: necessity holds for all sources and local channels, non-Gaussian ones included, and sufficiency is constructive. The SDP therefore decides network membership of Gaussian states, pure or mixed, on any network; on the triangle it is an eigenvalue problem that three modes decide (Theorem~\ref{thm:fluxcrit}). For non-Gaussian states it is a witness, sharpened by a hierarchy of higher correlators of odd operators (Theorem~\ref{thm:lift}), which reveals the network entanglement that the covariance of a Hubbard ring hides. The same framework gives the optimal covariance criterion for genuine multipartite entanglement (Theorem~\ref{thm:gme}).\tightpar

\begin{figure}[t]
\centering
\includegraphics[width=\columnwidth]{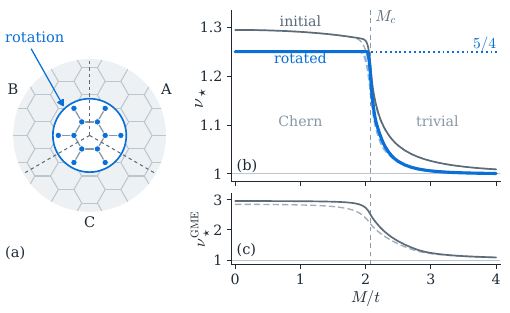}
\caption{Haldane model across its Chern transition: discs of 1776 (solid) and 396 (dashed) sites. (a) A Gaussian unitary, the rotation, acts on the 12 filled sites. (b) Network load, initial and rotated (lowest found); dotted: $\tfrac54$. (c) Initial biseparable load. Finite discs round the step.}
\label{fig:haldane}
\end{figure}

Sufficiently mixed Gaussian states are network states, with optimal thresholds (Corollary~\ref{thm:norm}): in a thermal one, every three regions form a network state once $k_BT\ge\varepsilon_{\max}/\ln4$, with $\varepsilon_{\max}$ the largest quasiparticle energy. Topology forces network entanglement: the Chern number follows from the product of correlations between three sectors around a point \cite{Kitaev2006}, and this product vanishes in every pure Gaussian state assembled from bipartite sources. A free-fermion Chern insulator is therefore network entangled, robustly: under every Gaussian unitary on finitely many sites the load of three sectors of large discs, the SDP optimum, stays above $\tfrac54$, its infimum in periodic models, against $1$ without a Chern number (Theorem~\ref{thm:quant}, Fig.~\ref{fig:haldane}).

\emph{Fermionic network states.}---Parity superselection alters what ``local'' means, so that already bipartite entanglement requires a dedicated definition \cite{Wiseman2003,Schuch2004a,Schuch2004b,Banuls2007,Friis2013,Benatti2014,Gigena2015,Shapourian2017,Ding2021,Szalay2021,Allen2026}. We construct the fermionic network notion from the standard one \cite{Navascues2020} and prove that fermionic networks reach states beyond qubit networks, while on triangle and ring networks the two notions coincide exactly for states commuting with all local parities (Theorem~\ref{thm:even}). Consider $N$ fermionic modes $c_j$, or $2N$ Majorana operators $\eta_{2j-1}=c_j+c_j^\dagger$, $\eta_{2j}=-i(c_j-c_j^\dagger)$, $\{\eta_i,\eta_j\}=2\delta_{ij}$, partitioned among parties $A,B,C$. \emph{Physical} states commute with the total parity $P=\prod_j(1-2c_j^\dagger c_j)$ (parity superselection) \cite{Wick1952,Banuls2007}. Operators that commute (anticommute) with $P$ are \emph{even} (\emph{odd}); odd operators of different parties anticommute. A \emph{local fermionic channel} at $X$ is a completely positive trace-preserving map $\mathcal E_X(\rho)=\sum_\mu K_\mu\rho K_\mu^\dagger$ from $X$'s input modes to its output modes whose Kraus operators have definite parity, $P^{\rm out}_XK_\mu P^{\rm in}_X=\pm K_\mu$ with $P_X$ the parity of $X$'s modes (\emph{parity covariance}), i.e.\ parity-conserving dynamics with local ancillas in physical states, and discarding \cite{Szalay2021,TibauVidal2021}. A \emph{fermionic source} on link $XY$ is a physical state $\sigma_{XY}$ of any number of modes, some delivered to $X$ and the rest to $Y$ (their \emph{shares}). We define a \emph{fermionic triangle-network state} as
\begin{equation}
\rho=\sum_\lambda p_\lambda\,\bigl(\mathcal E^\lambda_A\otimes\mathcal E^\lambda_B\otimes\mathcal E^\lambda_C\bigr)\bigl[\sigma^\lambda_{AB}\otimes\sigma^\lambda_{BC}\otimes\sigma^\lambda_{CA}\bigr],
\label{eq:net}
\end{equation}
with $p_\lambda$ shared classical randomness and all products taken in the common Fock space (Supplemental Material \cite{SM}, SM). We write $\Ftri$ for the trace-norm closure of the set of such states (finite protocols of any size) and say that $\rho$ has GNME, or is \emph{network entangled}, if $\rho\notin\Ftri$: entanglement that pairwise links cannot distribute. Henceforth network states and GNME are fermionic, unless called qubit.

More generally, a fermionic network is a hypergraph $\mathcal N=(V,\mathcal S)$: parties $V$ and a set $\mathcal S$ of subsets $S\subseteq V$, each carrying a source, a physical state on modes split among the parties of $S$. A party covered by no source receives its own source $\sigma_X$ on $S=\{X\}$. $\F_{\mathcal N}$ is the closure of the set of states $\sum_\lambda p_\lambda\bigl(\bigotimes_{X\in V}\mathcal E^\lambda_X\bigr)\bigl[\bigotimes_{S\in\mathcal S}\sigma^\lambda_S\bigr]$, each party applying one parity-covariant channel to all its shares: the network states of $\mathcal N$. Following Ref.~\cite{Navascues2020}, $\rho$ has \emph{$k$-party GNME} if $\rho\notin\F_{\mathcal N_k}$, where $k=|V|$ and $\mathcal N_k$ has a source on every $(k-1)$-subset of $V$; for $k=3$, the triangle (Fig.~\ref{fig:flow}: $k=3,4$).

$\F_{\mathcal N_k}$ contains every fermionic biseparable state, a mixture of products of physical states across bipartitions of the parties---a state separable across $A|BC$ is produced by the $BC$ source and a local preparation at $A$---so GNME implies fermionic genuine multipartite entanglement (GME) \cite{Allen2026}. GNME is strictly stronger:
\begin{equation}
|\Pi\rangle=\tfrac12\bigl(1+c_1^\dagger c_2^\dagger+c_2^\dagger c_3^\dagger+c_1^\dagger c_3^\dagger\bigr)|0\rangle,
\label{eq:dimer}
\end{equation}
one mode per party, is GME, yet belongs to $\Ftri$ (Theorems~\ref{thm:main}, \ref{thm:gme}). It has three Majorana dimers, one per link, $i\eta_3\eta_2{=}i\eta_5\eta_4{=}i\eta_6\eta_1{=}1$: each party builds its mode from one Majorana of each of its two shares.

\emph{Covariance criterion.}---Let $\rho$ be any physical state, Gaussian or not. Its Majorana covariance $\Gamma_{ij}=\avg{i\eta_i\eta_j}$ ($i\neq j$; $\Gamma_{ii}=0$) is real antisymmetric with $\|\Gamma\|_{\rm op}=\lambda_{\max}(i\Gamma)\le1$, linear in $\rho$, and the complete datum of a Gaussian state. For number-conserving states $\Gamma={\rm Re}\,Q\otimes i\sigma_y-{\rm Im}\,Q\otimes\idm_2$ with $Q_{ij}=2\avg{c_i^\dagger c_j}-\delta_{ij}$. For a network $\mathcal N=(V,\mathcal S)$ consider the SDP
\begin{align}
&\nus(\Gamma)=\min\;\nu\quad\text{s.t.}\quad \Gamma=\textstyle\sum_{S\in\mathcal S}\Gamma^{(S)},\nonumber\\
&\textstyle\sum_{S\ni X}H^{(X)}_{S}=\nu\,\idm_X\quad(X\in V),\quad H_S+i\Gamma^{(S)}\PSD.\label{eq:sdp}
\end{align}
The variables are $\nu$, one real antisymmetric $\Gamma^{(S)}$ per source, supported on the parties of $S$, and one real symmetric $H^{(X)}_S\PSD$ for each party $X$ of $S$, acting on the $m_X$ Majoranas of $X$; $\idm_X$ is their identity and $H_S=\bigoplus_{X\in S}H^{(X)}_S$ (Fig.~\ref{fig:flow}). It is an allocation problem. Each normalized Majorana combination of $X$ squares to one: this is the \emph{capacity} $\idm_X$ of the party, which it \emph{allocates} among its sources, $H^{(X)}_S$ being the part reserved for $S$, a matrix because it may depend on the Majorana combination. Source $S$ delivers a \emph{flow} $\Gamma^{(S)}$, the covariance it contributes. The \emph{flow bound} $H_S+i\Gamma^{(S)}\PSD$ is the condition $\idm+i\Gamma\PSD$ of a covariance, equivalent to $\|\Gamma\|_{\rm op}\le1$, with the allocation in place of the identity: a source correlates its parties no more than its allocation permits. The \emph{network load} $\nus$ is the smallest common rescaling of the capacities at which the sources carry $\Gamma$; above one, an \emph{overload} [Fig.~\ref{fig:flow}(b)].

\begin{theorem}[covariance network load]\label{thm:main}
For any network $\mathcal N$, $\Gamma$ is the covariance of a state in $\F_{\mathcal N}$ if and only if $\nus(\Gamma)\le1$, and then a network with Gaussian sources and Gaussian local channels realizes the Gaussian state of covariance $\Gamma$. Consequently: (i) a Gaussian state is in $\F_{\mathcal N}$ iff $\nus\le1$; (ii) for any state $\rho$, $\nus(\Gamma(\rho))>1$ certifies $\rho\notin\F_{\mathcal N}$ ($k$-party GNME if $\mathcal N=\mathcal N_k$); (iii) for finite $\nus$ the dual optimum $\Lambda$ gives a witness $\mathcal W=i\sum_{ij}\Lambda_{ij}\eta_i\eta_j$: $\avg{\mathcal W}\le1$ on $\F_{\mathcal N}$, $\avg{\mathcal W}_\rho=\nus$ (SM).
\end{theorem}

For Gaussian states the SDP is the final answer, $\nus=1$ included, and \emph{shared randomness is never needed}: sources with $m_X$ Majoranas per party suffice. For a non-Gaussian state the SDP is the sharpest covariance test: at $\nus\le1$ a network state has the same covariance [Fig.~\ref{fig:flow}(a)]. White noise, $\rho_p=(1-p)\rho+p\,\idm/2^N$, multiplies $\Gamma$, hence the load, by $1-p$ and generically makes a Gaussian state non-Gaussian: $\rho_p\notin\F_{\mathcal N}$ is certified for $p<p_c=1-1/\nus$ and undecided above.

\emph{Proof sketch} (triangle; general $\mathcal N$: SM). \emph{Sufficiency.} Enlarge the allocations until $\nu=1$. Give source $S$ a share of $m_X$ Majoranas $\xi^{(S)}_X$ for each of its parties and a covariance $C_S$ with $\Gamma^{(S)}=H_S^{1/2}C_SH_S^{1/2}$, which the flow bound provides. Parties combine their shares linearly, $\eta_X=\sum_{S\ni X}(H^{(X)}_S)^{1/2}\xi^{(S)}_X$. The rows are orthonormal because the allocations sum to $\idm_X$, so the map extends to a Gaussian unitary, and after discarding the extra modes the output covariance is $\Gamma$. \emph{Necessity.} Dilate the channels to parity-preserving unitaries and pull the output Majoranas back: $\tilde\eta_a=U_A^\dagger\eta_aU_A$ ($a\in A$) are odd with $\{\tilde\eta_a,\tilde\eta_{a'}\}=2\delta_{aa'}$. Split $\tilde\eta_a$ into the parts odd on the $AB$ and on the $CA$ share. Odd operators have zero mean in physical states, so $\avg{\tilde\eta_a\tilde\eta_b}$ ($b\in B$) comes only from the $AB$ source, and the Gram matrices of the parts give the flow bounds, with allocations summing to $\idm_X$ because $\{\tilde\eta_a,\tilde\eta_{a'}\}=2\delta_{aa'}$. Mixing preserves feasibility, by convexity. $\square$

We define the \emph{overload} $E=\max(0,\nus-1)$, non-increasing under Gaussian local channels and under mixing: a Gaussian-LOSR monotone (SM). Pure Gaussian network states are classified on every network. A pure Gaussian state is a network state iff, up to local Gaussian unitaries, its covariance is a direct sum of pure blocks, each within one source, like the dimers of $|\Pi\rangle$ (SM).

Mixing removes network entanglement, and the operator norm of the covariance tells how much mixing suffices. Adding the flow bounds gives $\nus\ge\|\Gamma\|_{\rm op}$, and conversely (End Matter), on $\mathcal N_k$ with $k\ge3$,
\begin{equation}
\|\Gamma\|_{\rm op}\le\nus(\Gamma)\le\|\Gamma\|_{\rm op}/a_k,\quad a_3=\tfrac35,\ \ a_{k\ge4}=\tfrac{k-2}{k-1}.
\label{eq:norm}
\end{equation}
\begin{corollary}[norm criterion]\label{thm:norm}
A Gaussian state with $\|\Gamma\|_{\rm op}\le a_k$ is a network state of $\mathcal N_k$, whichever modes the parties hold; so is the Gibbs state of a quadratic Hamiltonian $\mathcal H-\mu\hat N$ on the whole Fock space at $k_BT\ge\varepsilon_{\max}/\ln\frac{1+a_k}{1-a_k}$, i.e.\ $\varepsilon_{\max}/\ln4$ for $k=3$, $\varepsilon_{\max}/\ln(2k-3)$ beyond. Thresholds are optimal.
\end{corollary}

For three parties a simple maximization replaces the SDP.
\begin{theorem}[flux criterion]\label{thm:fluxcrit}
On the triangle,
\begin{equation}
\nus(\Gamma)=\max_\theta\,\bigl\|\Gamma^{[\theta]}\bigr\|_{\rm op},
\label{eq:fluxcrit}
\end{equation}
where $\Gamma^{[\theta]}$ is $\Gamma$ with its blocks $(C,A)$, $(A,C)$ multiplied by $e^{\pm i\theta}$: a flux through the triangle.
\end{theorem}
Thus $\nus\le1$ iff the physicality condition $\idm+i\Gamma^{[\theta]}\PSD$ survives every flux: link sources supply no coherence around the loop (End Matter). On longer rings it holds when non-neighbors share no covariance (SM).
On the triangle three modes, one per party, carry the whole load: a Gaussian state is network entangled iff these three modes are (SM). For a number-conserving state they come from the eigenvector that attains Eq.~\eqref{eq:fluxcrit}, a single-particle wavefunction: each party's mode is the part of that wavefunction on its own sites.

\emph{Genuine multipartite entanglement.}---Fermionic biseparability \cite{Banuls2007,Parez2026,Allen2026} has an optimal covariance criterion of the same kind.
\begin{theorem}[covariance criterion for GME]\label{thm:gme}
$\Gamma$ is the covariance of a fermionic biseparable state iff
\begin{equation}
\nus^{\rm GME}(\Gamma)=\min\Bigl\{\textstyle\sum_c\|\Gamma^{(c)}\|_{\rm op}:\ \Gamma=\textstyle\sum_c\Gamma^{(c)}\Bigr\}\le1,
\label{eq:gme}
\end{equation}
the minimum over real antisymmetric $\Gamma^{(c)}$, one per cut $c$, without entries across it. For a pure Gaussian state, $\nus^{\rm GME}\le1$ iff the state is biseparable.
\end{theorem}
\noindent The \emph{biseparable load} $\nus^{\rm GME}$ is an SDP (proof idea: End Matter). Since $\nus^{\rm GME}\ge\nus$ on $\mathcal N_k$, $\nus>1$ certifies GNME and GME. A mixed Gaussian state with $\nus^{\rm GME}\le1$ can be GME (SM), the biseparable states with its covariance being then non-Gaussian. For free fermions the covariance programs thus decide network entanglement, pure or mixed, and certify GME.

\emph{Topology forces network entanglement.}---Write $\Gamma_{XY}$ for the block of $\Gamma$ between parties $X$ and $Y$. For the infinite plane divided into three sectors, $A,B,C$ counterclockwise, the Chern number of a two-dimensional insulator is $\Ch=-\tfrac{3\pi}2\Tr(\Gamma_{AB}\Gamma_{BC}\Gamma_{CA})$ \cite{Kitaev2006}. In a pure Gaussian triangle-network state $\Gamma_{AB}\Gamma_{BC}=0$, because its pure blocks (above) split the Majoranas of $B$ between its two links. The ground state of a Chern insulator is therefore network entangled across the three sectors (cf.\ Markov gap \cite{Zou2021,Siva2022,Liu2022} and modular commutator \cite{Kim2022}). A disc has a mixed state and a non-universal load: a trivial insulator can reach $\tfrac53$ (SM).
\begin{theorem}[topological quantization]\label{thm:quant}
In a free-fermion Chern insulator or chiral superconductor, after any Gaussian unitary on finitely many sites, three sectors of every large enough disc around their junction have load above $\tfrac54$. For periodic insulators the infimum of this large-disc load over such unitaries is $\tfrac54$, and $1$ without a Chern number (precise form: End Matter).
\end{theorem}
\noindent Topology thus protects network entanglement against these joint unitaries: none maps a network state to a Chern insulator, and large discs remain network entangled up to $20\%$ white noise. The bound follows from Theorem~\ref{thm:fluxcrit}: the Chern number counts the eigenvalues of $i\Gamma^{[\theta]}$ that cross zero as the flux winds, and a zero mode at one flux forces a norm of at least $\tfrac54$ at another (End Matter).

We illustrate this with spinless fermions at half filling in the Haldane model \cite{Haldane1988,Semenoff1984}, $\mathcal H=-t\sum_{\langle ij\rangle}c_i^\dagger c_j-t_2\sum_{\langle\langle ij\rangle\rangle}e^{is_{ij}\varphi}c_i^\dagger c_j+M\sum_i\zeta_ic_i^\dagger c_i$ (signs $s_{ij},\zeta_i$: SM); at $t_2=0.4t$, $\varphi=\pi/2$ the ground state is a Chern insulator for $|M|<M_c=3\sqrt3\,t_2$ and trivial beyond. The region is a disc of $N$ sites, split into three $120^\circ$ sectors (Fig.~\ref{fig:haldane}); its state is Gaussian, with the covariance of the infinite system, so Theorem~\ref{thm:main} decides (numerics: SM).

Both loads increase with the disc and are bounded, hence converge (Proposition~\ref{prop:mono}, End Matter). Gaussian unitaries on 12 sites at the junction, found numerically, lower the network load to a plateau at $1.2505$ in the Chern phase and towards one beyond (Fig.~\ref{fig:haldane}); the biseparable load drops by less than $4\%$ (SM). At $M=0$ the hexagon is already network entangled, hence every larger disc; graphene ($t_2=0$) requires a larger one (End Matter). At $M=0$ and half filling, every three regions form a network state at $k_BT\ge2.2t$.

\emph{Fermions and qubits.}---Fermionic networks reach states beyond qubit networks (for correlations in hidden topologies, see \cite{MoradiKalarde2026}). Under the party-ordered Jordan--Wigner map $J$ the network state $|\Pi\rangle$ becomes the GHZ state $(|{+}{+}{+}\rangle+|{-}{-}{-}\rangle)/\sqrt2$, which is qubit network entangled \cite{Navascues2020}. No operation is added: locality itself differs. The $AB$ and $BC$ dimers of $|\Pi\rangle$ become $X_1X_2$ and $X_2X_3$, but the $CA$ dimer becomes $-Y_1Z_2Y_3$: its Jordan--Wigner string crosses $B$, and this two-party fermionic source acts on three qubits. On triangle and ring networks the two notions differ only through correlations between odd operators of different parties, such as $\langle c_i^\dagger c_j\rangle$: for states that commute with all local parities, which have none, they coincide exactly (Theorem~\ref{thm:even}, End Matter). Our certificates rest on these correlations.

\begin{table}[t]
\caption{Largest white noise $p_c$ below which the covariance certifies $k$-party GNME (Theorem~\ref{thm:main}) and GME (Theorem~\ref{thm:gme}) of $\rho_p=(1-p)\rho+p\,\idm/2^N$; after an arrow, the value reached with the cubic odd monomials (Theorem~\ref{thm:lift}, Proposition~\ref{prop:bilift}) where it is larger. Hubbard: the ring of Example~(b) (SM).}
\label{tab:cmp}
\begin{ruledtabular}
\begin{tabular}{lcccc}
 & \multicolumn{2}{c}{$k=3$} & \multicolumn{2}{c}{$k=4$}\\
 & GNME & GME & GNME & GME\\
\hline
$|W_k\rangle$ & $2/5$ & $1/2$ & $1/5$ & $1/3$\\
Hubbard & $0\,{\to}\,0.097$ & $0.36\,{\to}\,0.47$ & $0\,{\to}\,0.007$ & $0.05\,{\to}\,0.21$\\
\end{tabular}
\end{ruledtabular}
\end{table}

\emph{Beyond the covariance.}---For a non-Gaussian state the covariance is the first witness. The network and biseparable programs extend to any odd operators of the parties: their means still vanish, and their Gram matrix replaces $\idm-i\Gamma$, that of the Majoranas.
\begin{theorem}[odd lift]\label{thm:lift}
Let $O_\mu$ be Hermitian odd operators, each of one party, and $T_{\mu\nu}=\avg{O_\mu O_\nu}$, $T=G+iK$ ($G,K$ real). If $\rho\in\F_{\mathcal N}$, Eq.~\eqref{eq:sdp} is feasible at $\nu=1$ with $\idm_X\to G_X$, the block of $G$ of party $X$, and $\Gamma\to-K$. On the triangle this test is $T^{[\theta]}\PSD$ at every flux $\theta$ (Theorem~\ref{thm:fluxcrit}).
\end{theorem}
Theorem~\ref{thm:lift} with the odd monomials is a hierarchy of tests: failing one certifies $\rho\notin\F_{\mathcal N}$. At level $d=1,3,5,\dots$ each party contributes every product of an odd number $j\le d$ of its Majoranas, $O=i^{j(j-1)/2}\eta_{a_1}\cdots\eta_{a_j}$ with $a_1<\dots<a_j$, Hermitian and of unit square. The entries of $T$ are correlators of at most $2d$ Majoranas. Level~1 is the Majoranas: $G=\idm$, $K=-\Gamma$, and the test is the necessity half of Theorem~\ref{thm:main}, with the same proof. Any family of single-party odd operators is a test, never weakened by adding operators; the last level, all $2^{m_X-1}$ odd monomials of each party, is the strongest (proofs: SM). The biseparable program lifts in the same way, to certificates of GME (Proposition~\ref{prop:bilift}, End Matter).

The hierarchy reaches beyond two-point functions. With single-mode parties the covariance is already the last level; with more modes the cubic lift (level~3) sees beyond the covariance (Table~\ref{tab:cmp}; random states: SM). A local non-Gaussian unitary can erase all covariance between the parties of a network-entangled state, whereas the last level is invariant under local unitaries. Between parties the lift reads correlators of two odd operators: a qubit-encoded GHZ state (End Matter), where they all vanish, passes every level (SM).

\emph{Examples.}---(a) \emph{One fermion delocalized over $k$ parties}, $|W_k\rangle=k^{-1/2}\sum_jc_j^\dagger|0\rangle$, has load $1+2/[k(k-2)]$ on $\mathcal N_k$ (SM) and is network entangled. (b) \emph{The Hubbard ring} \cite{Hubbard1963,LiebWu1968}, $H=-t\sum_{j\sigma}(c^\dagger_{j\sigma}c_{j+1,\sigma}+{\rm h.c.})+U\sum_jn_{j\uparrow}n_{j\downarrow}$, with 12 sites (antiperiodic) at $U=4t$, cut into $k$ equal arcs. At half filling the covariance is that of a network state, $\nus=0.83$ at both $k$, yet the cubic lift certifies network entanglement (Table~\ref{tab:cmp}), and the last level withstands $68\%$ of white noise (three arcs; SM).

\emph{Outlook.}---Fermionic two-point functions thus raise the network question by themselves and settle it through an SDP of polynomial size, which on any network decides network entanglement for Gaussian states and certifies it for all others, where the lift sharpens the certificate. This program opens the door to numerous applications, ranging from Gibbs states of lattice Hamiltonians, free or interacting, to nonequilibrium systems and quantum simulators. Ultracold fermions realize the Haldane model \cite{Jotzu2014}, and Bloch-state tomography of a filled band \cite{Flaschner2016,Tarnowski2019} yields the covariance of any region. One such atom delocalized over three tweezers \cite{Bergschneider2019,Becher2020} is network entangled once its fringe visibilities exceed $\tfrac12$ (SM), whatever the partial loss. Wherever fermionic correlators are computed or measured, multipartite entanglement is now within reach.

\begin{acknowledgments}
This research was supported by a grant from the Fondation Courtois, a Chair of the Institut Courtois, a Discovery Grant from NSERC, and a Canada Research Chair. The author benefits from his affiliation with the RQMP (\url{https://doi.org/10.69777/309032}). Part of this work was done at McGill University during the author's sabbatical. The author conceived the project and its central ideas. The AI models Claude (Anthropic; Fable 5.1 and 5.2) and GPT Astra (OpenAI) were used, under the author's direction, to assist with derivations and proofs and with their cross-checking, to write numerical code, and to help draft the proofs and revise the text. The author independently checked all results obtained with this assistance and takes full responsibility for the content.
\end{acknowledgments}

\bibliography{refs_flow}

\bigskip
\begin{center}\textbf{End Matter}\end{center}

\emph{Proof idea of Theorem~\ref{thm:fluxcrit}.}---\emph{Lower bound.} In the proof of Theorem~\ref{thm:main} each pulled-back Majorana is a sum of two parts, each odd on one share of its party, and parts on different sources have vanishing correlators, the sources being physical. A phase $e^{-i\theta}$ on the parts of $C$ on the source $CA$ therefore turns the Gram matrix $\idm-i\Gamma$ into another Gram matrix, $\idm-i\Gamma^{[\theta]}$: network covariances have $\|\Gamma^{[\theta]}\|_{\rm op}\le1$, and $\nus\ge\max_\theta\|\Gamma^{[\theta]}\|_{\rm op}$ by homogeneity. The argument holds for any odd operators (Theorem~\ref{thm:lift}); one odd operator $b_X$ per party then obeys $\sum_{X<Y}|\avg{b_X^\dagger b_Y}|\le\tfrac12\sum_X\avg{b_X^\dagger b_X}$ (SM). \emph{Upper bound.} The dual of Eq.~\eqref{eq:sdp} maximizes $\Tr(Z\,i\Gamma)$ over Hermitian $Z$ of unit trace whose two-party blocks are positive semidefinite: $Z_{XX}=a_Xa_X^\dagger$ and $Z_{XY}=a_XV_{XY}a_Y^\dagger$ with contractions $V_{XY}$, which may be taken unitary. A change of the $a_X$ removes them but for their product $\Phi$ around the triangle, the holonomy, and the eigenvectors of $\Phi$, with eigenvalues $e^{i\theta_j}$, give $Z=\sum_j(z_jz_j^\dagger)^{[\theta_j]}$, so that $\Tr(Z\,i\Gamma)\le\max_\theta\lambda_{\max}(i\Gamma^{[\theta]})=\max_\theta\|\Gamma^{[\theta]}\|_{\rm op}$ (SM).

\emph{Genuine multipartite entanglement.}---The overload $\max(0,\nus^{\rm GME}-1)$ is, like $E$, non-increasing under Gaussian local channels and under mixing (SM). \emph{Proof idea of Theorem~\ref{thm:gme}.} A state $\rho_c$ separable across the cut $c$ has a covariance $\Gamma_c$ without entries across $c$, odd operators having zero mean on each side, and $\|\Gamma_c\|_{\rm op}\le1$. A biseparable state $\sum_cw_c\rho_c$ has $\Gamma=\sum_cw_c\Gamma_c$, so $\Gamma^{(c)}=w_c\Gamma_c$ gives $\sum_c\|\Gamma^{(c)}\|_{\rm op}\le1$. Conversely, let $w_c=\|\Gamma^{(c)}\|_{\rm op}$ and let $\rho_c$ be the product across $c$ of the two Gaussian states whose covariances are the diagonal blocks of $\Gamma^{(c)}/w_c$. The mixture $\sum_cw_c\rho_c$, completed by a state of zero covariance if $\sum_cw_c<1$, is biseparable and has covariance $\Gamma$. A pure $\Gamma$ is an extreme point of the unit ball of $\|\cdot\|_{\rm op}$, so with $\nus^{\rm GME}\le1$ every $\Gamma^{(c)}$ is a multiple of $\Gamma$: $\Gamma$ has no entries across some cut, and its Gaussian state is a product across it (SM).
\begin{proposition}[biseparable lift]\label{prop:bilift}
With $O_\mu$ and $T$ as in Theorem~\ref{thm:lift}, if $\rho$ is biseparable then $T=\sum_cw_cM^{(c)}$ with probabilities $w_c$ and $M^{(c)}_{\mu\nu}=\Tr(\rho_cO_\mu O_\nu)$ for a state $\rho_c$ separable across the cut $c$: $M^{(c)}\PSD$, and $M^{(c)}_{\mu\nu}=0$ for $O_\mu$, $O_\nu$ on opposite sides of $c$.
\end{proposition}
\noindent Failing this test certifies GME. It is an SDP relaxation, and with the odd monomials a hierarchy; at level~1 it is the necessity half of Theorem~\ref{thm:gme}, with the same proof (SM).

\emph{The loads are norms.}---The programs \eqref{eq:sdp} and \eqref{eq:gme} are homogeneous and convex in $\Gamma$: on $\mathcal N_k$, $\nus$ and $\nus^{\rm GME}$ are norms, whose unit balls are the covariances of network and of biseparable states (Theorems~\ref{thm:main}, \ref{thm:gme}), inside that of $\|\cdot\|_{\rm op}$. \emph{Proof of Eq.~\eqref{eq:norm}} (SM). Adding the flow bounds of a feasible point gives $\nu\,\idm+i\Gamma\PSD$, the lower bound. On the triangle an explicit allocation carries every $\Gamma$ with $\|\Gamma\|_{\rm op}=1$ at $\nu=\tfrac53$, and $|W_3\rangle$ attains this value [Example~(a)]. For $k\ge4$ equal allocations $H_S=\idm/(k-2)$ suffice, by an inequality between trace norms proved with the Powers--St{\o}rmer inequality \cite{Powers1970}. \emph{Optimality}: for every $k\ge4$ there are pure states that attain the bound (SM); the simplest, two fermions on a tetrahedron with imaginary hoppings, has $\nus=\tfrac32$, the largest load on $\mathcal N_4$ of any state. At white noise $p\ge1-a_k$ every state has the covariance of a network state. \emph{Purity and temperature}: $\|\Gamma\|_{\rm op}=\max_j|1-2n_j|$ over the occupations $n_j$ of the modes that diagonalize a Gaussian state. With particle-number conservation they are the eigenvalues of the matrix $\avg{c_i^\dagger c_j}$, confined by the criterion to $[\tfrac{1-a_k}2,\tfrac{1+a_k}2]$ ($[\tfrac15,\tfrac45]$ on the triangle). In the Gibbs state of a quadratic $\mathcal H-\mu\hat N$ on the whole Fock space (grand canonical) $|1-2n_j|=\tanh(\varepsilon_j/2k_BT)$, with $\varepsilon_j\ge0$ its quasiparticle energies (SM), and regions have blocks of $\Gamma$ as covariances: hence the temperature bound, for any $k$ finite regions of any size, shape and position, in a finite or an infinite system, with or without a gap: above it there is no $k$-party network entanglement at any scale; a state of fixed particle number or of fixed parity, in general not Gaussian, can violate it (SM). It is optimal: a pure $\Gamma$ is the ground state of a quadratic Hamiltonian whose quasiparticle energies all equal $\varepsilon$, with thermal covariance $\tanh(\varepsilon/2k_BT)\,\Gamma$. The example of $|W_3\rangle$ and the protection of an overload by a gap are in the SM.

\emph{Thermodynamic limit.}---When a party discards modes, in any basis of its Majoranas, $\Gamma$ loses their rows and columns, whatever the state.
\begin{proposition}[monotonicity]\label{prop:mono}
For every state, Gaussian or not, neither load increases when parties discard modes. On the triangle $\nus\le\tfrac53$ and $\nus\le\nus^{\rm GME}\le3$: on nested regions both loads are non-decreasing and bounded, hence converge, and an overload on one region persists on all larger ones.
\end{proposition}
\noindent\emph{Proof.} The party-local projector that deletes these rows and columns, applied to a feasible point of \eqref{eq:sdp} or of \eqref{eq:gme}, keeps it feasible at no larger value. Eq.~\eqref{eq:norm} with $\|\Gamma\|_{\rm op}\le1$ gives $\nus\le\tfrac53$; $\nus\le\nus^{\rm GME}$ holds on every $\mathcal N_k$, and $\nus^{\rm GME}\le3$ is shown in the SM. $\square$ Discarding modes is a Gaussian local channel, so the persistence of an overload is also the monotonicity of $E$; the loads themselves, when below one, can be raised by other Gaussian channels, not by this one. For the Haldane model at $M=0$ this gives a computer-assisted proof that every disc containing the hexagon is network entangled: the hexagon of the infinite lattice has $\nus\ge1.2157$. Keeping one orbital in each sector leaves three modes whose load is bounded below in closed form, and the covariance is enclosed to $3\times10^{-15}$ by interval arithmetic and the analyticity of the band projector (SM). For graphene ($t_2=M=0$) the hexagon is a network state ($\nus=0.928$), although GME ($\nus^{\rm GME}=1.575$), and the disc of 24 sites is network entangled ($\nus=1.115$), hence every larger one (SM).

\emph{Topological quantization: precise form of Theorem~\ref{thm:quant}.}---Let $|\psi\rangle$ be the ground state of a gapped, local quadratic Hamiltonian on a two-dimensional lattice, number conserving or not, whose Majorana spectral projector has Chern number $\ChM$ \cite{Kitaev2006} ($\ChM=2\Ch$ for an insulator of Chern number $\Ch$; odd values occur in chiral superconductors). Cut the plane into three sectors that meet at the junction $O$, their apex. For a Gaussian unitary $W$ acting on finitely many sites, let $\nu_\infty(W)$ be the limit, as $R\to\infty$, of the load $\nus$ of the three sectors of the disc of radius $R$ centered at $O$ in the state $W|\psi\rangle$. The limit exists by Proposition~\ref{prop:mono}. If $\ChM\neq0$, then $\nu_\infty(W)>\tfrac54$ for every $W$. If the Hamiltonian is periodic and number conserving, then
\begin{equation}
\inf_W\nu_\infty(W)=\begin{cases}\tfrac54&\text{if }\Ch\neq0,\\[2pt]1&\text{if }\Ch=0.\end{cases}
\label{eq:quant}
\end{equation}
What survives every finite Gaussian rearrangement is universal: $1$ or $\tfrac54$, for every model, every nonzero Chern number and all opening angles. With a Chern number and for every $W$, each large enough disc therefore remains network entangled under white noise of any fraction $p\le\tfrac15$ (Theorem~\ref{thm:main}). A stable form of the identity $\Gamma_{AB}\Gamma_{BC}=0$ for mixed states, with an explicit radius for discs, is in the SM.

\noindent\emph{Proof idea} (SM). \emph{Floor} (Theorem~\ref{thm:fluxcrit}). On the plane, with the flux spread evenly over the three links, $(i\Gamma^{[\theta]})^2-\idm$ is trace class, because the state is pure and the gap confines this operator to the junction; it depends on the flux through two fixed operators, and Kitaev's sum counts the eigenvalues of $i\Gamma^{[\theta]}$ that cross zero while $\theta$ advances by $2\pi$: their net number is $\pm\ChM$. At a crossing $i\Gamma^{[\theta_0]}v=0$ with $\|v\|=1$, and, in this gauge, with $\delta=(\theta-\theta_0)/3$ and $c_x=\cos x$,
\begin{equation}
\|\Gamma^{[\theta]}v\|^2=1-\frac{2c_{2\delta}-c_\delta+c_{2\delta+\theta_0}-2c_{\delta+\theta_0}}{1-c_{\theta_0}}.
\label{eq:floorEM}
\end{equation}
At $\cos\delta=-\tfrac14$ and $\sin\delta\sin\theta_0\le0$ this is at least $1+(12+3\cos\theta_0)/[8(1-\cos\theta_0)]\ge\tfrac{25}{16}$, with equality only at half flux, $\theta_0=\pi$. Equality would force as many upward as downward crossings. A Gaussian unitary on finitely many sites preserves the trace-class property and the count. \emph{Value.} For an insulator the load depends on the state only through $\mathcal B=PgP$, the compression by the projector $P$ on the occupied states of the unitary $g$ equal to $1$, $e^{2\pi i/3}$, $e^{4\pi i/3}$ on the three sectors. Far from the apex $\mathcal B$ is normal, with spectrum on the perimeter of the triangle with these vertices, up to compact operators, and its index is $\pm\Ch$ \cite{Bellissard1994,Avron1994,Prodan2016}. By the Brown--Douglas--Fillmore theorem \cite{Brown1973,Davidson2010} these data determine $\mathcal B$ up to unitary equivalence and compact operators, and every compact change of $\mathcal B$ that keeps its numerical range in the triangle is approached by unitaries $W$ on growing regions. One operator per index then suffices. A normal one has load $1$, and copies of one of index $\pm1$ give every index at the same load. For index $\pm1$, a family of states of six orbitals with two parameters has load at most $\tfrac54$ on a disc of parameters and $1$ on its boundary, around which a phase winds once; replacing the parameters by two almost commuting operators yields the index, with a load arbitrarily close to $\tfrac54$.

\emph{Fermions and qubits.}---Precisely, with $J$ the party-ordered Jordan--Wigner map:
\begin{theorem}[local parities]\label{thm:even}
Let $\mathcal N$ have two-party sources that can be drawn as non-crossing chords of a circle carrying the parties (an outerplanar graph: trees, the triangle, rings), and let $\rho$ commute with every local parity $P_X$. Then $\rho\in\F_{\mathcal N}$ iff $J(\rho)$ is a qubit network state of $\mathcal N$ (sources of any dimension, arbitrary local channels, shared randomness, closure).
\end{theorem}
\noindent Consequences: (i) Unlike $|\Pi\rangle$, the qubit-encoded GHZ and $W$ states (a qubit in the even sector $|00\rangle,|11\rangle$ of two modes per party) commute with the local parities. They are fermionic network entangled, their decoded images being qubit network entangled \cite{Navascues2020,Kraft2021}. (ii) On these networks the fermionic and qubit notions differ only for states that do not commute with some $P_X$. Physical states have zero mean for globally odd operators, so $[\rho,P_X]\neq0$ iff $\avg{o_Xo_{\bar X}}\neq0$ for some odd $o_X$ on $X$ and odd $o_{\bar X}$ on the rest. Such odd--odd correlations vanish in every mixture of products of physical states across $X|\bar X$: Gaussian states that commute with every $P_X$ (locally even) are products. \emph{Proof idea.} $\subseteq$: twirling each party's inputs with its parity is absorbed by its channel, so the source product may be replaced by a locally even mixture; on locally even inputs the Jordan--Wigner strings of odd Kraus operators cancel, each channel acts as a qubit channel, and the product of the sources differs from the tensor product of their qubit images by phases local to the parties (on a ring with one fermion per source, the loop phase of Ref.~\cite{MoradiKalarde2026}), absorbed by their channels. Here the absence of crossings enters: with the parties ordered along the circle, two sources are side by side, nested or share a party, and moving a share across a whole source costs only the parity of that source, known through the shared randomness, or fixed once the sources are purified (SM); crossing sources, as in $K_4$, leave signs between two parties, and the question is open there. $\supseteq$: embed each share into the even sector of enough modes, restrict each channel's input to the encoded shares and twirl its output to make it parity covariant (proof: SM). The direction $\supseteq$ holds for every network $\mathcal N$. Classical outcomes being locally even, the theorem extends to correlations: on a known network of this kind, fermionic networks with parity-covariant local measurements and qubit networks produce the same distributions $p(a_Aa_B\ldots|x_Ax_B\ldots)$, with or without shared randomness (SM). The separation exhibited by $|\Pi\rangle$ is one of states, not of correlations.

\clearpage
\onecolumngrid
\begin{center}\textbf{\large Supplemental Material}\end{center}
\twocolumngrid

\medskip\noindent\textbf{S1. Proof of Theorem~\ref{thm:main}}\par\nobreak\smallskip\noindent \emph{What is proved.} For a network $\mathcal N$ we show two things. \emph{Sufficiency}: from a feasible point $(\Gamma^{(S)},H^{(X)}_S)$ of \eqref{eq:sdp} at $\nu=1$ we build Gaussian sources and Gaussian local channels whose output has covariance $\Gamma$; this is the realization claimed in the theorem. \emph{Necessity}: from any preparation \eqref{eq:net} of a state with covariance $\Gamma$ we read off a feasible point at $\nu=1$. Consequence (i) follows because a Gaussian state is determined by its covariance and the realization is Gaussian; (ii) is the contrapositive of necessity; (iii) is the dual program, S2.

\emph{Conventions and two facts.} All modes, those of every source and of every ancilla, belong to one Fock space, and a product of operators is their product in it. One rule governs it: two operators of definite parity on disjoint sets of modes commute, unless both are odd; then they anticommute. This is the graded tensor product $\gtimes$ of the literature \cite{Banuls2007,Friis2013}: $A\gtimes B$ is the product $AB$ of operators on disjoint modes. Physical states, parity-preserving unitaries and local parities are even: for them the rule has no sign, their products do not depend on the order, and we write $\otimes$, as in Eq.~\eqref{eq:net}. In particular the source product $\sigma=\sigma_{S_1}\sigma_{S_2}\cdots$ is a product of commuting positive even operators, hence a physical state. Signs enter in two places only: where odd operators on different shares or parties are multiplied, in the proofs of this section and of S9, and where the Fock space is identified with qubits, which requires an order of the modes; a product of sources and the tensor product of their qubit images then differ by signs (S7, the only section where the symbol $\gtimes$ is needed).

Two facts about expectations in the product $\sigma$ of the sources are used throughout. They are the reason why independent sources add their covariances (sufficiency) and why two parties are correlated only through a source they share (necessity).

\textbf{(F1)} The expectation in $\sigma$ of a product of operators each acting on one source and even on it factorizes over the sources.

\textbf{(F2)} An operator that is odd on some source has zero expectation in $\sigma$, because $\sigma_S$ is even.

Local channels have Kraus operators of definite parity; a Kraus operator of mixed parity would produce odd terms $K_e\rho K_o^\dagger$. Tracing out modes is the fermionic partial trace. $\langle\cdot\rangle$ denotes expectation in $\sigma$. \emph{Composition of the channels.} The channels of different parties are composed through their dilations (\emph{Necessity} below): the parity-preserving unitaries $U_X$, each on the inputs and the ancilla of one party, commute, and all modes but the outputs are traced out afterwards. This is what local operations mean, and it is the composition in which a channel is called Gaussian: a Gaussian unitary on the inputs and on ancillas in a Gaussian state, followed by the partial trace. \emph{Conventions.} In Eq.~\eqref{eq:net} the sources may depend on $\lambda$; this adds nothing, since a source of any size can carry all its versions and the parties select one with the shared randomness. The fully separable states are mixtures of products of physical states, one of the notions of Ref.~\cite{Banuls2007}: a delocalized fermion is then a resource. Under local parity or particle-number superselection \cite{Wiseman2003,Schuch2004a,Ding2021} its entanglement is not accessible on a single copy: the local-parity twirl of $|W_k\rangle$ and of $|\Pi\rangle$ is separable. Theorem~\ref{thm:even} delimits what this choice adds to the qubit notion. $\F_{\mathcal N}$ is convex and invariant under local fermionic channels.

\emph{Sufficiency.} Let $(\Gamma^{(S)},H^{(X)}_S)$ be feasible at $\nu=1$: the sources will be built from the flows, the channels from the allocations. Set $M^{(X)}_S=(H^{(X)}_S)^{1/2}$ and $M_S=\bigoplus_{X\in S}M^{(X)}_S=H_S^{1/2}$. An allocation may be singular, since a source need not supply every Majorana of a party, so we use the Moore--Penrose pseudoinverse $M_S^{+}$; nothing is lost, because the flow bound forces $\Gamma^{(S)}$ onto the range of $H_S$: if $H_Sv=0$ then $v^{\mathsf T}(H_S+i\Gamma^{(S)})v=iv^{\mathsf T}\Gamma^{(S)}v=0$ by antisymmetry, and a positive matrix with $v^{\mathsf T}Mv=0$ has $Mv=0$, so $\Gamma^{(S)}v=0$; as $\Gamma^{(S)}$ is antisymmetric, its range lies in that of $H_S$ as well. Define the real antisymmetric matrix
\begin{equation}
\begin{aligned}
C_S&=M_S^{+}\Gamma^{(S)}M_S^{+\mathsf T},\\
\Gamma^{(S)}&=M_SC_SM_S^{\mathsf T}:
\end{aligned}
\label{eq:S1source}
\end{equation}
it will be the covariance of source $S$, the flow being this covariance measured in the units of the allocation. A real antisymmetric matrix is the covariance of a state iff its operator norm is at most one, and this is where the flow bound is used: conjugating $H_S+i\Gamma^{(S)}\PSD$ by $M_S^{+}$ gives $\Pi_S+iC_S\PSD$ with $\Pi_S$ the projector on the range of $M_S$; the eigenvalues of the Hermitian $iC_S$ come in pairs $\pm s$, so this says $|s|\le1$, i.e.\ $\|C_S\|_{\rm op}\le1$. Give source $S$ one share per party $X\in S$, of $m_X$ Majoranas $\xi^{(S)}_X$ ($m_X/2$ modes, as many as $X$ outputs), and let $\sigma_S$ be the Gaussian state on these shares with $\Gamma(\sigma_S)=C_S$; Majoranas in the kernel of $M_S$ are maximally mixed and will be discarded. Sources of any size are allowed in $\F_{\mathcal N}$; this realization needs none larger than the outputs they feed. Party $X$, with $n_X$ incident sources, holds $n_Xm_X$ Majoranas $\xi_X=(\xi^{(S)}_X)_{S\ni X}$ and must output $m_X$; the outputs we want are
\begin{equation}
\eta_X=\sum_{S\ni X}M^{(X)}_S\,\xi^{(S)}_X=M^{(X)}\xi_X,
\label{eq:S1party}
\end{equation}
with $M^{(X)}=[M^{(X)}_{S_1}\;\cdots\;M^{(X)}_{S_{n_X}}]$ the $m_X\times n_Xm_X$ row of $X$'s blocks over its sources (whereas $M_S$ is the diagonal of one source's blocks over its parties). A rectangular map of Majoranas is not an operation by itself; it becomes one as a rotation followed by discarding. The rows of $M^{(X)}$ are orthonormal, $M^{(X)}M^{(X)\mathsf T}=\sum_{S\ni X}H^{(X)}_S=\idm_X$, so they are the first $m_X$ rows of a rotation $O_X$ of $X$'s $n_Xm_X$ Majoranas (complete them to an orthonormal basis; the sign of an added row makes ${\rm det}\,O_X=+1$ when $n_X\ge2$, and for $n_X=1$, $M^{(X)}=\idm_X$). Every rotation of Majoranas is implemented by a Gaussian unitary, $\xi_X\mapsto O_X\xi_X$; after it the first $m_X$ Majoranas of $X$ are exactly $\eta_X$ and the other $(n_X-1)m_X$ are $(n_X-1)m_X/2$ modes that $X$ traces out. This Gaussian unitary followed by the partial trace is $X$'s channel. The channels of the parties are composed as dilations: their Gaussian unitaries commute and the discarded modes are traced out at the end. The covariance of a subset of Majoranas is the corresponding submatrix, and the sources are independent [(F1), (F2)], so the kept Majoranas of all parties have covariance $\sum_SM_SC_SM_S^{\mathsf T}=\sum_S\Gamma^{(S)}=\Gamma$ (the blocks $M^{(X)}_S$ of a fixed source $S$ reassemble into $M_S$). If the optimum is $\nus<1$, add the slack $(1-\nus)\idm_X$ to one allocation of each party: the allocations then sum to $\idm_X$ and the flow bounds, which only gain from larger allocations, still hold, so the construction applies ($\nus=0$, i.e.\ $\Gamma=0$, included).

\emph{Necessity.} Fix one term $\lambda$ of the mixture \eqref{eq:net}. Every parity-covariant channel has a dilation of the same kind \cite{TibauVidal2021}: $\mathcal E_X(\rho)=\Tr_{\rm anc}[U_X(\rho\otimes\omega_X)U_X^\dagger]$ with $U_X$ a parity-preserving unitary on the inputs of $X$ and an ancilla in a physical state $\omega_X$, the trace being over all modes but the outputs. The ancilla is local to $X$ and even, so we absorb $\omega_X$ as a product factor into one of $X$'s sources, which remains a physical state on modes of that source's parties. Now pull the output Majoranas back through the unitaries: $\tilde\eta_a=U_A^\dagger\eta_aU_A$ for $a\in A$, and likewise for $B$ and $C$. These are odd Hermitian operators on $A$'s inputs, obey the Clifford relations $\{\tilde\eta_a,\tilde\eta_{a'}\}=2\delta_{aa'}$ (a unitary pull-back preserves them), and reproduce the covariance, $\Gamma_{ab}=i\langle\tilde\eta_a\tilde\eta_b\rangle$ for all $a\neq b$, since the output state is $\Tr_{\rm anc}[U(\sigma\otimes\omega)U^\dagger]$ with $U=U_AU_BU_C$ and the even $U_B$, $U_C$ commute with $U_A^\dagger\eta_aU_A$. The inputs of $A$ are its $AB$ share and its $CA$ share, and $\tilde\eta_a$ is odd, so it splits uniquely as
\begin{equation}
\tilde\eta_a=\tilde\eta_a^{AB}+\tilde\eta_a^{CA},
\label{eq:S1split}
\end{equation}
with $\tilde\eta_a^{AB}$ odd on the $AB$ share and even on the $CA$ share, and $\tilde\eta_a^{CA}$ even on the $AB$ share and odd on the $CA$ share (a term odd on both shares would be even); likewise $\tilde\eta_b=\tilde\eta_b^{AB}+\tilde\eta_b^{BC}$ for $b\in B$, and for $C$. The feasible point is read off from the Gram matrices of these parts, using (F2): an operator that is odd on some source has zero mean. Three steps follow: (1) the correlations between two parties come from their common source alone; (2) the parts of the Majoranas that live on one source obey its flow bound, their anticommutators being the allocations; (3) the allocations of a party add up to its capacity, and the flows to $\Gamma$.

(1) \emph{Cross blocks.} Of the four products in $\langle\tilde\eta_a\tilde\eta_b\rangle$ ($b\in B$) three place an odd operator alone on some source and vanish by (F2), so
\begin{equation}
\langle\tilde\eta_a\tilde\eta_b\rangle=\langle\tilde\eta_a^{AB}\tilde\eta_b^{AB}\rangle :
\label{eq:S1cross}
\end{equation}
the correlation between $A$ and $B$ comes entirely from the parts of their Majoranas that live on the $AB$ source.

(2) \emph{Link inequalities.} The parts in \eqref{eq:S1split} are Hermitian, since the split is the projection onto definite parity on each share, which preserves Hermiticity. $\tilde\eta_a^{AB}$ and $\tilde\eta_b^{AB}$ anticommute: their odd factors act on disjoint modes and their even factors commute with operators on other modes. Hence the Gram matrix of $\{\tilde\eta_a^{AB}\}_{a\in A}\cup\{\tilde\eta_b^{AB}\}_{b\in B}$ in $\sigma$, with $i$, $j$ running over the Majoranas of $A$ and of $B$, positive as every matrix of the form $\langle O_i^\dagger O_j\rangle$,
\begin{equation}
\mathcal M^{AB}=\bigl(\langle\tilde\eta_i^{AB}\tilde\eta_j^{AB}\rangle\bigr)_{ij}=H^{AB}+iK^{AB}\PSD,
\label{eq:S1gram}
\end{equation}
has a real part $H^{AB}=H^{AB}_A\oplus H^{AB}_B$ (half the anticommutators, block diagonal) and a real antisymmetric imaginary part $K^{AB}$ (half the commutators over $i$); by \eqref{eq:S1cross} the cross block of $-K^{AB}$ is $\Gamma_{AB}$. Set $\Gamma^{(AB)}=-K^{AB}$ and $H_{AB}=H^{AB}$: then $H_{AB}+i\Gamma^{(AB)}=(\mathcal M^{AB})^{\mathsf T}\PSD$, the flow bound of source $AB$. In words: the $AB$ parts of $A$'s and $B$'s Majoranas are the flow of source $AB$, and their anticommutators are the allocations $H^{(A)}_{AB}$ and $H^{(B)}_{AB}$. Likewise for $BC$ and $CA$.

(3) \emph{Capacity.} Mixed products $\tilde\eta_a^{AB}\tilde\eta_{a'}^{CA}$ are odd on the $AB$ source and on the $CA$ source, and vanish by (F2), so
\begin{equation}
{\rm Gram}(\tilde\eta_A)={\rm Gram}(\tilde\eta_A^{AB})+{\rm Gram}(\tilde\eta_A^{CA}),
\label{eq:S1cap}
\end{equation}
whose left side has real part $\idm_A$ (the Clifford relations) and imaginary part $-\Gamma_{AA}$. Hence $H^{(A)}_{AB}+H^{(A)}_{CA}=\idm_A$: the two parts of $A$'s Majoranas share its unit of anticommutator; and $\Gamma^{(AB)}_{AA}+\Gamma^{(CA)}_{AA}=\Gamma_{AA}$, which with \eqref{eq:S1cross} for the cross blocks gives $\sum_S\Gamma^{(S)}=\Gamma$. Thus $(\Gamma^{(S)},H^{(X)}_S)$ is feasible at $\nu=1$.

Shared randomness costs nothing: $\Gamma$ is linear in $\rho$ and the feasible set at $\nu=1$ is convex, so a mixture of preparations is feasible with the mixture of their feasible points. Neither does the closure in the definition of $\F_{\mathcal N}$: the feasible set at $\nu=1$ is closed and $\Gamma(\rho)$ is continuous in $\rho$. (The reduced-observable structure parallels the covariance decompositions of Refs.~\cite{Aberg2020,Kela2020,Beigi2022,Hansenne2023}, which concern commuting local observables and are necessary conditions for quantum states; for odd operators their symmetrized covariance is fixed by the algebra, the identity for Majoranas, and the constraint lies in the commutators. The sufficiency construction has a classical precedent, the realization of a decomposed covariance by independent vector-valued sources (Ref.~\cite{Kela2020}, Sec.~V); the fermionic ingredients are the zero odd means and the Clifford capacity, which turn the decomposition into a decision for Gaussian states. For a single resource a Gaussian reduction is known: a fermionic Gaussian state that is extendible has a Gaussian extension \cite{NegariSalek2025}. In a network the resources are several, independent, and processed by local channels acting on shares of different sources, which is what the split \eqref{eq:S1split} handles.)

\emph{Every network: source-parity patterns.} Let $\sigma$ be the product of the sources and $P_S$ the parity of all the modes of source $S$. Sources are physical, so $P_S\sigma P_S=\sigma$. \emph{Lemma (patterns).} Let $A_a$ be Hermitian odd operators, each acting on the inputs of one party $X(a)$. There are matrices $\mathcal M^Q$, one for each set $Q$ of sources with $|Q|$ odd, such that $\langle A_aA_b\rangle=\sum_Q\mathcal M^Q_{ab}$ and, for each $Q$: (i) $\mathcal M^Q\PSD$; (ii) ${\rm Re}\,\mathcal M^Q$ is block diagonal in the parties; (iii) $\mathcal M^Q_{ab}=0$ unless $X(a)$ and $X(b)$ both belong to $V_Q=\bigcap_{S\in Q}S$, the parties that hold a share of every source in $Q$. \emph{Proof.} The $P_S$ commute and square to $\idm$. With $L$ the number of sources and $P(z)=\prod_SP_S^{z_S}$ for $z\in\{0,1\}^L$, let
\begin{equation}
A_a^Q=2^{-L}\sum_{z}(-1)^{\sum_{S\in Q}z_S}\,P(z)A_aP(z)
\label{eq:S1pattern}
\end{equation}
for every set $Q$ of sources: the component of $A_a$ that is odd on the sources of $Q$ and even on the others. It is Hermitian, $P_SA_a^QP_S=(-1)^{\mathbf 1_{S\in Q}}A_a^Q$, and $\sum_QA_a^Q=A_a$. Conjugation by $P_S$ acts on an operator of party $X$ as conjugation by the parity of the share of $S$ held by $X$, the other shares being even operators on other modes, and trivially if $X\notin S$. So $A_a^Q$ acts on the inputs of $X(a)$ and vanishes unless $X(a)\in V_Q$. The product of all the $P_S$ is the total parity, which commutes with every $P(z)$, so $A_a^Q$ is odd, and it vanishes unless $|Q|$ is odd. If $Q\neq Q'$, take $S$ in one and not in the other: $\langle A_a^QA_b^{Q'}\rangle=\langle P_SA_a^QA_b^{Q'}P_S\rangle=-\langle A_a^QA_b^{Q'}\rangle$, which is (F2). Hence $\langle A_aA_b\rangle=\sum_Q\mathcal M^Q_{ab}$ with $\mathcal M^Q_{ab}=\langle A_a^QA_b^Q\rangle$: a Gram matrix of Hermitian operators, which gives (i); odd operators of different parties anticommute, which gives (ii); and (iii) was shown. $\square$

\emph{Necessity on every network.} Take $A_a=\tilde\eta_a$, the ancilla of each party being absorbed into one of its sources. The pulled-back Majoranas obey the Clifford relations, so $\langle\tilde\eta_a\tilde\eta_b\rangle=(\idm-i\Gamma)_{ab}$ and $\idm-i\Gamma=\sum_Q\mathcal M^Q$. Choose a source $s(Q)\in Q$ for each $Q$ and let $B_S=\sum_{s(Q)=S}\mathcal M^Q$. Since $V_Q\subseteq s(Q)$, $B_S$ is supported on the parties of $S$; it is $\PSD$, its real part is block diagonal in the parties, and $\sum_SB_S=\idm-i\Gamma$. Then $H_S={\rm Re}\,B_S$ and $\Gamma^{(S)}=-{\rm Im}\,B_S$ obey $H_S+i\Gamma^{(S)}=\overline{B_S}\PSD$, $\sum_{S\ni X}H^{(X)}_S=\idm_X$ and $\sum_S\Gamma^{(S)}=\Gamma$: a feasible point at $\nu=1$. On the triangle $|Q|=1$ and this is the proof above. Sufficiency was proved above for any number of sources per party. $\square$

\emph{Remarks.} (1) $\mathcal M^Q$ is a Gram matrix in the whole product state: $A_a^Q$ may carry even factors on sources outside $Q$, and $\mathcal M^Q$ need not be determined by the states of the sources in $Q$. The program asks for positive matrices with the right supports and sums, nothing more. (2) Patterns with $|Q|\ge3$ occur and cannot be dropped. Let sources $ABC$, $ABD$, $ABE$ each give $A$ and $B$ one mode of a Bell pair $(c_i^\dagger+c'^\dagger_i)|0\rangle/\sqrt2$, $i=1,2,3$, with Majoranas $x_i=c_i+c_i^\dagger$, $y_i=i(c_i-c_i^\dagger)$ at $A$ and $x'_i$, $y'_i$ at $B$. With $P_1$ the parity of the first mode of $A$, the local unitary $U_A=\tfrac12(\idm+P_1)+\tfrac12(\idm-P_1)\,ix_2x_3$, quartic in the Majoranas, pulls the outputs $x_1$, $y_1$ of $A$ back to $ix_1x_2x_3$ and $iy_1x_2x_3$; likewise $B$, with $iy'_2y'_3$, obtains $ix'_1y'_2y'_3$ and $iy'_1y'_2y'_3$. The four operators are odd on all three sources, and their Gram matrix is $\idm-i\Gamma$ with $\Gamma_{x_1y'_1}=-\Gamma_{y_1x'_1}=1$ and eigenvalues $0,0,2,2$: the pattern $Q=\{ABC,ABD,ABE\}$ carries the whole capacity of $A$ and $B$ and correlations of modulus one. It is supported on $V_Q=\{A,B\}$ and may be assigned to any of the three sources. Non-Gaussian processing creates multi-source terms, but none outside the intersection of their sources.

\smallskip\noindent\emph{Example: the dimer triangle.} With $\eta_{2j-1},\eta_{2j}$ the Majoranas of mode $j$ ($A=\{1,2\}$, $B=\{3,4\}$, $C=\{5,6\}$), the state \eqref{eq:dimer} has $\Gamma_{23}=\Gamma_{45}=-1$, $\Gamma_{61}=1$, every other independent entry zero, $\Gamma^2=-\idm$: three Majorana dimers, $i\eta_3\eta_2=i\eta_5\eta_4=i\eta_6\eta_1=1$. Every variable of \eqref{eq:sdp} is explicit at $\nu=1$. \emph{Allocations.} Each $H^{(X)}_S$ is a $2\times2$ matrix, written in the basis of the two Majoranas of $X$: $(\eta_1,\eta_2)$ for $A$, $(\eta_3,\eta_4)$ for $B$, $(\eta_5,\eta_6)$ for $C$. Each party gives its first Majorana whole to one link and its second whole to the other: $H^{(A)}_{CA}=H^{(B)}_{AB}=H^{(C)}_{BC}={\rm diag}(1,0)$ and $H^{(A)}_{AB}=H^{(B)}_{BC}=H^{(C)}_{CA}={\rm diag}(0,1)$. Thus $A$ gives $\eta_1$ to $CA$ and $\eta_2$ to $AB$, $B$ gives $\eta_3$ to $AB$ and $\eta_4$ to $BC$, $C$ gives $\eta_5$ to $BC$ and $\eta_6$ to $CA$, and $\sum_{S\ni X}H^{(X)}_S={\rm diag}(1,0)+{\rm diag}(0,1)=\idm_2$ for every party: no slack, no overlap. \emph{Flows.} $\Gamma^{(S)}$ is supported on the four Majoranas of the two parties of $S$. In the basis $(\eta_1,\eta_2,\eta_3,\eta_4)$, $\Gamma^{(AB)}$ has the single independent entry $\Gamma^{(AB)}_{23}=-1$; likewise $\Gamma^{(BC)}_{45}=-1$ in $(\eta_3,\eta_4,\eta_5,\eta_6)$ and $\Gamma^{(CA)}_{61}=1$ in $(\eta_5,\eta_6,\eta_1,\eta_2)$. They add up to $\Gamma$, each inter-party block of $\Gamma$ carried by its own source and the intra-party blocks vanishing. \emph{Flow bounds.} In the same basis $H_{AB}=H^{(A)}_{AB}\oplus H^{(B)}_{AB}={\rm diag}(0,1,1,0)$ and $H_{AB}+i\Gamma^{(AB)}=\Bigl(\begin{smallmatrix}0&0&0&0\\0&1&-i&0\\0&i&1&0\\0&0&0&0\end{smallmatrix}\Bigr)\PSD$, with eigenvalues $2,0,0,0$: the block $\bigl(\begin{smallmatrix}1&-i\\i&1\end{smallmatrix}\bigr)$ on $(\eta_2,\eta_3)$ is saturated, and $\eta_1$, $\eta_4$, given to the other links, do not enter. $BC$ is identical in its basis, and $CA$ has the same $H_{CA}={\rm diag}(0,1,1,0)$ with $i\leftrightarrow-i$. \emph{Load}: the saturation fixes it, since $\bigl(\begin{smallmatrix}h&\pm i\\\mp i&h'\end{smallmatrix}\bigr)\PSD$ iff $hh'\ge1$ while allocations never exceed $\nu$, so a dimer across a link forces $\nu\ge1$: $\nus=1$. \emph{Sources}, from \eqref{eq:S1source} with $M_S=H_S^{1/2}$: label the Majoranas of a share by the output Majorana they feed. $\sigma_{AB}$ is a two-mode state, mode $(\xi_1,\xi_2)$ delivered to $A$ and $(\xi_3,\xi_4)$ to $B$, with $\Gamma(\sigma_{AB})$ the single dimer $i\xi_3\xi_2=1$: $\sigma_{AB}=\tfrac14(\idm+i\xi_3\xi_2)$, or, pairing the two idle Majoranas as well, the pure Bell pair $\tfrac14(\idm+i\xi_3\xi_2)(\idm+i\xi_4\xi_1)$; likewise $\sigma_{BC}$ on $(\xi'_3,\xi'_4|\xi'_5,\xi'_6)$ with dimer $i\xi'_5\xi'_4=1$ and $\sigma_{CA}$ on $(\xi''_5,\xi''_6|\xi''_1,\xi''_2)$ with dimer $i\xi''_6\xi''_1=1$. \emph{Channels}: $A$ receives $(\xi_1,\xi_2)$ and $(\xi''_1,\xi''_2)$ and outputs $\eta_1=\xi''_1$, $\eta_2=\xi_2$, discarding $\xi_1$ and $\xi''_2$---a permutation of Majoranas (a sign on a discarded one makes it a rotation), i.e.\ a Gaussian unitary, followed by tracing out one mode; $B$ and $C$ likewise. Then $\sum_SM_S\Gamma(\sigma_S)M_S^{\mathsf T}=\Gamma$: three Bell sources, local Gaussian rotations and discarding realize the Majorana dimers of the main text. Finally, the allocation is a matrix and not a number: rotating $A$'s mode by $45^\circ$, $\eta'_{1,2}=(\eta_1\mp\eta_2)/\sqrt2$, transports the solution to $H^{(A)}_{AB}=\tfrac12\bigl(\begin{smallmatrix}1&-1\\-1&1\end{smallmatrix}\bigr)$, $H^{(A)}_{CA}=\tfrac12\bigl(\begin{smallmatrix}1&1\\1&1\end{smallmatrix}\bigr)$ in the basis $(\eta'_1,\eta'_2)$: still two orthogonal projectors summing to $\idm_2$, no longer diagonal. $A$ gives link $AB$ a direction of its Majorana space, not half of each Majorana.

\medskip\noindent\textbf{S2. Dual program and witnesses}\par\nobreak\smallskip\noindent The constraints of \eqref{eq:sdp} bound $\|H_S\|_{\rm op}$ and $\|\Gamma^{(S)}\|_{\rm op}$ by $\nu$, so the feasible set at fixed $\nu$ is compact and the minimum is attained when a decomposition exists. A decomposition exists iff $\Gamma$ vanishes between every two parties that share no source: no $\Gamma^{(S)}$ can carry a block between such parties, and when $\Gamma$ has none each of its blocks goes to a source that contains its parties, with allocations proportional to the identity, large enough. If such a block does not vanish, $\nus=\infty$: a network state has no correlation between odd operators of two such parties (lemma of S1), and white noise only rescales the block, so $p_c=1$. On the triangle and on $\mathcal N_k$ every two parties share a source and $\nus$ is finite. The dual of \eqref{eq:sdp} is
\begin{align}
\nus(\Gamma)=\max\;&\langle\Lambda,\Gamma\rangle\quad\text{s.t.}\quad \begin{pmatrix} \Xi_S & \Lambda_S\\ \Lambda_S^{\mathsf T} & \Xi_S\end{pmatrix}\PSD,\nonumber\\
&Y_X\succeq (\Xi_S)_{XX}\ \ (S\ni X),\quad \textstyle\sum_X\Tr Y_X=1,\label{eq:dual}
\end{align}
with $\Lambda$ antisymmetric, $\Lambda_S$ its block on the Majoranas of source $S$, $\Xi_S$ symmetric with arbitrary off-diagonal (cross-party) blocks, and $\langle\Lambda,\Gamma\rangle=\sum_{ij}\Lambda_{ij}\Gamma_{ij}$. Weak duality: the first constraint is $\Xi_S-i\Lambda_S\PSD$, so for a primal feasible point $0\le\sum_S\Tr[(\Xi_S-i\Lambda_S)(H_S+i\Gamma^{(S)})]=\sum_S\Tr(\Xi_SH_S)-\langle\Lambda,\Gamma\rangle\le\nu\sum_X\Tr Y_X-\langle\Lambda,\Gamma\rangle$, using $\Tr(\Lambda_S\Gamma^{(S)})=-\langle\Lambda_S,\Gamma^{(S)}\rangle$, that only the diagonal blocks of $\Xi_S$ meet the block-diagonal $H_S$, and $(\Xi_S)_{XX}\preceq Y_X$; hence $\langle\Lambda,\Gamma\rangle\le\nu$. If a decomposition exists, adding $\epsilon\,\idm_X/n_X$ to each allocation of $X$, with $n_X$ the number of its sources, makes it strictly feasible, so strong duality holds with an attained dual optimum (Slater \cite{BoydVandenberghe2004}). If none exists, the dual is unbounded along such a block, $\Lambda$ supported there being dual feasible with $\langle\Lambda,\Gamma'\rangle=0$ for every network covariance. Any dual feasible point is a witness: $\langle\Lambda,\Gamma'\rangle\le\nus(\Gamma')\le1$ for all network covariances $\Gamma'$. \emph{Decidability.} For $m$ Majoranas the program has at most $2|\mathcal S|m^2$ real variables, polynomial in the size of the covariance and of the network description. For a covariance with rational or algebraic entries, $\nus(\Gamma)\le1$ is a finite system of polynomial inequalities with quantifiers over real variables, hence decidable exactly; this is the sense of ``solution'' in the title, as distinct from the numerical solution of the SDP. \emph{Monotonicity.} Let $\nu=\nus(\Gamma)\ge1$ and let a Gaussian local channel act as $\Gamma\mapsto R\Gamma R^{\mathsf T}+\Delta$ (its action on covariances is the same for every input state). With $c=1-1/\nu$ and $\Gamma_1=R(\Gamma/\nu)R^{\mathsf T}+\Delta$, $\Gamma_{\rm out}/\nu=(1-c)\Gamma_1+c(\Gamma_1-\Delta)$. By Theorem~\ref{thm:main} $\Gamma/\nu$ is the covariance of a network state $\sigma$; $\Gamma_1$ is the covariance of the channel applied to $\sigma$, and $\Gamma_1-\Delta$ that of the same channel with its ancilla maximally mixed (valid since $\idm-RR^{\mathsf T}\PSD$), both network states. The compatible set is convex, so $\nus(\Gamma_{\rm out})\le\nu$; if $\nus(\Gamma)\le1$ the output is compatible because $\F_{\mathcal N}$ is closed under local channels, and mixtures follow from convexity of $\nus$, the gauge of the compatible set. The same argument applies to $\nus^{\rm GME}$. For non-Gaussian channels the output covariance depends on higher moments of $\rho$ and the argument does not apply. \emph{Implementation.} A short Python implementation of the SDP~\eqref{eq:sdp}, for any network, and of Eq.~\eqref{eq:gme} accompanies this paper. It reproduces Eq.~\eqref{eq:closed} for $|W_3\rangle$ and $|W_4\rangle$, the loads of $|\Pi\rangle$, the entries of Table~\ref{tab:discN} for the Haldane and Semenoff hexagons and for the 24-site Haldane disc, and the paired example of S3. It computes the loads with a numerical solver; S4 describes the certificates.

\medskip\noindent\textbf{S3. One mode per party, sources on all $r$-subsets}\par\nobreak\smallskip\noindent Let $\Gamma=Q\otimes i\sigma_y$ with $Q$ real symmetric $k\times k$, $Q_{ii}=q$, $Q_{i\ne j}=b$, and $\mathcal S$ the set of $r$-subsets of the $k$ parties, $2\le r\le k$. The SDP \eqref{eq:sdp} is invariant under the local orthogonal transformations $O=\bigoplus_XO_X$ ($\Gamma\to O\Gamma O^{\mathsf T}$, $H^{(X)}_S\to O_XH^{(X)}_SO_X^{\mathsf T}$) and under permutations of the parties, which permute $\mathcal S$. $\Gamma$ is fixed by the diagonal rotation $O_X=R(\theta)$, which commutes with $i\sigma_y$, and by all permutations, so by convexity the average of an optimal solution over this group is optimal. Invariant $2\times2$ symmetric blocks are multiples of $\idm$, invariant $2\times2$ blocks of $\Gamma^{(S)}$ are $\alpha\idm+\beta i\sigma_y$, and antisymmetry of $\Gamma^{(S)}$ together with permutation symmetry kills the $\idm$ part; hence without loss $\Gamma^{(S)}=Q_S\otimes i\sigma_y$ with $Q_S=q_S\idm_r+b_S(\mathbb J_r-\idm_r)$ and $H^{(X)}_S=h\,\idm_2$. Reproducing $\Gamma$ requires $\binom{k-1}{r-1}q_S=q$ (each diagonal entry is split among the sources containing $X$) and $\binom{k-2}{r-2}b_S=b$ (each pair lies in $\binom{k-2}{r-2}$ sources); the weights give $\nu=\binom{k-1}{r-1}h$; and $H_S+i\Gamma^{(S)}=h\idm-Q_S\otimes\sigma_y\PSD$ iff $h\ge\|Q_S\|_{\rm op}=\max(|q_S+(r-1)b_S|,|q_S-b_S|)$. Using $\binom{k-1}{r-1}/\binom{k-2}{r-2}=(k-1)/(r-1)$,
\begin{equation}
\nus^{(r)}=\max\Bigl(|q+(k-1)b|,\ \bigl|q-\tfrac{k-1}{r-1}b\bigr|\Bigr).
\label{eq:closed}
\end{equation}
Sources on all $(k-1)$-subsets decide $k$-party GNME, and $r=2$ is the network of bipartite sources. For $r=2$ this is $|q|+(k-1)|b|$, for $r=k$ it is $\|Q\|_{\rm op}$, and for $|W_k\rangle$, where $\avg{c_i^\dagger c_j}=1/k$ gives $q=2/k-1$ and $b=2/k$, with $r=k-1$ it is $1+2/[k(k-2)]$; more generally $\nus^{(r)}(W_k)=1+2(k-r)/(k(r-1))$. For the triangle ($k=3$, $r=2$) the dual \eqref{eq:dual} with $\Lambda=\tfrac16(J-2\idm)\otimes i\sigma_y$, $\Xi_S=\tfrac16\bigl(\begin{smallmatrix}1&-1\\-1&1\end{smallmatrix}\bigr)\otimes\idm_2$ for every source and $Y_X=\tfrac16\idm_2$ is feasible and gives $\langle\Lambda,\Gamma_{W_3}\rangle=5/3$, an independent check. \emph{Visibility and loss.} Let three single-mode parties on the triangle have a number-conserving two-point function $G_{ij}=\avg{c_i^\dagger c_j}$, with $N=\sum_iG_{ii}$. Then \[\nus\ \ge\ 1+\tfrac23\Bigl(2\sum_{i<j}|G_{ij}|-\min(N,3-N)\Bigr),\] with equality when $G$ is permutation symmetric [Eq.~\eqref{eq:closed}]. \emph{Proof.} $\Gamma$ is fixed by the rotations $O_X=R(\theta)$, so a feasible point may be averaged over them, as above: $H^{(X)}_S=h^X_S\,\idm_2$, and the flow bound of the source $S=\{i,j\}$ becomes $h_S\pm Q_S\PSD$, with $h_S={\rm diag}(h^i_S,h^j_S)$ and $Q_S$ Hermitian, $|(Q_S)_{ij}|=2|G_{ij}|$, $\sum_{S\ni i}(Q_S)_{ii}=2G_{ii}-1$. The numbers $y^i_S=h^i_S+(Q_S)_{ii}\ge0$ obey $y^i_Sy^j_S\ge4|G_{ij}|^2$, hence $2|G_{ij}|\le\tfrac12(y^i_S+y^j_S)$, and $\sum_{S\ni i}y^i_S=\nu-1+2G_{ii}$: the sum over the three sources is $2\sum_{i<j}|G_{ij}|\le\tfrac12(3\nu-3+2N)$. The numbers $h^i_S-(Q_S)_{ii}$ give the same with $3-N$ in place of $N$. $\square$ For $N\le\tfrac32$ the bound reads $\nus\ge1+\tfrac23\sum_{i<j}(G_{ii}+G_{jj})(v_{ij}-\tfrac12)$, where $v_{ij}=2|G_{ij}|/(G_{ii}+G_{jj})$ is the visibility of the fringes between two sites: when the three visibilities exceed $\tfrac12$, every state with these two-point functions is network entangled, whatever the occupations and the phases. For one fermion delocalized evenly with visibility $v$ and lost with probability $1-\eta$ the bound is attained, $\nus=1+\tfrac{2\eta}3(2v-1)$, and at $v\le\tfrac12$ a Gaussian network state has these two-point functions (Theorem~\ref{thm:main}). \emph{A paired example.} The states above conserve the particle number. Take instead three modes on a ring, one per party, with $\avg{c_j^\dagger c_l}=\tfrac12\delta_{jl}$ and $\avg{c_jc_{j+1}}=f$ on the three bonds ($j$ modulo 3): the parties are correlated by pairing alone. Then $\Gamma_{jj}=0$ and $\Gamma_{j,j+1}=\Theta=2({\rm Re}f\,\sigma_x-{\rm Im}f\,\sigma_z)$, a symmetric matrix with $\Theta^2=4|f|^2\idm_2$, and \[\nus=4|f|,\qquad\|\Gamma\|_{\rm op}=2\sqrt3\,|f|:\] $\Gamma$ is a covariance for $|f|\le1/(2\sqrt3)$, and its Gaussian state is network entangled for $\tfrac14<|f|\le1/(2\sqrt3)$. \emph{Norm.} At the momenta $k=0,\pm2\pi/3$ of the ring $i\Gamma$ acts as $i(e^{ik}\Theta-e^{-ik}\Theta^{\mathsf T})=-2\sin k\,\Theta$, of eigenvalues $\pm4|f\sin k|$. \emph{Upper bound.} The source of the bond $(j,j{+}1)$ carries the blocks $\Gamma_{j,j+1}$ and $\Gamma_{j+1,j}$, of operator norm $\|\Theta\|_{\rm op}=2|f|$, and each of its two sites reserves $2|f|\,\idm_2$ for it: the flow bound holds and every site reserves $4|f|$ in all. \emph{Lower bound.} $\Gamma$ is invariant under the cyclic shift of the parties and the feasible set at fixed $\nu$ is convex, so a feasible point may be averaged over the shifts. Every site then reserves the same $H_+$ for the bond on its right and the same $H_-$ for the bond on its left, with $H_++H_-=\nu\,\idm_2$, and the flows inside a site on its two bonds are opposite, $\pm a\,i\sigma_y$. The flow bound of a bond is $\bigl(\begin{smallmatrix}H_+-a\sigma_y&i\Theta\\-i\Theta&H_-+a\sigma_y\end{smallmatrix}\bigr)\PSD$; its mean in the vector $(v,e^{ik}v)$, $v\in\mathbb C^2$, is $v^\dagger(\nu\,\idm_2-2\sin k\,\Theta)v\ge0$ for every real $k$, and $k=\pm\pi/2$ with $v$ an eigenvector of $\Theta$ gives $\nu\ge4|f|$. The value $k=\pi/2$ is not a momentum of the ring, which is why the load exceeds the norm. \emph{A Hamiltonian.} The three-site Kitaev ring \cite{Kitaev2001} without hopping, $\mathcal H=\Delta\sum_j(c_jc_{j+1}+{\rm h.c.})$, pairs the momenta $\pm2\pi/3$, with quasiparticle energy $\varepsilon=\sqrt3|\Delta|$, and leaves the momentum $0$ free. Its Gibbs state has $\avg{c_k^\dagger c_k}=\tfrac12$ for the three momenta and $|\avg{c_{-k}c_k}|=\tfrac12\tanh(\varepsilon/2k_BT)$ for the paired ones, hence the correlations above with $|f|=\tanh(\varepsilon/2k_BT)/(2\sqrt3)$ and \[\nus=\tfrac2{\sqrt3}\tanh\frac{\varepsilon}{2k_BT}:\] the state is network entangled iff $k_BT<\varepsilon/\ln(7+4\sqrt3)\simeq0.66\,|\Delta|$. At the Kitaev point, where hopping and pairing have the same strength, the antiperiodic ring has the dimerized ground state $|\Pi\rangle$, a network state (S6).

\medskip\noindent\textbf{S4. Discs of the honeycomb lattice, three $120^\circ$ sectors}\par
\begin{figure}[h]
\centering
\includegraphics[width=\columnwidth]{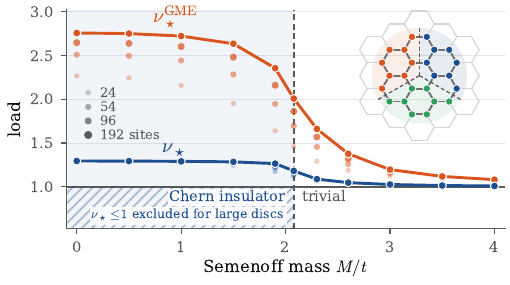}
\caption{Network load $\nus$ (Theorem~\ref{thm:main}) and biseparable load $\nus^{\rm GME}$ (Theorem~\ref{thm:gme}) of discs of 24, 54, 96 and 192 sites of the Haldane model, split into three $120^\circ$ sectors (inset: 24 sites), across the Chern transition driven by the Semenoff mass $M$ at $t_2=0.4t$, $\varphi=\pi/2$.}
\label{fig:sizes}
\end{figure}

\nobreak\smallskip\noindent The disc of radius $r$ contains all sites within distance $r$ of a hexagon center ($r=1$: 6 sites; $\sqrt7$: 24; $\sqrt{19}$: 54; $\sqrt{37}$: 96; $8$: 156; $\sqrt{76}$: 192); the sector boundaries at $-30^\circ$, $90^\circ$, $210^\circ$ extend the hexagon's adjacent $2{+}2{+}2$ split radially (no site lies on a boundary ray). The covariance is that of the ground state of the infinite lattice, a Brillouin-zone integral of the band projector (accuracy below); the SDP \eqref{eq:sdp} is reduced by $C_3$ (one source variable, the others its rotations; exact since an optimum can be group averaged). Table~\ref{tab:discN} gives both loads versus $N$ for graphene, the Haldane insulator and a Semenoff insulator of the same gap; Table~\ref{tab:discM} a scan across the Chern transition (Fig.~\ref{fig:sizes} shows further values of $M$ and smaller discs). Both loads are non-decreasing in the disc and converge (Proposition~\ref{prop:mono}). For the insulators the network loads at the two largest sizes, 156 and 192 sites, differ by less than $10^{-4}$ ($1.2948875$ and $1.2949486$ for Haldane, $1.0634730$ and $1.0634833$ for Semenoff; Table~\ref{tab:discN}); Proposition~\ref{prop:mono} gives no bound on the distance to the limit. Within $\approx0.4t$ of $M_c$ neither load is converged, the correlation length diverging there. For any three-party state $\nus^{\rm GME}\le3$: $\Gamma=\sum_Z\Gamma^{(Z)}$ with $\Gamma^{(Z)}=\Gamma_{XY}+\Gamma_{YX}+\Gamma_{ZZ}$, $\{X,Y,Z\}$ the three parties; each $\Gamma^{(Z)}$ is antisymmetric, block diagonal across $Z|XY$ and has one block per block row and column, so $\|\Gamma^{(Z)}\|_{\rm op}\le\|\Gamma\|_{\rm op}\le1$. The bound is attained by $|\Pi\rangle$: in the lower bound $\langle\Lambda,\Gamma\rangle/\max_c\|\Lambda^{(c)}\|_1$ used below take $\Lambda=\Gamma$; then $\langle\Gamma,\Gamma\rangle=6$ and the part of $\Gamma$ that is block diagonal across a cut is a single dimer, of trace norm $2$, so $\nus^{\rm GME}(\Pi)=3$. At 192 sites the Haldane discs reach $2.76$ and the graphene discs $2.87$. \emph{The discs of Fig.~\ref{fig:haldane}} have radii $\sqrt{163}$ and $27$, with 396 and 1776 sites. Their covariances are computed as in (i) below, on meshes of $601^2$ to $1502^2$ momenta, and their loads are floating-point evaluations without certificates. The network load is evaluated with Theorem~\ref{thm:fluxcrit}, as the largest $\|\Gamma^{[\theta]}\|_{\rm op}$ on a grid of fluxes refined at its maxima; every flux gives a lower bound. The biseparable load lies between the pair bound $\sum_{X<Y}\|\Gamma_{XY}\|_{\rm op}$ (each block $\Gamma_{XY}$ sits in a single piece $\Gamma^{(c)}$ of Eq.~\eqref{eq:gme}) and the value of an explicit decomposition; the two agree to $10^{-7}$ for $M\le2.6t$, and beyond, where the pair bound is not attained, the lower bound is that of a witness, as in (ii) below, and the brackets are narrower than $2\times10^{-4}$. \emph{The unitary} conserves the particle number and acts on the 12 sites within distance $2$ of the center, four per sector, hence also on their correlations with the rest of the disc. For each $M$, each disc and each of the two loads it is the result of a numerical search, so the rotated loads, shown in Fig.~\ref{fig:haldane} for the network load, are upper bounds on the minima over such unitaries. \emph{Network load.} At $M=0$ it drops from $1.29503$ to $1.25050$ for both discs, and for $M\le2.02t$ the rotated load of the larger disc stays between $1.25049$ and $1.25067$ (smaller disc: $1.25034$ to $1.25052$ for $M\le1.925t$), above the floor $\tfrac54$ of Theorem~\ref{thm:quant} by less than $7\times10^{-4}$. A threefold-symmetric unitary on the 24 sites within distance $\sqrt7$, found by a numerical search on the smaller disc at $M=0$, brings the load to $1.25016$ on discs of 396, 792 and 1776 sites, $1.6\times10^{-4}$ above the floor. For the computed covariance this value is bracketed to $10^{-9}$ in the flux: between two fluxes at distance $h$ the norm exceeds its values there by at most $\kappa h^2/8$, with $\kappa$ the norm of the second derivative of the twisted covariance in the flux (for a Hermitian family whose second derivative has norm at most $\kappa$, the largest eigenvalue plus $\kappa\theta^2/2$ is convex in $\theta$). Closer to $M_c$ the rotated loads fall below $\tfrac54$: the load of a disc is a lower bound on $\nu_\infty$ (Proposition~\ref{prop:mono}), which it approaches only when the radius exceeds the correlation length, and the step sharpens with the disc. In the trivial phase 12 sites bring the load from $1.0265$ to $1.0062$ at $M=3t$ and from $1.0094$ to $1.0009$ at $4t$; near $M_c$ a larger region is needed. \emph{Biseparable load.} For every unitary on the 12 sites it is at least the pair bound of the blocks between the other sites, $2.79847$ and $2.95159$ at $M=0$ for the two discs; the rotated loads found there are $2.79863$ and $2.95161$, and the initial ones $2.84786$ and $2.95819$. Over all $M$ the unitaries found lower the biseparable load by at most $0.7\%$ on the larger disc and $3.3\%$ on the smaller one. The minimal biseparable loads of the two discs thus differ by $0.153$, whereas their network loads differ by $2\times10^{-6}$ before the unitary and by $10^{-6}$ after it: at these sizes the network load has converged, and the biseparable load has not. \emph{Numerics and certificates.} Three steps are distinct. (i) \emph{Covariance.} A uniform mesh gives the covariance of a torus; it converges exponentially when the gap is open (change below $10^{-15}$ in operator norm between the finest meshes, 192-site disc). For graphene we use a $C_3$-symmetric mesh that avoids the Dirac points ($2\times10^{-8}$), and at $M=2.078t$, where the gap is $9\times10^{-4}t$ and plain meshes converge too slowly, a smooth partition of unity around the Dirac points ($10^{-12}$). These numbers $\delta$ are convergence estimates, not proven enclosures; one covariance is enclosed rigorously in (iv). (ii) \emph{Certificates for the computed covariance.} For the network load a primal point and a point of the dual \eqref{eq:dual}, normalized to $\sum_X\Tr Y_X=1$, are repaired so that the equalities hold exactly and every positivity constraint holds with margin $10^{-10}$; this margin fixes the width of the bracket, from $10^{-9}$ at 6 sites to $10^{-7}$ at 192 (a dual margin $\epsilon$ costs $\epsilon\sum_S\Tr H_S=2N\nu\,\epsilon$ for $N$ sites). For the biseparable load the upper bound is $\sum_c\|\Gamma^{(c)}\|_{\rm op}$ of an exact decomposition and the lower bound $\langle\Lambda,\Gamma\rangle/\max_c\|\Lambda^{(c)}\|_1$, $\Lambda^{(c)}$ the block-diagonal part of a witness $\Lambda$ across $c$ and $\|\cdot\|_1$ the trace norm; no margin is involved and the brackets are as narrow as $10^{-12}$. All checks are eigenvalue and singular-value computations on the stored points, without a solver, in 30-digit arithmetic for the values quoted in the End Matter. (iii) \emph{Propagation.} Both loads are Lipschitz: $|\nus(\Gamma)-\nus(\Gamma')|\le2\|\Gamma-\Gamma'\|_{\rm op}$, since an antisymmetric $D$ is carried at load $2\|D\|_{\rm op}$ (source $XY$ takes $D_{XY}+D_{YX}+\tfrac12D_{XX}+\tfrac12D_{YY}$, of norm at most $\|D\|_{\rm op}$), and likewise with $3$ for $\nus^{\rm GME}$ (the three pieces above). The brackets are widened by $2\delta$ and $3\delta$. With the estimates of (i) they imply every printed digit, the smallest distance to a rounding boundary being $10^{-7}$. The brackets are thus certificates for the computed covariances, and bounds for the infinite lattice to the accuracy of the estimates of (i), which are not enclosures, except in (iv). The programs were solved with MOSEK (one instance with SCS). The hexagon value at $t_2=0.01t$ ($\varphi=\pi/2$, $M=0$) quoted in S8 is certified in the same way, $0.95685587\le\nus\le0.95685588$, with Chern number one and gap $0.104t$. (iv) \emph{A computer-assisted proof: the Haldane hexagon at $M=0$.} Here nothing is estimated. \emph{Compression.} In each sector keep the mode $d_X=(c_{X1}+z\,c_{X2})/\sqrt2$ of its two sites, site~2 following site~1 counterclockwise, with $z=(1219-1140i)/1669$ on the unit circle, and discard the orthogonal mode. This compresses the covariance with a party-local projector, so the load of the three modes $d_X$, one per party, is at most that of the hexagon (proof of Proposition~\ref{prop:mono}). Their state is number conserving, described by the Hermitian matrix $Q_{XY}=2\avg{d_X^\dagger d_Y}-\delta_{XY}$, with diagonal entries $q_X$ and one off-diagonal entry $w_S$ for each pair $S$. \emph{Three modes.} A feasible point may be taken number conserving (S6): source $S=XY$ allocates $h^S_X,h^S_Y\ge0$, and its flow $A_S\otimes i\sigma_y+B_S\otimes\idm$ is the real form of $iQ^S$, where $Q^S=A_S-iB_S$ is a Hermitian $2\times2$ matrix with diagonal $q^S_X$, $q^S_Y$ and off-diagonal entry $w_S$. The flow bound is $h^S\pm Q^S\succeq0$ with $h^S={\rm diag}(h^S_X,h^S_Y)$, that is $(h^S_X-sq^S_X)(h^S_Y-sq^S_Y)\ge|w_S|^2$ with nonnegative factors, for $s=\pm1$; the two factors then add up to at least $2|w_S|$. Summing over the three sources, with $\sum_{S\ni X}h^S_X=\nu$ and $\sum_{S\ni X}q^S_X=q_X$, gives $3\nu-s\sum_Xq_X\ge2\sum_S|w_S|$ for both signs:
\begin{equation}
\nus\ge\tfrac13\Bigl(\bigl|\textstyle\sum_Xq_X\bigr|+2\textstyle\sum_S|w_S|\Bigr).
\label{eq:Sthree}
\end{equation}
\emph{Enclosure.} The entries of $Q$ are combinations, with rational coefficients, of those of the covariance $\Gamma_\infty$ of the hexagon in the ground state of the infinite lattice, and each entry of $\Gamma_\infty$ is enclosed in an interval with rational ends, of width below $3\times10^{-15}$, by three steps. (1) At $\varphi=\pi/2$ the Bloch Hamiltonian has no identity component, $H(k)=d(k)\cdot\sigma$, also for complex $k$, so the band projector $P=\tfrac12[\idm-H/(d\cdot d)^{1/2}]$ is analytic wherever ${\rm Re}\,(d\cdot d)>0$. With $|d(k)|\ge0.99$ on the Brillouin zone, proved by interval subdivision, and the ranges of the hoppings, this holds in the tube $|{\rm Im}\,k|\le\kappa_0=0.035$ (in the gauge periodic in $k$; lengths in units of the nearest-neighbor distance), where $\|P\|_{\rm op}\le p=2.66$. (2) Shifting the contour of the Brillouin-zone integral by $i\kappa_0n/|n|$, the correlations between cells displaced by $n$ obey $|C_\infty(n)|\le p\,e^{-\kappa_0|n|}$. (3) By Poisson summation the average of $P(k)e^{ik\cdot n}$ over an $N_k\times N_k$ mesh is $\sum_TC_\infty(n+T)$, with $T$ running over $N_k$ times the Bravais lattice, so it differs from $C_\infty(n)$ by at most $p\,e^{\kappa_0|n|}\,6x/(1-x)^2$ with $x=e^{-3\kappa_0N_k/2}$ (hexagonal shells of $6j$ vectors at distance at least $\tfrac32N_kj$): $7\times10^{-16}$ at $N_k=720$. The mesh sum, $518\,400$ terms, is evaluated in interval arithmetic with outward rounding (30 digits; widths $10^{-28}$). With these intervals, in exact fractions, $q_X=0.341928$ and $|w_S|=0.436889$ to the digits shown, and Eq.~\eqref{eq:Sthree} gives $\nus\ge1.21570619$ for the hexagon of the infinite lattice, within $10^{-8}$ of the load of the computed covariance. By Proposition~\ref{prop:mono} every larger disc at $M=0$ is network entangled.

\begin{table}[h]
\caption{Network load $\nus$ and biseparable load $\nus^{\rm GME}$ of discs of $N$ sites, three sectors, at half filling: graphene ($t_2=M=0$), Haldane ($t_2=0.4t$, $\varphi=\pi/2$, $M=0$; gap $2t$) and Semenoff ($t_2=0$, $M=t$; gap $2t$).}
\label{tab:discN}
\begin{ruledtabular}\footnotesize
\begin{tabular}{lcccccc}
 & \multicolumn{3}{c}{$\nus$} & \multicolumn{3}{c}{$\nus^{\rm GME}$}\\
\cline{2-4}\cline{5-7}
$N$ & graphene & Haldane & Semenoff & graphene & Haldane & Semenoff\\
\hline
6 & 0.928 & 1.216 & 0.930 & 1.575 & 1.717 & 1.371\\
24 & 1.115 & 1.281 & 1.054 & 2.161 & 2.268 & 1.690\\
54 & 1.156 & 1.292 & 1.062 & 2.527 & 2.509 & 1.856\\
96 & 1.171 & 1.2943 & 1.0633 & 2.742 & 2.646 & 1.947\\
156 & 1.182 & 1.2949 & 1.0635 & 2.864 & 2.736 & 2.000\\
192 & 1.187 & 1.2949 & 1.0635 & 2.867 & 2.757 & 2.005\\
\end{tabular}
\end{ruledtabular}
\end{table}

\begin{table}[h]
\caption{Loads across the Chern transition of the Haldane model ($t_2=0.4t$, $\varphi=\pi/2$) as a function of the Semenoff mass $M$, for discs of 96, 156 and 192 sites; $M_c=3\sqrt3\,t_2=2.078t$. The band gap is $2.00,\,1.72,\,1.16,\,0.36,\,0.00,\,0.44,\,1.04,\,1.84,\,3.84$ (in units of $t$).}
\label{tab:discM}
\begin{ruledtabular}\footnotesize
\begin{tabular}{lcccccc}
 & \multicolumn{3}{c}{$\nus$} & \multicolumn{3}{c}{$\nus^{\rm GME}$}\\
\cline{2-4}\cline{5-7}
$M/t$ & 96 & 156 & 192 & 96 & 156 & 192\\
\hline
0 & 1.2943 & 1.2949 & 1.2949 & 2.646 & 2.736 & 2.757\\
1 & 1.2901 & 1.2909 & 1.2910 & 2.602 & 2.701 & 2.722\\
1.5 & 1.2835 & 1.2849 & 1.2851 & 2.481 & 2.609 & 2.635\\
1.9 & 1.2470 & 1.2611 & 1.2654 & 2.161 & 2.320 & 2.355\\
2.078 & 1.1654 & 1.1773 & 1.1821 & 1.863 & 1.988 & 2.008\\
2.3 & 1.0841 & 1.0871 & 1.0881 & 1.569 & 1.651 & 1.661\\
2.6 & 1.0466 & 1.0476 & 1.0479 & 1.322 & 1.372 & 1.378\\
3 & 1.0261 & 1.0264 & 1.0265 & 1.178 & 1.193 & 1.197\\
4 & 1.0093 & 1.0094 & 1.0094 & 1.077 & 1.081 & 1.082\\
\end{tabular}
\end{ruledtabular}
\end{table}

\medskip\noindent\textbf{S5. Biseparability at the covariance level}\par\nobreak\smallskip\noindent A product state across the cut $c$ has a covariance that is block diagonal across $c$ with operator norm at most one, and a mixture $\sum_cw_c\rho_c$ has $\Gamma=\sum_cw_c\Gamma_c$; taking $\Gamma^{(c)}=w_c\Gamma_c$ gives $\sum_c\|\Gamma^{(c)}\|_{\rm op}\le1$. Conversely, given a decomposition with $\sum_c\|\Gamma^{(c)}\|_{\rm op}\le1$, set $w_c=\|\Gamma^{(c)}\|_{\rm op}$ and let $\rho_c$ be the product of the even Gaussian states with covariances the diagonal blocks of $\Gamma^{(c)}/w_c$ (valid since the norm is at most one), padded with a product state of zero covariance if $\sum_cw_c<1$; the mixture has covariance $\Gamma$. Since biseparable states are network states of $\mathcal N_k$, $\nus\le\nus^{\rm GME}$ there (not on sparser networks, where a biseparable Bell pair between parties sharing no source is not realizable); the number of cuts, hence the size of the GME program, grows exponentially with $k$. The criterion decides GME of pure Gaussian states (extremality of a pure $\Gamma$ in the operator-norm ball forces every component of a decomposition to be a multiple of $\Gamma$) but not of mixed ones: the Gaussian state $\rho_s$ with covariance $s\,\Gamma_{W_3}$, $0\le s\le1$, has $\nus^{\rm GME}=2s$, yet it is biseparable iff $s\le\tfrac13$. It is $\prod_a[n_ad_a^\dagger d_a+(1-n_a)d_ad_a^\dagger]$ over the uniform orbital, with $n_a=\tfrac{1+s}2$, and two others, with $n_a=\tfrac{1-s}2$; it conserves the particle number, and its one- and two-particle blocks are $M_1=\beta\,\idm+\tfrac{\alpha-\beta}3J$ in the basis $c_j^\dagger|0\rangle$ and $M_2=\beta'\idm-\tfrac{\beta'-\alpha'}3J$ in the basis $c_j|111\rangle$, with $J$ the all-ones matrix, $\alpha=\tfrac18(1+s)^3$, $\beta=\tfrac18(1+s)(1-s)^2$, $\alpha'=\tfrac18(1-s)^3$ and $\beta'=\tfrac18(1-s)(1+s)^2$. \emph{Only if}: let $X,Y,Z$ be the parties in any order. A product $\rho_X\otimes\rho_{YZ}$ of physical states has no coherence between $X$ occupied and $X$ empty, so its one-particle block is the direct sum of a number on $X$ and a positive matrix on $YZ$. The witness $W=2\,\idm-J$ on the one-particle sector has the positive blocks $1$ and $\bigl(\begin{smallmatrix}1&-1\\-1&1\end{smallmatrix}\bigr)$ there, so $\Tr W\rho\ge0$ for every biseparable $\rho$, whereas $\Tr W\rho_s=4\beta-\alpha=\tfrac18(1+s)(1-3s)(3-s)<0$ for $s>\tfrac13$. \emph{If}: with $e_j$ the basis vectors, $M_1=\tfrac{\alpha-\beta}3\sum_{Y<Z}(e_Y+e_Z)(e_Y+e_Z)^{\mathsf T}+\tfrac{4\beta-\alpha}3\idm$ and $M_2=\tfrac{\beta'-\alpha'}3\sum_{Y<Z}(e_Y-e_Z)(e_Y-e_Z)^{\mathsf T}+\alpha'\idm$, where $e_Y+e_Z$ is the state $(c_Y^\dagger+c_Z^\dagger)|0\rangle$ and $e_Y-e_Z$ is, up to a sign, $c_X^\dagger(c_Y^\dagger+c_Z^\dagger)|0\rangle$, both products across $X|YZ$; the other terms, the empty and the full state are products of the three parties, and every coefficient is nonnegative for $0\le s\le\tfrac13$. $\square$ For $\tfrac13<s\le\tfrac12$ the Gaussian state $\rho_s$ is genuinely multipartite entangled, while its covariance is that of a non-Gaussian biseparable state. For $0<s\le\tfrac13$ the Gaussian state $\rho_s$ is biseparable, yet its covariance has entries across every cut, so it is entangled across every bipartition: a Gaussian state separable across a cut is a product across it (proof idea of Theorem~\ref{thm:gme}). For fermionic Gaussian states full inseparability, entanglement across every bipartition, is thus strictly weaker than genuine multipartite entanglement, whereas for bosonic Gaussian states of finitely many modes the two coincide \cite{Yang2026}. For $|W_k\rangle$, $\nus^{\rm GME}=(k-1)/(k-2)$ and $p_c=1/(k-1)$ for all $k\ge3$. Here $\Gamma=Q\otimes i\sigma_y$ with $Q=\tfrac2kJ-\idm$, $J$ the all-ones matrix. \emph{Lower bound}: the witness $\Lambda=(J-\idm)\otimes i\sigma_y$ has $\langle\Lambda,\Gamma\rangle=4(k-1)$, and its block-diagonal part across any cut, $a$ parties against $k-a$, has trace norm $4(a-1)+4(k-a-1)=4(k-2)$; since $\langle\Lambda,\Gamma^{(c)}\rangle\le4(k-2)\|\Gamma^{(c)}\|_{\rm op}$ for $\Gamma^{(c)}$ block diagonal across $c$, every decomposition has $\sum_c\|\Gamma^{(c)}\|_{\rm op}\ge(k-1)/(k-2)$. \emph{Upper bound}: the $k$ cuts of one party $j$ against the rest suffice, with $\Gamma^{(j)}=Q^{(j)}\otimes i\sigma_y$ and $k(k-2)\,Q^{(j)}=-e_je_j^{\mathsf T}\oplus\bigl[(3-k)\idm+2(J-\idm)\bigr]$ on $j$ and on the other $k-1$ parties; these sum to $Q$ and have eigenvalues $-1$, $1-k$ and $k-1$ over $k(k-2)$, so each has norm $(k-1)/[k(k-2)]$.

\emph{The trimer tetrahedron.} $|T_4\rangle$ has one fermion in the uniform orbital of each face of a tetrahedron, one mode of the face at each of its three vertices: $\Gamma=\bigoplus_f\Gamma_{W_3}$ over the four faces $f$. \emph{Network loads.} Each trimer is a source on a triple, so $|T_4\rangle\in\F_{\mathcal N_4}$ and $\nus=1$ on $\mathcal N_4$. By the direct-sum rule of S8 the load is otherwise the largest load of a face. With sources on pairs it is $\nus(W_3)=\tfrac53$ [Eq.~\eqref{eq:closed}; a source that reaches the party absent from a face acts on that face as a local source of one party, and the dual point of S3 extends to it with $\Xi=\tfrac16\idm_2$]. With two vertices merged into one party $A$ ($6{+}3{+}3$ modes) two faces lie on two parties, with load $1$, and two have one mode in each party, with load $\tfrac53$: $\nus=\tfrac53$ on the triangle, $p_c=\tfrac25$. \emph{Four parties.} $\nus^{\rm GME}=\tfrac85$, so $p_c=\tfrac38$. Lower bound: the witness $\Lambda=\bigoplus_f(J-\idm)\otimes i\sigma_y$ has $\langle\Lambda,\Gamma\rangle=4\times8$; its block-diagonal part has trace norm $3\times4+8=20$ across a cut of one party against three (the three faces of the party, and the opposite one) and $4\times4=16$ across a cut of two against two, so $\sum_c\|\Gamma^{(c)}\|_{\rm op}\ge\tfrac{32}{20}$ for every decomposition. Upper bound: the four cuts of one party $X$ against the rest suffice, with $\Gamma^{(X)}=\tfrac35\sum_{f\ni X}\Gamma^{(X)}_f+\tfrac25\Gamma_{f_X}$, where $\Gamma^{(X)}_f$ is the piece of face $f$ for the cut of its party $X$ in the decomposition of $|W_3\rangle$ above, of norm $\tfrac23$, and $\Gamma_{f_X}$ is the covariance of the face opposite to $X$, of norm $1$; each $\Gamma^{(X)}$ has norm $\tfrac25$ and every face receives $\tfrac35+\tfrac25=1$. \emph{Three parties.} For any covariance of three parties the block $\Gamma_{XY}$ crosses the cuts $X|YZ$ and $Y|XZ$, so the piece of the cut $Z|XY$ contains it whole:
\begin{equation}
\nus^{\rm GME}\ge\|\Gamma_{AB}\|_{\rm op}+\|\Gamma_{BC}\|_{\rm op}+\|\Gamma_{CA}\|_{\rm op},
\label{eq:gme3}
\end{equation}
with equality for $|W_3\rangle$ and for $|\Pi\rangle$. For $|T_4\rangle$ with $6{+}3{+}3$ modes the three norms are $\tfrac{2\sqrt2}3$, $\tfrac23$ and $\tfrac{2\sqrt2}3$ (a face with two modes in $A$ gives $\tfrac23\sqrt2$), and the bound is attained. In terms of $Q$: on a face $(a,b,c)$ with one mode per party each off-diagonal entry $\tfrac23$ goes to the cut of the third party and each diagonal entry $-\tfrac13$ to the cut of its own party; on a face $(a_1,a_2,y)$ with $y$ in $Y=B$ or $C$ and $Z$ the remaining party, the cut $Z|AY$ takes $\tfrac13\bigl(\begin{smallmatrix}-1&1&2\\1&-1&2\\2&2&0\end{smallmatrix}\bigr)$, of norm $\tfrac{2\sqrt2}3$, the cut $A|BC$ takes $\tfrac13\bigl(\begin{smallmatrix}0&1\\1&0\end{smallmatrix}\bigr)$ on $(a_1,a_2)$, and the cut $Y|AZ$ the entry $-\tfrac13$ of $y$. The pieces have norms $\tfrac23$, $\tfrac{2\sqrt2}3$ and $\tfrac{2\sqrt2}3$: $\nus^{\rm GME}=\tfrac{2+4\sqrt2}3\simeq2.5523$ and $p_c=\tfrac{17-6\sqrt2}{14}\simeq0.6082$.

\emph{Two remarks.} For two parties Theorem~\ref{thm:gme} reduces to the known fact that any inter-party two-point function certifies entanglement under superselection \cite{Banuls2007,ShapourianRyu2019,Negari2026}; partial-transpose criteria such as the genuine multiparty negativity \cite{Allen2026} certify GME, not GNME.

\medskip\noindent\textbf{S6. Superselection and pure network states}\par\nobreak\smallskip\noindent \emph{Charge superselection.} Let $\F^{U(1)}_{\mathcal N}\subseteq\F_{\mathcal N}$ be the network set with number-conserving sources and channels. For $\Gamma$ commuting with $\Omega=\idm\otimes i\sigma_y$ (number conserving), the SDP \eqref{eq:sdp} is invariant under $\Gamma^{(S)}\to R\Gamma^{(S)}R^{\mathsf T}$, $H^{(X)}_S\to RH^{(X)}_SR^{\mathsf T}$ with $R=e^{\theta\Omega}$, a direct sum of party-local rotations fixing $\Gamma$; the average of an optimal solution over $\theta$ is optimal and commutes with $\Omega$, so $H^{(X)}_S=h_R\otimes\idm+h_I\otimes i\sigma_y$ with $h=h_R+ih_I$ Hermitian positive and $\Gamma^{(S)}=A_S\otimes i\sigma_y+B_S\otimes\idm$ ($A_S$ symmetric, $B_S$ antisymmetric), a number-conserving source covariance. The source covariances $C_S$ of Eq.~\eqref{eq:S1source} commute with $\Omega$ and the party isometries $[h_1^{1/2}\,|\,h_2^{1/2}]$ are complex, hence extend to unitaries: the construction of S1 is a number-conserving Gaussian network, and $\Gamma$ is the covariance of a state in $\F^{U(1)}_{\mathcal N}$ iff $\nus\le1$. In the eigenbasis of $i\sigma_y$ the flow bound of such a solution splits into $h_S-Q^{(S)}\succeq0$ and the complex conjugate of $h_S+Q^{(S)}\succeq0$, where $h_S$ is the direct sum of the $h$ of its parties and $Q^{(S)}=A_S-iB_S$ is Hermitian, with $\sum_SQ^{(S)}=Q$. For number-conserving $\Gamma$ the program \eqref{eq:sdp} is therefore $\nus=\min\nu$ subject to $Q=\sum_SQ^{(S)}$, $\sum_{S\ni X}h^{(X)}_S=\nu\,\idm$ and $h_S\pm Q^{(S)}\succeq0$, with Hermitian matrices of half the size: the physicality condition $\idm\pm Q\succeq0$, i.e.\ $0\preceq\avg{c_i^\dagger c_j}\preceq\idm$, with the allocation in place of the identity. \emph{Other rules.} The argument uses only that $R$ is a direct sum of party-local rotations fixing $\Gamma$, and applies to every compact group of such rotations $R_g$ acting on each share as on the Majoranas of its party (spin rotations; the separate conservation of $N_\uparrow$ and $N_\downarrow$): the group average of an optimal solution is optimal and commutes with every $R_g$, so do the $C_S$, and the kernel of each party map $M^{(X)}$ of Eq.~\eqref{eq:S1party} is invariant, so that $O_X$ carries the action of the group on the shares of $X$ to its action on the outputs and an action on the discarded Majoranas; hence $\Gamma$ is the covariance of a state prepared by invariant sources and covariant channels iff $\nus\le1$. As for necessity, the proofs (S1, S9) rest on two consequences of the superselection rule: the channels dilate to parity-preserving unitaries, and an operator that is odd on some source has zero mean (F2). Both have analogs for an additive charge such as the particle number, when the sources commute with the particle number $N_S$ of their modes and the channels are number-conserving unitaries acting on the inputs and on ancillas in states of the same kind, followed by discarding: the lemma (patterns) of S1, with the phases $e^{i\theta_SN_S}$ in place of the parities $P_S$ in Eq.~\eqref{eq:S1pattern} and one component for each distribution of the charge over the sources, then shows that in every state of this network set the matrix $\langle A_\alpha^\dagger A_\beta\rangle$ of operators $A_\alpha$, each of one party, that change the particle number by the same $q\neq0$ is a sum of positive matrices, one for each source, without entries outside the parties of its source. The operators need not be odd; for the $c_j$ and the $c_j^\dagger$ together, tied by their anticommutator, this is the program above at $\nu=1$. \emph{Pure network states.} Let $\Gamma^2=-\idm$ and $(\Gamma^{(S)},H_S)$ be feasible at $\nu=1$. For real $a,b$ the flow bound of source $S$ is the real quadratic form $q_S(a,b)=a^{\mathsf T}H_Sa+b^{\mathsf T}H_Sb-2a^{\mathsf T}\Gamma^{(S)}b\ge0$ (the value of $H_S+i\Gamma^{(S)}$ on $a+ib$). At $a=\Gamma b$ the forms sum to $|\Gamma b|^2+|b|^2-2b^{\mathsf T}\Gamma^{\mathsf T}\Gamma b=0$, since $\sum_SH_S=\idm$, $\sum_S\Gamma^{(S)}=\Gamma$ and $\Gamma^{\mathsf T}\Gamma=\idm$; each term is nonnegative, so each vanishes, and a positive form that vanishes at $(\Gamma b,b)$ annihilates it: $\Gamma^{(S)}b=H_S\Gamma b$ for every $b$, i.e.\ $\Gamma^{(S)}=H_S\Gamma$, and the antisymmetry of $\Gamma^{(S)}$ gives $[H_S,\Gamma]=0$. Conversely, if $[H_S,\Gamma]=0$ then with $\Gamma^{(S)}=H_S\Gamma$, $q_S(a,b)=(a-\Gamma b)^{\mathsf T}H_S(a-\Gamma b)\ge0$, so party-local $H_S\PSD$ with $\sum_SH_S=\idm$ and $[H_S,\Gamma]=0$ are feasible. \emph{Projectors: the triangle and rings.} It remains to turn the allocations into projectors. Let every party belong to exactly two sources and every two parties share at most one, as on the triangle and on every ring. If $X\in S$ and $Y\notin S$, the block $(X,Y)$ of $[H_S,\Gamma]=0$ is $H^{(X)}_S\Gamma_{XY}=0$, because $H^{(Y)}_S=0$. If $X,Y\in S$, $Y\neq X$, the other source of $X$ does not contain $Y$, and since the two allocations of $X$ sum to $\idm_X$, $H^{(X)}_S\Gamma_{XY}=\Gamma_{XY}$. The block $(X,X)$ is $[H^{(X)}_S,\Gamma_{XX}]=0$. So the correlations of $X$ with the other parties of $S$ lie in the eigenspace $1$ of $H^{(X)}_S$, those with every other party in its kernel, and every eigenspace is invariant under $\Gamma_{XX}$. For each party let $Q^{(X)}_S$ be the spectral projector of $H^{(X)}_S$ on the eigenvalues above $\tfrac12$ for one of its two sources, and $\idm_X-Q^{(X)}_S$ for the other (the eigenvalues strictly between $0$ and $1$ belong to Majoranas of $X$ uncorrelated with the other parties, local pure modes, which go to one of the two sources). Then $Q_S=\bigoplus_{X\in S}Q^{(X)}_S$ are party-local orthogonal projectors that sum to $\idm$, and they commute with $\Gamma$: for $X\neq Y$ the block $(X,Y)$ of $Q_S\Gamma$ and of $\Gamma Q_S$ is $\Gamma_{XY}$ if $X$ and $Y$ are in $S$ and zero otherwise, and $[Q^{(X)}_S,\Gamma_{XX}]=0$. By the converse above they are a feasible point, and $\Gamma=\sum_SQ_S\Gamma$ is a direct sum of pure blocks, one per source. \emph{Projectors: every network.} In general (a party in three or more sources, or two parties sharing two) this construction is not available, and the projectors come from the algebra of the problem. Let $\Pi_X$ project on the Majoranas of party $X$, and let $\mathcal B'$ be the commutant of $\Gamma$ and the $\Pi_X$, the algebra of real matrices that commute with them; it contains every $H_S$. Being closed under transposition, $\mathcal B'$ is semisimple: $\idm=\sum_\alpha z_\alpha$ with $z_\alpha$ its minimal central projectors, which are symmetric, and each $z_\alpha\mathcal B'$ is a simple algebra. (A nilpotent ideal would contain $T^{\mathsf T}T$ for each of its elements $T$, and $T^{\mathsf T}T$ is nilpotent only if $T=0$; transposition cannot exchange two simple components $I_1\neq I_2$, since $T\in I_1$ would give $T^{\mathsf T}T\in I_2I_1=0$.) As $z_\alpha$ commutes with $\Gamma$ and with the $\Pi_X$, the Majoranas of every party split orthogonally among the blocks $\alpha$, and $\Gamma=\bigoplus_\alpha z_\alpha\Gamma$ is an orthogonal direct sum of pure blocks, block $\alpha$ supported on the parties $V_\alpha=\{X:z_\alpha\Pi_X\neq0\}$. For fixed $X$ the set $\{T\in z_\alpha\mathcal B':T\Pi_X=0\}$ is a two-sided ideal of $z_\alpha\mathcal B'$, because the elements of $\mathcal B'$ commute with $\Pi_X$; the algebra being simple, this ideal is zero when $X\in V_\alpha$. Since $H_S\Pi_X=0$ for $X\notin S$, it follows that $z_\alpha H_S=0$ unless $V_\alpha\subseteq S$; and $\sum_Sz_\alpha H_S=z_\alpha\neq0$, so every block lies within some source $s(\alpha)$. Then $Q_S=\sum_{s(\alpha)=S}z_\alpha$ are party-local orthogonal projectors that commute with $\Gamma$ and sum to $\idm$, a feasible point by the converse above. Hence, on every network, a pure Gaussian state is a network state iff, after party-local rotations, its covariance is a direct sum of pure blocks, each within one source; a block on a single party is a set of local pure modes. A block may give a party an odd number of Majoranas, as the dimers of $|\Pi\rangle$ do: the direct sum is then not a tensor product of states of local modes, and the network that realizes it is that of S1, whose shares are whole modes. The state $|\Pi\rangle$ is the dimerized ground state of a three-site Kitaev ring with antiperiodic boundary conditions \cite{Kitaev2001}. The blocks do not depend on the feasible point, so membership of a pure state is decided without the SDP, by computing the $z_\alpha$ and checking that every $V_\alpha$ is contained in a source. Example: for one fermion delocalized over $k\ge3$ modes, one per party ($|W_k\rangle$ of the main text), $\Gamma=Q\otimes i\sigma_y$ with every entry of $Q$ nonzero, so a party-local $T=\bigoplus_XT_X$ commutes with $\Gamma$ only if every $T_X$ commutes with $i\sigma_y$ and all the $T_X$ are equal. Thus $\mathcal B'$ consists of the matrices $a\,\idm+b\,\Omega$, there is a single block, on all the parties, and the state is network entangled on every network without a source on all of them.

\medskip\noindent\textbf{S7. The parity-even sector (Theorem~\ref{thm:even})}\par\nobreak\smallskip\noindent \emph{Setting.} $J$ is the Jordan--Wigner map with the modes ordered party by party: occupation states become computational states and $c_j^\dagger\mapsto\bigl(\prod_{l<j}Z_l\bigr)\,|1\rangle\langle0|_j$, with $Z=|0\rangle\langle0|-|1\rangle\langle1|$. Under $J$ an even local operator of party $X$ acts on $X$'s qubits alone; an odd one, $K$, becomes $P_{<X}\otimes\tilde K$, with $P_{<X}$ the product of $Z$ over the qubits of the preceding parties (the Jordan--Wigner string) and $\tilde K$ an operator on $X$'s qubits. For a locally even $\rho$, a sum of products of even local operators, $J(\rho)$ therefore does not depend on the order of the parties. A state and its image under $J$ are denoted alike below. We order them along the circle of Theorem~\ref{thm:even}, so that no two sources cross: for two sources $(a,b)$ and $(c,d)$ without a common party, $a<c<b<d$ does not occur.
\begin{lemma}[twirl absorption]\label{lem:twirl}
Let $\rho=\sum_\lambda p_\lambda\mathcal L^\lambda(\sigma^\lambda)$ be locally even, and let $T=\prod_XT_X$, $T_X(\cdot)=\tfrac12(\cdot+P_X\cdot P_X)$, be the twirl over the local parities, which keeps the part of an operator that commutes with every $P_X$. Then $\rho=\sum_\lambda p_\lambda\mathcal L^\lambda(T\sigma^\lambda)$, and $T\sigma^\lambda$ is locally even: a uniform mixture over $s\in\{0,1\}^V$ of graded products of twisted, still parity-symmetric, sources.
\end{lemma}
\noindent\emph{Proof.} Covariant channels satisfy $\mathcal L_X(P^{\rm in}_X\xi P^{\rm in}_X)=P^{\rm out}_X\mathcal L_X(\xi)P^{\rm out}_X$ and commute with conjugation by $P_Y$, $Y\neq X$, so $\rho=T\rho=\sum_\lambda p_\lambda\mathcal L^\lambda(T\sigma^\lambda)$; conjugation by $P_X$ acts on each share separately, which gives the mixture. $\square$
\begin{lemma}[de-stringing]\label{lem:destring}
On a locally even $\sigma'$ the fermionic channel of $X$, with Kraus operators $K$, acts as the qubit channel with Kraus operators $\tilde K$, where $J(K)=\tilde K$ for even $K$ and $J(K)=P_{<X}\otimes\tilde K$ for odd $K$; $\sum\tilde K^\dagger\tilde K=\idm$, the $\tilde K$ have definite $Z$-parity, the output is locally even, and the parties can be applied one after another.
\end{lemma}
\noindent\emph{Proof.} For $K$ an odd Kraus operator of $X$, $J(K)=P_{<X}\otimes\tilde K$ with $[\sigma',P_{<X}]=[\tilde K,P_{<X}]=0$, so $J(K)\sigma'J(K)^\dagger=\tilde K\sigma'\tilde K^\dagger$. Composed as in S1, the channel of $X$ acts on $\sigma'$ through its Kraus operators: it maps $\xi\xi'$, with $\xi$ on the modes of $X$ and $\xi'$ on the others, to $\mathcal L_X(\xi)\xi'$, because the even unitary and the ancilla state of its dilation commute with $\xi'$; and $\sigma'$ is a sum of such products with $\xi$ and $\xi'$ even, for which $\mathcal L_X(\xi)\xi'=\sum_\mu K_\mu\xi\xi'K_\mu^\dagger$. $\square$
\begin{lemma}[sign locality]\label{lem:sign}
On a network without crossing sources, for pure sources $\varphi_S$ of definite parity $\pi_S$, $\gtimes_S|\varphi_S\rangle=D\,\otimes_S|\varphi_S\rangle_{\rm qubit}$ with $D$ a product of diagonal unitaries, each local to one party and depending on the parities $\pi_S$.
\end{lemma}
\noindent\emph{Proof.} Reordering the creation operators from source order to party order gives the sign $(-1)^{\sum N_uN_v}$, the sum running over the pairs of shares $u$, $v$ whose order is reversed, with $N_u$ the fermion parity of share $u$; the two shares of a source $S$ have $N_u+N_{u'}=\pi_S$ mod 2. Two shares of one party, or of one source, give a sign local to a party. For two sources with a common party, every $N_u$ is, up to the parities, that of a share at this party, and the sign is local to it. For two sources $e$, $f$ without a common party, either no pair is reversed; or all four are, with sign $(-1)^{\pi_e\pi_f}$; or, when one is nested in the other, say $f$ in $e$, one share $u$ of $e$ is exchanged with both shares of $f$, with sign $(-1)^{N_u\pi_f}$, local to the party of $u$. Two crossing sources would leave $(-1)^{N_uN_v}$ with $u$ and $v$ shares of different sources at different parties, which is not a product of local signs. $\square$ Explicitly, cut the circle into a line, write each source as $(a,b)$ with $a<b$, and order the sources lexicographically, in a source the share of $a$ before that of $b$, and in a party the shares in the order of their sources. For even sources ($\pi_S=0$) the sign is then $D=\prod_XD_X$ with $D_X=(-1)^{\sum N_uN_v}$, the sum running over the pairs of shares $u$, $v$ of $X$ whose sources have their other parties both before $X$ or both after it: a diagonal, parity-preserving unitary of $X$, fixed by the network and in general not Gaussian. On the triangle, from source order $(A_1B_1)(B_2C_1)(C_2A_2)$ only $A_2$ moves, with sign $(-1)^{N_{A_2}(N+1)+N_{A_1}N_{A_2}}$, $N=\sum_S\pi_S$ mod 2; on a $k$-ring the last share moves to the front, with sign $(-1)^{N_{\rm last}(N+1)}$. For one fermion per source on a $k$-ring, the two configurations in which the fermions all sit at the first, or all at the second, share of their source thus differ by the sign $(-1)^{k-1}$: this is the loop phase of Ref.~\cite{MoradiKalarde2026}, whose remark that qubits reproduce the fermionic correlations of a fixed loop is an instance of the direction $\subseteq$. No party order gives party-local signs for $K_4$, for $K_{2,3}$ or for the four-party network with all triples (checked over all orders): inter-source phases $(-1)^{N_iN_j}$ remain; whether the equivalence fails there is open. \emph{Proof of $\subseteq$.} By Lemmas~\ref{lem:twirl} and \ref{lem:destring}, $J(\rho)=\sum_\lambda p_\lambda\tilde{\mathcal L}^\lambda(T\sigma^\lambda)$; expanding $T\sigma^\lambda$ into graded products of definite-parity pure components and applying Lemma~\ref{lem:sign} and linearity gives a qubit LOSR decomposition with sources $\varphi_S$, channels $\tilde{\mathcal L}_X^\lambda$ and the extra local unitaries of $D$, functions of the shared randomness. \emph{Without shared randomness.} The expansion into pure components used above would tie the unitaries of $D$ to the components; purifying the sources avoids it. A physical source is $\sigma_S=\sum_rp_r|v_r\rangle\langle v_r|$ with $P_S|v_r\rangle=(-1)^{\pi_r}|v_r\rangle$. Let $|r\rangle$ be orthonormal states of ancilla modes, of parity $\pi_r$, handed to one party of $S$: $|\Psi_S\rangle=\sum_r\sqrt{p_r}\,|v_r\rangle|r\rangle$ is even, and it returns $\sigma_S$ when that party discards the ancilla. The enlarged sources are independent, pure and even: every $\pi_S=0$, $D$ is the fixed product of party-local unitaries given above, and, the twirl of Lemma~\ref{lem:twirl} being a product of local channels that costs each party one private random bit, each party acts by one qubit channel, $\mathcal E_X(\xi)=\tilde{\mathcal L}_X\bigl(T_X(D_X\xi D_X^\dagger)\bigr)$:
\[
J(\rho)=\Bigl(\bigotimes_X\mathcal E_X\Bigr)\Bigl(\bigotimes_S\Psi_S\Bigr),
\]
with $\Psi_S$ the qubit image of $|\Psi_S\rangle\langle\Psi_S|$: independent qubit sources followed by a product of local channels, the discarding of the ancillas being part of $\tilde{\mathcal L}_X$. The sources are larger than the original ones, which the theorem allows. The inclusion thus holds as well for independent sources without shared randomness, and so does $\supseteq$, whose construction uses none. \emph{Proof of $\supseteq$.} Embed each share of a qubit source into the even sector of enough modes, so all reordering signs are $+1$; replace each qubit channel $\mathcal L_X$ by $\mathcal L'_X(\xi)=T_{\rm out}\mathcal L_X(V_X^\dagger\xi V_X)+\Tr[(\idm-\Pi_X)\xi]\,\tau_X$, with $V_X$ the encoding isometry of the shares of $X$, $\Pi_X=V_XV_X^\dagger$ and $\tau_X$ an even state. Both terms are completely positive and their traces add up to $\Tr\xi$; $\Pi_X$ is even and the output is twirled, so $\mathcal L'_X$ is parity covariant, hence has definite-parity Kraus operators, and it acts on the all-even source product as $T_{\rm out}\mathcal L_X$ (Lemma~\ref{lem:destring}); the fermionic network outputs $TJ(\rho)=J(\rho)$. This direction uses no property of the network: on every $\mathcal N$, a locally even $\rho$ whose image $J(\rho)$ is a qubit network state is in $\F_{\mathcal N}$. \emph{Closure.} The lemmas concern finite protocols. Let $\rho=\lim\rho_n$ be locally even, with $\rho_n$ produced by finite protocols. By the computation of Lemma~\ref{lem:twirl}, $T\rho_n$ is produced by a finite protocol and is locally even, and $\|T\rho_n-\rho\|_1=\|T(\rho_n-\rho)\|_1\le\|\rho_n-\rho\|_1$; $J$ preserves the trace norm, so $J(\rho)=\lim J(T\rho_n)$ lies in the closed set of qubit network states. The direction $\supseteq$ passes to the limit in the same way. \emph{Correlations.} Let each party apply, for each value $x$ of a local input, a parity-covariant instrument, and record its outcome $a$ in an even basis state of a register. The output is diagonal, hence locally even, and in the proof of $\subseteq$ the sources, the twirl and $D$ do not depend on the channels. Hence every distribution $p(a_Aa_B\ldots|x_Ax_B\ldots)$ obtained on a network of Theorem~\ref{thm:even} from fermionic sources is also obtained from a qubit network with shared randomness (or without it, if the fermionic network uses none), and conversely by $\supseteq$: on a known network of this kind, fermionic and qubit networks produce the same correlations. The separation exhibited by $|\Pi\rangle$ is one of states, not of correlations; and since $D$ depends on the network, the qubit simulation requires that the network be known.

\medskip\noindent\textbf{S8. Topology forces network entanglement}\par\nobreak\smallskip\noindent The identity $\Gamma_{AB}\Gamma_{BC}=0$ of the main text holds on every network.
\begin{lemma}[vanishing products]\label{thm:flux}
Let a pure Gaussian state be a network state of $\mathcal N$. Then $\Gamma_{XY}\Gamma_{YZ}=0$ whenever no source contains the parties $X$, $Y$ and $Z$. On the triangle, $\Gamma_{AB}\Gamma_{BC}=\Gamma_{BC}\Gamma_{CA}=\Gamma_{CA}\Gamma_{AB}=0$.
\end{lemma}
\noindent\emph{Proof.} For a pure Gaussian state a feasible point at $\nu=1$ has $\Gamma^{(S)}=H_S\Gamma=\Gamma H_S$ (S6), and $\Gamma^{(S)}$ has no entries outside the parties of $S$. For parties $X,Y,Z$ insert $\idm_Y=\sum_{S\ni Y}H^{(Y)}_S$: $\Gamma_{XY}\Gamma_{YZ}=\sum_{S\ni Y}\Gamma_{XY}H^{(Y)}_S\Gamma_{YZ}$, where $\Gamma_{XY}H^{(Y)}_S=\Gamma^{(S)}_{XY}$ vanishes unless $X\in S$ and $H^{(Y)}_S\Gamma_{YZ}=\Gamma^{(S)}_{YZ}$ vanishes unless $Z\in S$. Hence $\Gamma_{XY}\Gamma_{YZ}=0$ whenever no source contains $X$, $Y$ and $Z$. $\square$ For a pure Gaussian state the Majorana projector $P=\tfrac12(\idm+i\Gamma)$ is the occupied-band projector (for a number-conserving state, $G^{\mathsf T}\oplus(\idm-G)$ in the basis $(c,c^\dagger)$, $G_{jk}=\avg{c_j^\dagger c_k}$, up to a party-local basis change), and $P_{XY}=\tfrac i2\Gamma_{XY}$ for $X\neq Y$: the same products of blocks of $P$, and of $G$, vanish. For pure number-conserving Gaussian states these products vanish iff the Markov gap does \cite{Gaudin2026}; in general network entanglement persists at zero Markov gap, as in qubit GHZ states \cite{Navascues2020}. Kitaev's formula \cite{Kitaev2006} assigns to a projector $Q$ with exponentially decaying entries the integer $\nu_{\rm K}(Q)=12\pi i\sum_{j\in A,k\in B,l\in C}(Q_{jk}Q_{kl}Q_{lj}-{\rm c.c.})=-24\pi\,{\rm Im}\Tr(Q_{AB}Q_{BC}Q_{CA})$, for three regions $A,B,C$ of the plane meeting at a point, in counterclockwise order: a sum localized exponentially at the triple point. For the projector on a set of bands $\nu_{\rm K}=\frac1{2\pi i}\int\Tr(\tilde Q\,d\tilde Q\wedge d\tilde Q)$ \cite{Kitaev2006}, which is minus their Chern number in the usual convention, $\Ch=\frac1{2\pi}\int d^2k\,(\partial_{k_x}\mathcal A_y-\partial_{k_y}\mathcal A_x)$ with $\mathcal A=i\sum_n\langle u_n|\nabla_ku_n\rangle$ summed over the bands, for Bloch states $e^{ik\cdot r}u_n$. We use the latter, for the filled bands. For a number-conserving insulator the projector on the occupied states is $G^{\mathsf T}$, so $\Ch=-\nu_{\rm K}(G^{\mathsf T})=\nu_{\rm K}(G)=-24\pi\,{\rm Im}\Tr(G_{AB}G_{BC}G_{CA})$; the Haldane model of the main text, with $\zeta_i=\pm1$ on the two sublattices, sums over ordered pairs and $s_{ij}=+1$ ($-1$) for a second-neighbor hop $j\to i$ counterclockwise (clockwise) around the hexagon that contains both sites, has $\Ch=1$ for $|M|<M_c$. For the Majorana projector $P$ the sum is twice as large, ${\rm Im}\Tr(P_{AB}P_{BC}P_{CA})=-2\,{\rm Im}\Tr(G_{AB}G_{BC}G_{CA})$, the blocks $G^{\mathsf T}$ and $\idm-G$ contributing equally; both vanish for a network state. In terms of the covariance, $\Tr(\Gamma_{AB}\Gamma_{BC}\Gamma_{CA})=-8\,{\rm Im}\Tr(P_{AB}P_{BC}P_{CA})$, so $\Ch=-\tfrac{3\pi}2\Tr(\Gamma_{AB}\Gamma_{BC}\Gamma_{CA})$, the form used in the main text. Number conservation is not needed: Kitaev's formula is stated for the spectral projector of a Majorana hopping problem \cite{Kitaev2006}, here $P$, and we write $\ChM=-\nu_{\rm K}(P)=24\pi\,{\rm Im}\Tr(P_{AB}P_{BC}P_{CA})=-3\pi\Tr(\Gamma_{AB}\Gamma_{BC}\Gamma_{CA})$ for its Chern number, an integer for the ground state of every gapped local quadratic Hamiltonian. For an insulator $\ChM=2\Ch$, by the doubling above; a spinless chiral $p$-wave superconductor in its topological phase has $\ChM=\pm1$, according to its chirality. \emph{A stable form for mixed states.} Lemma~\ref{thm:flux} concerns pure states, and a mixed network state can have $\Tr(\Gamma_{AB}\Gamma_{BC}\Gamma_{CA})\neq0$. The obstruction survives wherever the state is locally pure.
\begin{theorem}[stable obstruction]\label{thm:stable}
Let $\Gamma$ be the covariance of a state in $\Ftri$, Gaussian or not, and let $\chi_B$, $\chi_C$ be orthogonal projectors in the Majorana spaces of $B$ and of $C$, with purity defects $\epsilon_X=\|\chi_X(\idm+\Gamma^2)\chi_X\|_{\rm op}$. Then
\begin{equation}
\|\chi_C\,\Gamma_{CA}\Gamma_{AB}\,\chi_B\|_{\rm op}\le\sqrt{\epsilon_B\,\epsilon_C}.
\label{eq:stab}
\end{equation}
\end{theorem}
\noindent For a pure Gaussian state $\Gamma^2=-\idm$, so $\epsilon_X=0$ with $\chi_X$ the projector on party $X$: this is Lemma~\ref{thm:flux}. The product vanishes as soon as one of the two defects does, and the constant is optimal. The proof uses the network of Theorem~\ref{thm:main}: $\Gamma_{CA}\Gamma_{AB}$ factors through the modes that $A$ discards, and the correlations of $B$ and of $C$ with these modes are bounded by their purity defects. \emph{Proof.} By Theorem~\ref{thm:main}, $\Gamma$ is feasible for the triangle at $\nu=1$, and the network of the sufficiency proof (S1) writes it as $\Gamma=V^{\mathsf T}JV$. Here $J=\bigoplus_SJ_S$, with $J_S=C_S$ of Eq.~\eqref{eq:S1source} the covariance of the shares of source $S$, is a real antisymmetric contraction by the flow bound, and $V=\bigoplus_XV_X$, where $V_X$ stacks the square roots $(H^{(X)}_S)^{1/2}$ of the two allocations of $X$: it maps the Majoranas of $X$ into its two shares, and $V_X^{\mathsf T}V_X=\sum_{S\ni X}H^{(X)}_S=\idm_X$. Write $J_{XY}$ for the block of $J$ between the shares of $X$ and those of $Y$, so that $\Gamma_{XY}=V_X^{\mathsf T}J_{XY}V_Y$. The shares of $A$ from $AB$ and from $CA$ are distinct, hence $J_{CA}J_{AB}=0$. Let $P_A=V_AV_A^{\mathsf T}$, the projector on the combinations of its shares that $A$ keeps, and $L_X=(\idm-P_A)J_{AX}V_X\chi_X$ for $X=B,C$. Since $J_{CA}=-J_{AC}^{\mathsf T}$,
\begin{equation*}
\chi_C\Gamma_{CA}\Gamma_{AB}\chi_B=\chi_CV_C^{\mathsf T}J_{CA}P_AJ_{AB}V_B\chi_B=L_C^{\mathsf T}L_B:
\end{equation*}
the correlation of $B$ and $C$ through $A$ passes through what $A$ discards. Moreover, $V^{\mathsf T}V=\idm$ gives
\begin{equation*}
\idm+\Gamma^2=V^{\mathsf T}(\idm-J^{\mathsf T}J)V+V^{\mathsf T}J^{\mathsf T}(\idm-VV^{\mathsf T})JV,
\end{equation*}
a sum of two positive matrices, and $\idm-VV^{\mathsf T}=\bigoplus_Y(\idm-P_Y)$; keeping $Y=A$ in the second, $\chi_X(\idm+\Gamma^2)\chi_X\succeq L_X^{\mathsf T}L_X$, so $\|L_X\|_{\rm op}^2\le\epsilon_X$ and \eqref{eq:stab} follows. $\square$ The constant is optimal: let $A$ receive one mode from each of two pure sources $AB$ and $CA$, keep the combination of the two with weights $\cos t$ and $\sin t$, and discard the other. In suitable bases $\Gamma_{AB}=\cos t\,\idm_2$ and $\Gamma_{AC}=\sin t\,\idm_2$; with $\chi_X=\idm_X$, $\epsilon_B=\sin^2t$, $\epsilon_C=\cos^2t$, and both sides of \eqref{eq:stab} equal $|\sin t\cos t|$. 
\begin{corollary}[large discs]\label{cor:discs}
Let $\Gamma$ be the covariance of the ground state of a gapped, local quadratic Hamiltonian on a two-dimensional lattice, number conserving or not, whose Majorana spectral projector has Chern number $\ChM\neq0$ \cite{Kitaev2006} ($\ChM=2\Ch$ for an insulator of Chern number $\Ch$; odd values occur in chiral superconductors). Cut the plane into three sectors with apex $O$. There is a radius $R_0$, explicit in $|\ChM|$, in the opening angles of the sectors, in the constants $c$, $\xi$ of the decay $|\Gamma_{xy}|\le c\,e^{-d(x,y)/\xi}$ and in lattice sums [Eq.~\eqref{eq:R0}], such that the three sectors of every disc centered at $O$ of radius $R>R_0$ have $\nus>1$: the reduced state of the disc is network entangled, and so is every state with the same covariance.
\end{corollary}
\noindent\emph{Idea.} Kitaev's sum $\Tr(\Gamma_{BC}\Gamma_{CA}\Gamma_{AB})=\sum_{b,c}\Gamma_{bc}(\Gamma_{CA}\Gamma_{AB})_{cb}$ is nonzero, so $\Gamma_{CA}\Gamma_{AB}$ has a nonzero entry, between a Majorana $b$ of $B$ and a Majorana $c$ of $C$. In the disc $D$ of radius $R$ this entry becomes the sum over the Majoranas of $A$ in $D$, which converges to it, while the purity defects of $b$ and $c$, $\epsilon_x=\sum_{y\notin D}\Gamma_{xy}^2$, vanish as $R$ grows: with $\chi_B$ and $\chi_C$ the projectors on $b$ and on $c$, \eqref{eq:stab} fails for every large enough disc. The decay of correlations turns this into the radius $R_0$. The argument needs only this nonzero entry: every pure Gaussian state of the plane that has one, topological or not, is overloaded on large discs; a nonzero Chern number guarantees the entry. $R_0$ is rigorous, not optimized: at $M=0$ the hexagon is already overloaded. Some size condition is necessary: the hexagon of the Chern insulator at $t_2=0.01t$ is a network state ($\nus=0.957$). \emph{Proof of Corollary~\ref{cor:discs}, with its radius.} Lengths are in units of the lattice spacing, $|x|$ is the distance of Majorana $x$ from $O$ and $d(x,y)$ that between two Majoranas, with $|\Gamma_{xy}|\le c\,e^{-d(x,y)/\xi}$; $\theta$ is the smallest opening angle of the sectors and $g=2\sin(\theta/2)$; at most $a(1+t)^2$ Majoranas have $|x|\le t$; and $S$, $S_0$ bound the lattice sums $\sum_xe^{-d(x,y)/2\xi}$ (for every $y$) and $\sum_xe^{-g|x|/4\xi}$. The radius is
\begin{multline}
R_0=\frac{8\xi}{\min(1,g)}\,\ln\Bigl[\frac{3\pi}{|\ChM|}\bigl(48\,c\,S^{1/2}a^{3/2}\xi^3e^{1/2\xi}\\
+c^3S^2S_0\bigr)\Bigr].
\label{eq:R0}
\end{multline}
Let $D$ be the disc, $\Pi_A$ the projector on the Majoranas of sector $A$ in $D$, and $\chi_B$, $\chi_C$ those on the Majoranas of $B$ and $C$ with $|x|\le r$, for some $r\le R$; let $n_r\le a(1+r)^2$ be the number of Majoranas with $|x|\le r$. The disc has covariance $\Gamma_D$, the block of $\Gamma$ on $D$. The global state is pure and Gaussian, so $\Gamma^2=-\idm$ and $\idm+\Gamma_D^2=\Gamma_{\bar DD}^{\mathsf T}\Gamma_{\bar DD}$, with $\Gamma_{\bar DD}$ the correlations between $D$ and its exterior $\bar D$. A Majorana of $\bar D$ is farther than $R-r$ from those of $\chi_X$, whence $\epsilon_X=\|\Gamma_{\bar DD}\chi_X\|_{\rm op}^2\le n_rc^2S\,e^{-3(R-r)/2\xi}$ [(i) below]: the disc is pure away from its edge. Consider the Kitaev sum restricted to the interior, $\kappa_r=\Tr(\chi_B\Gamma\chi_C\,\Gamma\Pi_A\Gamma\chi_B)$. If $\Gamma_D$ is the covariance of a network state, \eqref{eq:stab} and $\epsilon_C\le1$ give $|\kappa_r|\le n_r\sqrt{\epsilon_B\epsilon_C}\le n_r\sqrt{\epsilon_B}\le c\,S^{1/2}n_r^{3/2}e^{-3(R-r)/4\xi}$. For the ground state the sum over the whole sectors has modulus $|\ChM|/(3\pi)$, and every term left out involves a Majorana with $|x|>r$. A triangle with a vertex in each sector, one of them at distance $\rho$ from $O$, has perimeter at least $g\rho$, so the three correlations around it multiply to at most $c^3e^{-g\rho/\xi}$; summing over the triangles gives $|\kappa_r|\ge|\ChM|/(3\pi)-c^3S^2S_0\,e^{-gr/4\xi}$ [(ii) and (iii) below]. At $r=R/2$ the two bounds contradict each other for $R>R_0$ [(iv)]: the covariance of the disc is infeasible, which certifies every state that has it (Theorem~\ref{thm:main}). $\square$ \emph{Discs: the estimates of Corollary~\ref{cor:discs}.} The notation is that of the proof; sums over $x$ run over the Majoranas of the plane, and $S$, $S_0$, $a$ are finite for any lattice. The Kitaev sum over the whole sectors is $\kappa=\sum_{j\in A,k\in B,l\in C}\Gamma_{jk}\Gamma_{kl}\Gamma_{lj}=\Tr(\Gamma_{AB}\Gamma_{BC}\Gamma_{CA})$, equal to $-\ChM/(3\pi)$ for $A,B,C$ counterclockwise by the relations above. (i) \emph{Purity.} $\chi_X$ projects on at most $n_r$ Majoranas $y$, with $|y|\le r$, and every $x\in\bar D$ has $|x|>R$, so $d(x,y)>R-r$ and, the operator norm being at most the Hilbert--Schmidt norm,
\begin{align*}
\epsilon_X&=\|\Gamma_{\bar DD}\chi_X\|_{\rm op}^2\le\sum_y\sum_{x\in\bar D}\Gamma_{xy}^2\\
&\le c^2\sum_y\sum_{x\in\bar D}e^{-3d(x,y)/2\xi}\,e^{-d(x,y)/2\xi}\\
&\le n_rc^2S\,e^{-3(R-r)/2\xi}.
\end{align*}
(ii) \emph{Geometry.} Let $j$, $k$, $l$ lie in the three sectors, let $v$ be the one farthest from $O$, at distance $\rho$, and let $\phi_1\ge\phi_2$ be the angles between $Ov$ and the two edges of its sector, whose opening is $\phi_1+\phi_2\ge\theta$. Let $u$ be the vertex in the sector beyond the first edge and $w$ the third one. Seen from $O$, every direction of the sector of $u$ makes an angle of at least $\min(\phi_1,\phi_2+\theta')\ge\theta/2$ with $Ov$, $\theta'\ge\theta$ being the opening of the sector of $w$. The distance from $v$ to a ray from $O$ at angle $\psi$ is $\rho\sin\psi$ for $\psi\le\pi/2$ and $\rho$ beyond, and $\theta/2\le\pi/3$, hence $d(v,u)\ge\rho\sin(\theta/2)$. By the triangle inequality the perimeter obeys $p=d(v,u)+d(u,w)+d(w,v)\ge2d(v,u)\ge g\rho$. (iii) \emph{Localization.} Also $p\ge d(v,u)+d(v,w)$, so
\begin{align*}
|\Gamma_{jk}\Gamma_{kl}\Gamma_{lj}|&\le c^3e^{-p/\xi}\\
&\le c^3e^{-d(v,u)/2\xi}\,e^{-d(v,w)/2\xi}\,e^{-g|v|/2\xi}.
\end{align*}
Summing over $u$ and $w$, then over $v$ with $e^{-g|v|/2\xi}\le e^{-g|v|/4\xi}$, shows that $\kappa$ converges absolutely, that $|\ChM|/(3\pi)=|\kappa|\le c^3S^2S_0$, and that the terms with $|v|>r$, for which $e^{-g|v|/2\xi}\le e^{-g|v|/4\xi}e^{-gr/4\xi}$, add up to at most $c^3S^2S_0\,e^{-gr/4\xi}$. The terms of $\kappa$ absent from $\kappa_r$ have $|j|>R$, $|k|>r$ or $|l|>r$, hence $|v|>r$, so $|\kappa_r|\ge|\ChM|/(3\pi)-c^3S^2S_0\,e^{-gr/4\xi}$. (iv) \emph{Radius.} At $r=R/2$, $n_r^{3/2}\le a^{3/2}(1+R/2)^3\le48\,a^{3/2}\xi^3e^{1/2\xi}e^{R/4\xi}$ (from $z^3\le6e^z$ at $z=(1+R/2)/2\xi$), so the bound for network states is at most $48\,c\,S^{1/2}a^{3/2}\xi^3e^{1/2\xi}e^{-R/8\xi}$, and the correction of (iii) is $c^3S^2S_0\,e^{-gR/8\xi}$. Their sum is below $|\ChM|/(3\pi)$ for $R>R_0$ of Eq.~\eqref{eq:R0}, whose logarithm is positive by (iii); then no network state has the covariance of the disc. For $120^\circ$ sectors $g=\sqrt3$ and $\min(1,g)=1$. On the discs of Table~\ref{tab:discN} Kitaev's sum, evaluated with $G$ of the infinite lattice, converges to $\Ch$ ($0.9992$ at 156 sites for the Haldane model). \emph{What the Chern number adds.} (a) In a pure Gaussian state of the plane $\sum_y\Gamma_{xy}^2=1$ for every Majorana $x$, so the covariance of a disc $D$ has $\|\Gamma_D\|_{\rm op}^2\ge\sum_{y\in D}\Gamma_{xy}^2\to1$ as $D$ grows: by Eq.~\eqref{eq:norm}, $\nus\ge\|\Gamma_D\|_{\rm op}\to1$ in every phase: if arbitrarily large discs are network states, their loads tend to one, the value for an atomic insulator. (b) By the idea of Corollary~\ref{cor:discs}, the overload of large discs needs only one nonvanishing entry of $\Gamma_{CA}\Gamma_{AB}$, or of a cyclic image: every pure Gaussian state of the plane with such an entry is overloaded on all large enough discs about the apex. This is the generic situation, also for trivial insulators (Fig.~\ref{fig:haldane}, Table~\ref{tab:discM}); a nonzero $\ChM$ excludes the exception and, with the decay of correlations, gives the radius $R_0$. (c) For the infinite plane, ``network entangled across the three sectors'' is meant through finite regions: discarding the modes outside a disc is a local channel, so a network state would restrict to a network state of every disc, which Corollary~\ref{cor:discs} excludes. (d) For pure states of spins the Markov gap vanishes exactly on sums of triangle states \cite{Zou2021}, and it is nonzero in chiral states \cite{Siva2022,Liu2022}. The modular commutator of a disc \cite{Kim2022} is nonzero in chiral states as well; for non-interacting fermions the proposals that extract the Hall conductances from entanglement Hamiltonians are proved in Ref.~\cite{Fan2023}. Those quantities are entropic. The statements here concern the preparation from independent pair sources, in the fermionic network notion; they are proved for every quadratic Hamiltonian with $\ChM\neq0$, including the mixed states of finite discs. \emph{Trivial insulators can be overloaded.} For two layers stacked party by party, $\nus(\Gamma_1\oplus\Gamma_2)=\max(\nus(\Gamma_1),\nus(\Gamma_2))$: direct sums of the layers' sources and allocations are feasible for the stack at the larger $\nu$, and compressing a feasible decomposition of the stack with the party-local projector onto one layer is feasible for that layer at the same $\nu$. Tile the plane with disconnected trimers, the orbital $|W_3\rangle$ of each being occupied, with exactly one trimer having a site in each sector. This insulator is gapped and trivial; the covariance of a disc containing that trimer is a direct sum whose other summands lie on at most two parties, of load at most one, so $\nus=5/3$ at every size. The value of the load is thus not universal. Its infimum over Gaussian unitaries on finitely many sites is universal (Theorem~\ref{thm:quant}): here a unitary on the trimer at the apex removes the overload. \emph{Theorem~\ref{thm:stable} on the discs of Fig.~\ref{fig:sizes}.} With $\chi_X$ on the sites of sector $X$ within half the radius of the disc (18 sites per sector at 192 sites), the two sides of \eqref{eq:stab} are $0.287$ and $0.0021$ at $M=0$, deep in the Chern phase, and $0.022$ and $0.0006$ at $M=3t$, in the trivial phase: the inequality is violated in both phases, in agreement with the loads of Table~\ref{tab:discM} ($1.2949$ and $1.0265$). These are singular values of blocks of the covariances for which the loads were certified.

\medskip\noindent\textbf{S9. Lift to odd operators (Theorem~\ref{thm:lift}, Proposition~\ref{prop:bilift})}\par\nobreak\smallskip\noindent
\emph{Setting.} Let $(O_\mu)_{\mu\in I_X}$ be Hermitian odd operators supported on the modes of party $X$, $I=\bigsqcup_XI_X$, and $T_{\mu\nu}=\avg{O_\mu O_\nu}_\rho$. $T$ is a Gram matrix, hence Hermitian and $\PSD$; $T=G+iK$ with $G=\tfrac12\avg{\{O_\mu,O_\nu\}}$ real symmetric and $K$ real antisymmetric. Odd operators of different parties anticommute, so $G=\bigoplus_XG_X$ is block diagonal in the parties. For the Majoranas, $G=\idm$ and $K=-\Gamma$. The lifted program is \eqref{eq:sdp} with $\idm_X\to G_X$ and $\Gamma\to-K$, so that the Majoranas return \eqref{eq:sdp} itself; its value is the lifted load $\nus(T)$ ($+\infty$ if infeasible; the sign is immaterial, feasibility for $K$ and for $-K=K^{\mathsf T}$ being exchanged by transposition). Networks cover every party (a party without a share receives a singleton source, its local preparation), and product channels are the products of the even dilations of S1.

\emph{The hierarchy, level by level.} Fix an odd integer $d$. \emph{Operators.} For each party $X$ and each choice $a_1<\dots<a_j$ of an odd number $j\le d$ of its $m_X$ Majoranas, take $O=i^{j(j-1)/2}\eta_{a_1}\cdots\eta_{a_j}$; the phase makes it Hermitian, $O^2=\idm$, and these monomials are orthonormal for $2^{-N}\Tr(A^\dagger B)$. Party $X$ has $\sum_{j\,{\rm odd},\,j\le d}\binom{m_X}{j}$ of them: its $m_X$ Majoranas at $d=1$, $m_X+\binom{m_X}{3}$ operators at $d=3$, and all its $2^{m_X-1}$ odd monomials once $d\ge m_X-1$. \emph{Data.} $T_{\mu\nu}=\avg{O_\mu O_\nu}$. The product of two of the monomials is a monomial of degree at most $2d$ times $\pm1$ or $\pm i$, so level $d$ uses the correlators of at most $2d$ Majoranas. Two monomials either commute, and their entry is real and belongs to $G$, or anticommute, and it is imaginary and belongs to $iK$; those of different parties anticommute, so $G=\bigoplus_XG_X$, with unit diagonal, and all the correlations between parties are in $K$. \emph{Tests.} For networks, solve \eqref{eq:sdp} with $\idm_X\to G_X$ and $\Gamma\to-K$: $\nus(T)>1$ certifies $\rho\notin\F_{\mathcal N}$ (Theorem~\ref{thm:lift}). For biseparability (Proposition~\ref{prop:bilift}), solve the relaxed test of Part (ii) below, a semidefinite feasibility problem: if it is infeasible, $\rho$ is GME. \emph{Order.} The operators of level $d-2$ are among those of level $d$, and the restriction of a feasible point to a subfamily is feasible, so a state certified at one level is certified at every higher one; level~1 is the covariance test of Theorems~\ref{thm:main} and \ref{thm:gme}. A rotation $\eta'_a=\sum_bR_{ab}\eta_b$ of the Majoranas of a party maps the monomials of degree $j$ to real combinations of the monomials of degree $j$, with an orthogonal matrix, the $j$th compound matrix of $R$ (products with a repeated index cancel because $RR^{\mathsf T}=\idm$); each level is therefore the same test in every Majorana basis of the parties [(a) below, and Part (ii) for the biseparable load]. At the last level each party has a basis of its Hermitian odd operators, so no family of single-party odd operators certifies more [by (a) below; for biseparability because $R\,M^{(c)}R^{\mathsf T}$ has the three properties of Part (ii) below for the operators $\sum_\nu R_{\mu\nu}O_\nu$], and the loads are invariant under all local unitaries (Part (ii) below). The hierarchy has finitely many levels and is not complete [(c), (d) below].

\emph{Partial families.} Complete levels are a convenience. Theorem~\ref{thm:lift} holds for any family of Hermitian odd operators, each of one party, and both programs keep their form: their matrices have the size of the family, and only the correlators $\avg{O_\mu O_\nu}$ of its own pairs enter (for monomials, with one unknown $y^{(c)}_e$ for each even monomial that occurs among the products). A level may thus be extended by selected monomials of higher degree. The restriction of a feasible point to a subfamily being feasible, the extended family certifies every state that the level certifies, and none that the complete level containing it does not. The tests depend on a family only through the real span of its operators in each party [(a) below]. Unlike a complete level, a partial family is in general not the same test in every Majorana basis of the parties, and a symmetry reduces its programs provided it maps that span to itself. The operators of charges $\pm q$ of the Hubbard ring (Symmetry reduction, below) are such a family, and the pair $q=\pm(1,0)$ sets the network thresholds.

\emph{Part (i): proof of Theorem~\ref{thm:lift}.} It is the proof of necessity of S1, in which the Clifford relations entered once, to make the Gram matrix of the pulled-back Majoranas equal to $\idm-i\Gamma$. Fix one term of the mixture, dilate the channels and count each ancilla with a source of its party, as there. The pulled-back operators $\tilde O_\mu=U_X^\dagger O_\mu U_X$ are Hermitian and odd on the inputs of $X$, because $U_X$ is parity preserving, and $T_{\mu\nu}=\avg{\tilde O_\mu\tilde O_\nu}$ in the product $\sigma$ of the sources, the unitaries of the other parties being even. By the lemma (patterns) of S1, with the $\tilde O_\mu$ as the operators $A_a$, $T=\sum_Q\mathcal M^Q$, where each $\mathcal M^Q\PSD$ has a real part block diagonal in the parties and is supported on the parties $V_Q$ common to the sources of $Q$. Choose a source $s(Q)\in Q$ for each $Q$ and let $H_S+iK^{(S)}=\sum_{s(Q)=S}\mathcal M^Q$, with $H_S$ and $K^{(S)}$ real: it is $\PSD$ and supported on the parties of $S$, because $V_Q\subseteq s(Q)$; $H_S$ is block diagonal in the parties; and the sum over the sources is $T=G+iK$, so that $\sum_{S\ni X}H^{(X)}_S=G_X$ and $\sum_SK^{(S)}=K$. This is a feasible point at $\nu=1$ (for $K$, and for $-K$ by transposition). $T(\rho)$ is linear and continuous in $\rho$ and the feasible set at $\nu=1$ is a closed convex cone (feasible points are bounded by $0\preceq H^{(X)}_S\preceq G_X$ and $|K^{(S)}_{ij}|\le\sqrt{(H_S)_{ii}(H_S)_{jj}}$), so mixtures and trace-norm limits inherit feasibility. $\square$

\emph{Part (ii): biseparability, proof of Proposition~\ref{prop:bilift}.} Let $\rho=\sum_cw_c\rho_c$ with probabilities $w_c$ and $\rho_c$ separable across the cut $c$, a mixture of products of physical states of its two sides. $T$ is linear in $\rho$, so $T(\rho)=\sum_cw_cM^{(c)}$ with $M^{(c)}=T(\rho_c)$, that is, $M^{(c)}_{\mu\nu}=\Tr(\rho_cO_\mu O_\nu)$. $M^{(c)}$ is a Gram matrix, hence $\PSD$, and its entries between the two sides of $c$ vanish: in a product state the mean value of $O_\mu O_\nu$, with $O_\mu$ on one side and $O_\nu$ on the other, is the product of the two mean values, and an odd operator has zero mean in a physical state; a mixture of products inherits both properties. $\square$ \emph{The relaxed test.} The states $\rho_c$ are not known. The test keeps three properties of the matrices $M^{(c)}$: they are $\PSD$; they have no entries across $c$; and their entries are the values on the products $O_\mu O_\nu$ of one linear functional, $\varphi_c=\Tr(\rho_c\,\cdot\,)$, with $\varphi_c(\idm)=1$. For odd monomials, $O_\mu O_\nu=c_{\mu\nu}E_e$ with $E_e$ a Hermitian even monomial and $c_{\mu\nu}\in\{\pm1,\pm i\}$, so $M^{(c)}_{\mu\nu}=c_{\mu\nu}y^{(c)}_e$ with one real unknown $y^{(c)}_e$, in the role of $\avg{E_e}$ in $\rho_c$, per even monomial and $y^{(c)}_0=1$ for $E_0=\idm$: real entries on commuting pairs, imaginary ones on anticommuting pairs, equal entries for equal products. The test asks whether $T=\sum_cw_cM^{(c)}$ for some weights $w_c\ge0$ and such matrices: a semidefinite feasibility problem, linear in the variables $w_c$ and $w_cy^{(c)}_e$. If it is infeasible, $\rho$ is GME; feasibility does not prove biseparability [(d) below]. For the Majoranas ${\rm Re}\,M^{(c)}=\idm$ and ${\rm Im}\,M^{(c)}$ is free, which is Theorem~\ref{thm:gme}. The load adds identity: minimize $\nu=\sum_cw_c$ subject to $\sum_cw_cM^{(c)}=T+(\nu-1)\idm$. At $d=1$ this is $\nus^{\rm GME}$ of Theorem~\ref{thm:gme}; white noise rescales it, $\nu(T(p))=(1-p)\,\nu(T)$ with $T(p)=(1-p)T+p\idm$ for orthonormal monomials, so $p_c=1-1/\nu$ at every level. The identity is an admissible $M^{(c)}$, so the relaxed test is passed iff $\nu\le1$. A dual witness is a Hermitian $W$ with $\Tr W=1$ that is nonnegative on the admissible matrices of every cut: then $\nu\ge1-\Tr(WT)$. Restricting a feasible point to a subfamily keeps it feasible, so the loads of both parts are non-decreasing in the family, and since local unitaries map the odd space of a party, spanned by its odd operators, to itself, the full-odd-space loads are invariant under them: the network load for any basis, by the congruence of (a) below; the biseparable load for a trace-orthonormal basis, which a local unitary rotates orthogonally, leaving the shift by $\idm$ in place. Flagged $W_3$ (defined below, under ``Covariance-blind network entanglement''): biseparable load $1/3$ at $d=1$ ($p_c=0$) and load $2$ at $d=3$ ($p_c=1/2$), the values of $|W_3\rangle$; flagged $W_4$: $p_c=0$ at $d=1$ and $1/3$ at $d=3$, the value of $|W_4\rangle$. These values are exact: by the invariance just shown the lift of the flagged state is that of $|W_k\rangle$ with maximally mixed flags; with one signal mode per party the Gram matrix of a state $\rho$ with such flags is $\idm+L(\Gamma)$, $L$ linear in its covariance; and a decomposition $\Gamma=\sum_cw_c\Gamma_c$ into covariances of products $\rho_c$ across the cuts gives $\sum_cw_cT(\rho_c\otimes{\rm flags})=T+(\nu-1)\idm$ with $\nu=\sum_cw_c$. $|T_4\rangle$: $p_c$ from $(17-6\sqrt2)/14\simeq0.608$ to $0.6665$ at $d=3$ for $6{+}3{+}3$ modes, and on four parties from $3/8$ to $0.4192$ at $d=3$ and $0.4240$ at $d=5$, the full odd space of a three-mode party; the values at $d=1$ are exact (S5), and each lifted value is bracketed to four decimals by an exact feasible point above it and a dual witness below it, checked by eigenvalue computations alone, as for the network lift below.

\emph{Consequences.} (a) If $O'_\mu=\sum_\nu R_{\mu\nu}O_\nu$ with $R$ real and party local, a feasible point for $T$ maps by congruence to one for $RTR^{\mathsf T}$, so the lifted load of any family is at most that of a basis of the Hermitian odd operators of each party ($2^{m_X-1}$ of them, $m_X$ the number of Majoranas of $X$), the strongest test of this form, and the odd monomials of degree $\le d$ give a hierarchy $\nus(T^{(1)})\le\nus(T^{(3)})\le\dots$, with $d=1$ Theorem~\ref{thm:main}. (b) One mode per party: the odd operators of $X$ are its two Majoranas and the lift is empty, so the $|W_k\rangle$ row of Table~\ref{tab:cmp} cannot be improved by any family of single-party odd operators. (c) The criterion is one sided: if the odd correlators between every two parties vanish, as for states commuting with every $P_X$, then $T$ is that of the product of the party marginals, a network state and a biseparable one, and both programs are feasible, while Theorem~\ref{thm:even} shows that many such states are not network states; and the Gram matrix contains only two-party products of local odd operators, so correlations that appear only in products of operators of three or more parties are invisible too. (d) The relaxed test is incomplete for a second reason, distinct from (c): no correlator is missing, but the positivity it imposes on the moments it uses is weaker than that of a state. The matrices $M^{(c)}$ of a feasible point need not be Gram matrices of states, and a state can pass at the last level although an observable built from the entries of its own Gram matrix certifies GME. Take three parties of two modes, $B^{XY}_j=i\eta_{Xj}\eta_{Yj}$ for $j=1,2,3$, $H_{XY}=B^{XY}_1+B^{XY}_2+B^{XY}_3-B^{XY}_1B^{XY}_2B^{XY}_3$ and $H=H_{AB}+H_{AC}+H_{BC}$. The $B^{XY}_j$ commute and square to $\idm$, so $H_{XY}$ has the eigenvalues $\pm2$. Each term of $H$ is the product of an odd operator of one party and an odd operator of another: $\avg{H}$ is a combination of entries of $T$, and in a state separable across $A|BC$ the terms of $H_{AB}$ and $H_{AC}$ have zero mean, so $\avg{H}\le2$ in every biseparable state. The largest eigenvalue of $H$ is $2\sqrt6$, eightfold; with $P_+$ its projector, the physical state $\rho=P_+/16+\idm/128$ has $\avg{H}=\sqrt6>2$ and is GME. Its Gram matrix for the eight odd monomials of each party is the identity within the parties, with $\avg{\eta_{Xj}\eta_{Yj}}=-i\sqrt6/9$ ($X<Y$, $j\le3$) and their conjugates as its only entries between them. Its biseparable load is $\sqrt6/3<1$ at the last level, as at the first: the covariance gives $\nus^{\rm GME}=\sqrt6/3$ (Theorem~\ref{thm:gme}; the block between $Y$ and $Z$ can be carried by the cut $X|YZ$ alone), a lower bound, attained with $w_c=\sqrt6/9$ and, for the cut $X|YZ$, $M^{(c)}$ equal to the identity plus the entries $-i$ at $(\eta_{Yj},\eta_{Zj})$, $Y<Z$, and their conjugates, of eigenvalues $0$, $1$ and $2$. This $M^{(c)}$ gives $H_{YZ}$ the value $3$: it is not the Gram matrix of a state. Positivity of $\varphi_c$ on the even operators of each side, which the relaxed test does not impose, excludes it.

\begin{table}[t]
\caption{White-noise thresholds as in Table~\ref{tab:cmp}, for the trimer tetrahedron $|T_4\rangle$ (S5) and the Dicke state $|D_{6,3}\rangle$. At $k=3$ two vertices of $|T_4\rangle$ are merged into one party; the six modes of $|D_{6,3}\rangle$ are split $2{+}2{+}2$ and $2{+}2{+}1{+}1$; net: network.}
\label{tab:few}
\begin{ruledtabular}
\begin{tabular}{lcccc}
 & \multicolumn{2}{c}{$k=3$} & \multicolumn{2}{c}{$k=4$}\\
 & GNME & GME & GNME & GME\\
\hline
$|T_4\rangle$ & $2/5\,{\to}\,0.51$ & $0.60\,{\to}\,0.66$ & net & $3/8\,{\to}\,0.41$\\
$|D_{6,3}\rangle$ & $0.055\,{\to}\,0.19$ & $0.44\,{\to}\,0.61$ & $0.055\,{\to}\,0.13$ & $0.26\,{\to}\,0.35$\\
\end{tabular}
\end{ruledtabular}
\end{table}

\emph{White noise.} In Table~\ref{tab:cmp} each party holds one mode of $|W_k\rangle$; Table~\ref{tab:few} lists two further few-mode states. For three parties $|T_4\rangle$ has two vertices grouped into $A$ ($6{+}3{+}3$ modes); for four parties each party holds one vertex (three modes), and the sources are the four triples, as for every four-party entry. For $\rho_p=(1-p)\rho+p\,\idm/2^N$ and the Hilbert--Schmidt orthonormal monomials, $G(p)=(1-p)G+p\idm$ and $K(p)=(1-p)K$. At $d=1$, $\nus$ is homogeneous in $K$ at fixed $G=\idm$ and $p_c=1-1/\nus$. At $d\ge3$ the capacity and the flow scale differently, but the certified threshold is still one SDP: the feasible noise values at $\nu=1$ form an interval $[p_c,1]$ (convex, and $p=1$ gives $T=\idm$), so $p_c=\min\{p\in[0,1]:\text{feasible at }\nu=1\text{ with }G(p),K(p)\}$, $p$ entering only through the affine right-hand sides. For $|T_4\rangle$ on three parties ($232$, $26$, $26$ odd monomials at $d=3$), $\nus=5/3$ at $d=1$ (S5) and, to the accuracy of the solver, at $d=3$, while $p_c$ rises from $2/5$ to $0.511$. This value is certified independently of the solver: at $p=0.5109$ an explicit allocation and flow (all equalities exact, each $H_S+iK^{(S)}$ with smallest eigenvalue above $10^{-5}$) is feasible at $\nu=1$, and at $p=0.5108$ an explicit witness for the dual \eqref{eq:dual} lifted in the same way ($\Gamma\to-K(p)$, $\sum_X\Tr Y_X\to\sum_X\Tr[Y_XG_X(p)]$) has value $1.0001>1$; both are checked by eigenvalue computations alone, so $0.5108<p_c\le0.5109$. On $\mathcal N_4$, where $|T_4\rangle$ is a network state, its lifted load is $1$ at $d=1$, $3$ and $5$ (the full odd space of a three-mode party), as Theorem~\ref{thm:lift} requires. The Dicke state $|D_{6,3}\rangle$ is the equal superposition of the $20$ configurations $(c_1^\dagger)^{n_1}\cdots(c_6^\dagger)^{n_6}|0\rangle$ of three fermions in six modes. It is invariant under the cyclic shift of the modes, and the matrix $Q_{ij}=2\avg{c_i^\dagger c_j}-\delta_{ij}$ of its covariance is $\tfrac35(S+S^{\mathsf T})-\tfrac15S^3$, with $S$ the shift matrix; its eigenvalues are $\pm1$ and, twice each, $\pm\tfrac45$, so $\Gamma^2\neq-\idm$ and the state, being pure, is not Gaussian. The parties hold the modes $\{1,2\},\{3,4\},\{5,6\}$ for $k=3$ and $\{1,2\},\{3,4\},\{5\},\{6\}$ for $k=4$; the cubic monomials complete the odd space of a two-mode party, so $d=3$ is the last level. At $d=1$, $\nus=1.058$ and $p_c=0.0551$ for both splits; at $d=3$, $p_c=0.1984$ and $0.1344$. The biseparable thresholds rise from $0.4444$ to $0.6149$ ($k=3$) and from $0.2632$ to $0.3578$ ($k=4$). Each threshold is bracketed within $2\times10^{-4}$ by an exact feasible point above it and a dual witness below it, checked as above.

\emph{The Hubbard ring.} $H=-t\sum_{j=1}^{L}\sum_\sigma(c^\dagger_{j\sigma}c_{j+1,\sigma}+{\rm h.c.})+U\sum_jn_{j\uparrow}n_{j\downarrow}$ with $L=12$ sites at $U=4t$, with $N_\uparrow=N_\downarrow=6$ (half filling, $n=1$) or $N_\uparrow=N_\downarrow=3$ (quarter filling, $n=\tfrac12$). The boundary condition is the closed-shell one: antiperiodic, $c_{L+1,\sigma}=-c_{1\sigma}$, for $n=1$ and periodic, $c_{L+1,\sigma}=c_{1\sigma}$, for $n=\tfrac12$. At $U=0$ the ground state is then a single Slater determinant, a Gaussian state that Theorem~\ref{thm:main} decides, and at $U=4t$ it is a nondegenerate singlet, obtained by exact diagonalization at fixed $N_\uparrow$, $N_\downarrow$ (dimension $853\,776$ at half filling) with residual $\|H\psi-E_0\psi\|\le2\times10^{-13}\,t$; the next level of the sector lies $0.32t$ ($n=1$) and $0.47t$ ($n=\tfrac12$) above. The parties are $k$ arcs of $12/k$ consecutive sites, on the triangle for $k=3$ and with the four triples as sources for $k=4$. \emph{Half filling.} The covariance certifies no network entanglement: $\nus=0.8294$ ($k=3$) and $0.8285$ ($k=4$, the value of $\|\Gamma\|_{\rm op}$), so by Theorem~\ref{thm:main} $\Gamma$ is the covariance of a network state; the biseparable loads are $1.5671$ and $1.0565$. At level~3 the network thresholds are $0.0972<p_c\le0.0974$ for three arcs and $0.0072<p_c\le0.0073$ for four (lifted loads $1.0689$ and $1.0070$ without noise; white noise also changes the capacities $G_X$, so $p_c\neq1-1/\nu$ for the network lift). The biseparable thresholds rise from $0.3619$ to $0.4743$ ($k=3$) and from $0.0535$ to $0.2189$ ($k=4$). \emph{Quarter filling.} $\nus=1.1342$ and $1.0425$; the network thresholds rise from $0.1183$ to $0.5397$ ($k=3$) and from $0.0408$ to $0.3356$ ($k=4$), the biseparable ones from $0.4697$ to $0.7392$ and from $0.2876$ to $0.4582$. Every lifted threshold is bracketed within $2\times10^{-4}$ by an exact feasible point above it and a dual witness below it, checked by eigenvalue computations alone, as above. Tables~\ref{tab:cmp} and \ref{tab:few} give the thresholds rounded down to the hundredth ($0.097$, $0.007$ and $0.055$: to the thousandth; the quarter-filled ring is not in Table~\ref{tab:cmp}). The certificates refer to the correlators of the computed ground-state vectors, whose residuals $\|(H-E_0)\psi\|$ are of order $10^{-13}t$; the exact ground states are not enclosed. \emph{The other boundary condition.} The periodic half-filled ring is an open shell at $U=0$, its two momentum states at $\pm\pi/2$ staying half filled at every $U$, with a nondegenerate singlet ground state for $U>0$. At $U=4t$ it has $\nus=0.8304$ for both splits, network thresholds $0.0435<p_c\le0.0437$ (three arcs) and $0.0003<p_c\le0.0004$ (four arcs) at level~3, and biseparable thresholds that rise from $0.3383$ to $0.4338$ and from $0.0088$ to $0.1812$: the certificate at half filling is not an effect of the shell. The antiperiodic quarter-filled ring has a triplet ground state and is not considered. \emph{Interaction.} At half filling the chain is a Mott insulator for every $U>0$ \cite{LiebWu1968}, yet the covariance of three arcs certifies at weak coupling: on the closed-shell rings its load is $1.255$, $1.136$, $0.829$, $0.579$ at $U/t=0,2,4,8$ for $n=1$, and $1.260$, $1.209$, $1.134$, $1.038$, $1.001$ at $U/t=0,2,4,8,12$ for $n=\tfrac12$. Whether the covariance certifies is thus set by $U/t$ and the filling, not by the insulating character. As $U/t\to\infty$ at $n=1$ each site holds one electron: the state commutes with the local parities, its correlators between odd operators of different arcs vanish, and no level of the lift certifies; for three arcs the question is then the qubit one of Theorem~\ref{thm:even}, for the ground state of the Heisenberg ring.

\emph{Symmetry reduction.} A four-site party has $16+560$ odd monomials of degree at most three. The particle numbers $N_\uparrow$ and $N_\downarrow$ are sums of party-local terms and the state is an eigenstate of both, so a feasible point of either lifted program, averaged over the two $U(1)$ groups, is again feasible and is block diagonal in the charge $q=(\Delta N_\uparrow,\Delta N_\downarrow)$ of the operators. For the operators $A_\alpha$ of charge $q$, each of one party, let $T^+_{\alpha\beta}=\avg{A_\alpha^\dagger A_\beta}$, $T^-_{\alpha\beta}=\avg{A_\beta A_\alpha^\dagger}$, $G=(T^++T^-)/2$ and $Q=(T^+-T^-)/2$; $G$ has no entries between parties. The blocks $q$ and $-q$ of $H_S+iK^{(S)}$ become $h_S\pm Q_S\PSD$ with $\sum_{S\ni X}h^{(X)}_S=G_X$ and $\sum_SQ_S=Q$, the number-conserving program of S6 with $G_X$ in place of the identity. The lifted network program is feasible iff this program is feasible for every pair $\pm q$, and $p_c$ is the largest of their thresholds. The sector $q=(1,0)$, with $92$ operators per four-site party and $39$ per three-site party, sets each network threshold above. It is spanned by $c^\dagger_{a\uparrow}$ and $c^\dagger_{a\uparrow}c^\dagger_{b\sigma}c_{c\sigma}$ with $a,b,c$ in the party ($4+64+24$ operators for four sites): an electron, bare or dressed by a particle--hole pair of its arc. The translation that permutes the arcs, with the boundary sign on the antiperiodic ring, makes the sources equivalent, so one of them carries the variables. The biseparable program reduces in the same way, with its sectors coupled by the functional of Part (ii). On rings of four and six sites the reduced and unreduced programs agree to $10^{-8}$, and the certificates of the $12$-site rings are checked in the unreduced form of Theorem~\ref{thm:lift}. The correlators of the $12$-site rings were recomputed by a second program, with another mode ordering and another eigensolver; the two agree to $10^{-13}$.

\emph{Beyond the cubic level.} The cubic thresholds are far below the last level. On the half-filled ring with three arcs, adding to level~3 the monomials of degree five on two sites of an arc, then on three, raises the certified threshold from $0.0972<p_c\le0.0974$ to $0.2409<p_c\le0.2410$ and to $0.3699<p_c\le0.3701$ (periodic ring: $0.1120<p_c\le0.1121$ and $0.2155<p_c\le0.2157$); with four arcs the complete level~5 gives $0.0431<p_c\le0.0432$ (periodic: $0.0028<p_c\le0.0029$). Monomials are a poor basis for this state. Let $\rho_X=\sum_a\lambda_a|a\rangle\langle a|$ be the reduced state of an arc, with eigenvectors of definite charges. The operators $|a\rangle\langle b|+{\rm h.c.}$ and $i(|a\rangle\langle b|-{\rm h.c.})$, for $a$ and $b$ of opposite parity, are a basis of the Hermitian odd operators of $X$, that is, the last level; in this basis $G_X$ is diagonal, with entries $\lambda_a+\lambda_b$, and stays so under white noise. We keep the eigenvectors with $\lambda_a\ge10^{-6}$ ($128$ of the $256$; the others weigh less than $2\times10^{-5}$ in all), rank their pairs in each charge sector by $\lambda_a+\lambda_b$, the pairs between two groups of degenerate eigenvectors being taken together, go down this list until $5\%$ of the pairs of the sector are reached, and keep a pair of groups in every sector once one sector has reached it. This partial family ($358$ of the $3{,}920$ operators $|a\rangle\langle b|$ of charge $(1,0)$ of a four-site arc, $1{,}442$ of $16{,}384$ in all) certifies $0.6787<p_c\le0.6789$ (periodic ring: $1{,}428$ pairs, $0.4955<p_c\le0.4958$). The network entanglement of the half-filled ring thus withstands more than two thirds of white noise, seven times the cubic value of Table~\ref{tab:cmp}. The last level itself, all $16{,}384$ pairs of an arc, is an eigenvalue problem by the flux form of S11: it gives $0.6801<p_c\le0.6802$ (periodic ring: $0.4979<p_c\le0.4980$; quarter filling, periodic: $0.8842<p_c\le0.8843$, against $0.5397<p_c\le0.5398$ at level~3), the lower ends from one vector and one flux, the upper ends from positivity on a grid of fluxes with a second-order bound between its points. The partial families carry more than $99.5\%$ of the last-level thresholds. On a ring of nine sites ($N_\uparrow=N_\downarrow=3$, periodic, $U=4t$, three arcs), where the last level, with $2{,}048$ operators per arc, can be solved, it gives $0.6583<p_c\le0.6585$, against $0.4233<p_c\le0.4234$ at level~3 and $0.6052<p_c\le0.6053$ at level~5. Every bracket is certified as above, in the unreduced form of its family. The Gram matrices of the two 12-site eigenbasis families were recomputed by a second program that shares no code with the first (another mode ordering, its own ground state and reduced states): the two agree to $10^{-11}$, and both certificates hold on the recomputed matrices.

\emph{Covariance-blind network entanglement.} Let $|W_k\rangle$ occupy one signal mode $x$ per party $X$, adjoin to each party a flag mode $x'$ in the maximally mixed state, and apply the local unitary $V=\prod_XV_X$, $V_X=(-1)^{n_xn_{x'}}$: $\rho_k=V\bigl(|W_k\rangle\langle W_k|\otimes\idm/2^k\bigr)V^\dagger$. In the Heisenberg picture $V_X$ multiplies the Majoranas of $x$ by the flag parity $P_{x'}=1-2n_{x'}$ and those of $x'$ by $P_x$. Since $\langle P_{x'}\rangle=0$ and the flags are local, every inter-party block of $\Gamma(\rho_k)$ vanishes: the covariance is that of a product state, $\nus=1-2/k$, and no covariance criterion certifies anything. The dressed Majoranas $P_{x'}\eta_x$---cubic, odd, Hermitian operators of $X$---are mapped by $V_X$ to $\eta_x$, so their Gram matrix in $\rho_k$ is that of the Majoranas in $|W_k\rangle$ and the lifted load is at least $\nus(W_k)$; the full odd space of the two modes (eight operators per party) gives exactly $\nus=5/3$, $p_c=2/5$ for $k=3$ on the triangle and $5/4$, $1/5$ for $k=4$ on $\mathcal N_4$ (by the invariance of Part (ii) it is the lift of $|W_k\rangle$ with its flags, whose Gram matrix is the direct sum of $\idm-i\Gamma_{W_k}$ and of a block without entries between parties, feasible at every $\nu\ge1$, with or without white noise). With the flag purified locally, $(|10\rangle+|01\rangle)/\sqrt2$ on $x'$ and a third mode, $\rho_k$ is pure, the covariance still vanishes across parties and the dressed Majoranas still return the correlations of $|W_k\rangle$. The flag is essential: tracing it out leaves $|W_k\rangle$ dephased by random local parities, a mixture of localized fermions and a network state. $\rho_k$ itself is locally unitarily equivalent to $|W_k\rangle$ with local ancillas, hence exactly as network entangled: the covariance overload is a Gaussian-LOSR monotone but not invariant under local non-Gaussian unitaries, while the full-odd-space load is invariant [Part (ii) above].

\emph{Random states.} A pure physical state has definite parity; we draw it Haar-uniformly in the even sector (the odd sector is its image under a single Majorana of one party, a local unitary that changes none of the loads). For three parties of two modes, where the cubic lift is the full odd space, the covariance certifies GNME for $21\%$ of 600 such states (three seeds of 200; between $16\%$ and $25\%$ over the seeds) and the lift for all of them. A state counts as certified when its load exceeds one by more than $10^{-6}$; no load lies within $2\times10^{-6}$ of one.

\medskip\noindent\textbf{S10. The norm criterion (Corollary~\ref{thm:norm})}\par\nobreak\smallskip\noindent
\emph{Proof of Eq.~\eqref{eq:norm}.} Adding the flow bounds of a feasible point gives $\nu\,\idm+i\Gamma\PSD$, the lower bound. For the upper bound let $\|\Gamma\|_{\rm op}=1$, by homogeneity, and write $|M|=(MM^{\mathsf T})^{1/2}$. On the triangle give source $XY$ the flow $\Gamma_{XY}+\Gamma_{YX}+\tfrac12\Gamma_{XX}+\tfrac12\Gamma_{YY}$ and allocate
\begin{equation}
H^{(X)}_{XY}=\tfrac13\idm+\tfrac23|\Gamma_{XY}|+\tfrac16|\Gamma_{XX}|.
\label{eq:alloc}
\end{equation}
The flow bound holds because $H_{XY}+i\Gamma^{(XY)}$ is a sum of positive matrices: $\tfrac13(\idm+i\Gamma)$ restricted to $XY$; $\tfrac23\sum_j\sigma_j\psi_j\psi_j^\dagger$, where $\psi_j=(x_j,-iy_j)$ for the singular triples $(\sigma_j,x_j,y_j)$ of $\Gamma_{XY}$; and $\tfrac16(|\Gamma_{XX}|+i\Gamma_{XX})$ for each party. Party $X$ spends $\sum_SH^{(X)}_S=\tfrac23\idm+\tfrac23(|\Gamma_{XY}|+|\Gamma_{XZ}|)+\tfrac13|\Gamma_{XX}|$. The weights $(\tfrac23,\tfrac23,\tfrac13)$ have unit length and in every unit vector $\sum_Y\avg{|\Gamma_{XY}|}^2\le\avg{(\Gamma\Gamma^{\mathsf T})_{XX}}\le1$, the sum including $Y=X$, so $\avg{\sum_SH^{(X)}_S}\le\tfrac53$ by the Cauchy--Schwarz inequality, the slack going to one allocation; $|W_3\rangle$, whose blocks $|\Gamma_{XY}|=\tfrac23$ and $|\Gamma_{XX}|=\tfrac13$ are these weights, attains the bound, $\nus=\tfrac53$ [Eq.~\eqref{eq:closed}]. For $k\ge4$ equal allocations $H_S=\idm/(k-2)$ suffice: $\Gamma$ is a sum of flows of norm at most $\frac1{k-2}$, one per source, and a party lies in $k-1$ sources. By convex duality this is $\sum_W\|\Lambda_{\overline W}\|_1\ge(k-2)\|\Lambda\|_1$ for antisymmetric $\Lambda$, with $\|\cdot\|_1$ the trace norm and $\Lambda_{\overline W}$ the block of the parties other than $W$, proved with the Powers--St{\o}rmer inequality \cite{Powers1970} (below). $\square$

\noindent\emph{An inequality between trace norms.} For $k\ge4$ the upper bound of Eq.~\eqref{eq:norm} rests on the following. Let $L$ be Hermitian, $P$ an orthogonal projector and $Q=\idm-P$. Then
\begin{equation}
\|QLQ\|_1\ge\|L\|_1-2\Tr(P|L|).
\label{eq:Sone}
\end{equation}
Consequently, for orthogonal projectors $P_1,\ldots,P_k$ with $\sum_WP_W=\idm$ and $Q_W=\idm-P_W$,
\begin{equation}
\sum_W\|Q_WLQ_W\|_1\ge k\|L\|_1-2\Tr|L|=(k-2)\|L\|_1.
\label{eq:Scompress}
\end{equation}
\emph{Proof of Eq.~\eqref{eq:Sone}.} Let $L=A-B$ with $A,B\PSD$ and $AB=0$, so that $|L|=A+B$, and put $X=QAQ$, $Y=QBQ$, $\alpha=\Tr PA$ and $\beta=\Tr PB$. (a) For positive $X$ and $Y$, $\|X-Y\|_1\ge\Tr(\sqrt X-\sqrt Y)^2$, the Powers--St{\o}rmer inequality \cite{Powers1970}: with $D=\sqrt X-\sqrt Y$ and $S=\sqrt X+\sqrt Y$ one has $X-Y=\tfrac12(DS+SD)$, so $\|X-Y\|_1\ge\Tr[{\rm sign}(D)(X-Y)]=\Tr(|D|S)\ge\Tr D^2$, because in an eigenbasis of $D$ the diagonal entries of $S$ are at least those of $|D|$. Hence $\|QLQ\|_1\ge\Tr X+\Tr Y-2\Tr\sqrt X\sqrt Y=\|L\|_1-\alpha-\beta-2\Tr\sqrt X\sqrt Y$. (b) The polar decompositions of $\sqrt A\,Q$ and $\sqrt B\,Q$ give $\sqrt X=U^\dagger\sqrt A\,Q$ and $\sqrt Y=Q\sqrt B\,V$ with partial isometries $U,V$, so $\Tr\sqrt X\sqrt Y\le\|\sqrt A\,Q\sqrt B\|_1$. As $\sqrt A\sqrt B=0$, $\sqrt A\,Q\sqrt B=-\sqrt A\,P\sqrt B$, of trace norm at most $\|\sqrt A\,P\|_2\|P\sqrt B\|_2=\sqrt{\alpha\beta}$ by the H\"older inequality, $\|\cdot\|_2$ being the Hilbert--Schmidt norm. (c) Therefore $\|QLQ\|_1\ge\|L\|_1-(\sqrt\alpha+\sqrt\beta)^2\ge\|L\|_1-2(\alpha+\beta)$, and $\alpha+\beta=\Tr(P|L|)$. $\square$

\emph{Consequence.} Let $P_W$ project on the Majoranas of party $W$, and let $S$ be the source of the other parties. For real antisymmetric $\Lambda$, the maximum of $\langle\Lambda,F\rangle$ over real antisymmetric $F$ supported on the parties of $S$ with $\|F\|_{\rm op}\le1$ is $\|\Lambda_S\|_1$, $\Lambda_S$ being the block of $\Lambda$ on $S$ (the antisymmetric part of the polar factor of $\Lambda_S$ attains it). The sums $\sum_SF_S$ of such matrices thus form a compact convex set $K$ with support function $\sum_S\|\Lambda_S\|_1$, while the ball $\|\Gamma\|_{\rm op}\le1$ has support function $\|\Lambda\|_1$. By Eq.~\eqref{eq:Scompress} with $L=i\Lambda$ the first dominates $k-2$ times the second, and the separation theorem for compact convex sets gives the inclusion: every $\Gamma$ with $\|\Gamma\|_{\rm op}\le1$ is $\sum_S\Gamma^{(S)}$ with $\|\Gamma^{(S)}\|_{\rm op}\le\frac1{k-2}$. Then $H_S=\idm/(k-2)$ satisfies the flow bounds and each party, lying in $k-1$ sources, spends exactly $\frac{k-1}{k-2}$: $\nus\le\frac{k-1}{k-2}\|\Gamma\|_{\rm op}$ on $\mathcal N_k$.

\emph{Optimality.} The largest $a$ such that $\|\Gamma\|_{\rm op}\le a$ implies $\nus\le1$ on $\mathcal N_k$ is $1/\sup\nus$ over pure Gaussian states of any size, a convex function on the ball $\|\Gamma\|_{\rm op}\le1$ being largest at its extreme points, $\Gamma^2=-\idm$. It is $\tfrac35$ for the triangle ($|W_3\rangle$) and $\frac{k-2}{k-1}$ for every $k\ge4$. Indeed call a pure state \emph{flat} if $\Gamma_{XX}=0$ and $\Gamma_{XY}\Gamma_{XY}^{\mathsf T}=\idm/(k-1)$ for all $X\neq Y$ (the parties then hold equally many Majoranas). \emph{A flat state has $\nus=\frac{k-1}{k-2}$ on $\mathcal N_k$.} Primal: $H_S=\idm/(k-2)$ and $\Gamma^{(S)}=\Gamma_{SS}/(k-2)$, $\Gamma_{SS}$ the block of $\Gamma$ on $S$, are feasible, since $\|\Gamma_{SS}\|_{\rm op}\le1$, every pair of parties lies in $k-2$ sources and the party-diagonal blocks vanish. Dual [Eq.~\eqref{eq:dual}, before normalization]: $\Lambda=\Gamma$ and $\Xi_S=|\Gamma_{SS}|$, so that $\Xi_S\mp i\Lambda_S\PSD$. With $W$ the party absent from $S$ and $\Gamma_{SW}$ the block between them, $\Gamma\Gamma^{\mathsf T}=\idm$ gives $\Gamma_{SS}\Gamma_{SS}^{\mathsf T}=\idm-\Gamma_{SW}\Gamma_{SW}^{\mathsf T}$ and, as $\Gamma_{WW}=0$, $\Gamma_{SW}^{\mathsf T}\Gamma_{SW}=\idm$: $\Gamma_{SW}\Gamma_{SW}^{\mathsf T}$ is a projector, $|\Gamma_{SS}|=\idm-\Gamma_{SW}\Gamma_{SW}^{\mathsf T}$, and its party-diagonal blocks are $\idm-\Gamma_{XW}\Gamma_{XW}^{\mathsf T}=\frac{k-2}{k-1}\idm=Y_X$. By weak duality $\nus\ge\langle\Lambda,\Gamma\rangle/\sum_X\Tr Y_X=\frac{k-1}{k-2}$; Eq.~\eqref{eq:Scompress} is then an equality for $L=i\Gamma$.

\emph{Flat states exist for every $k\ge4$.} For $k=4$ let $C=\bigl(\begin{smallmatrix}0&1&1&1\\-1&0&-1&1\\-1&1&0&-1\\-1&-1&1&0\end{smallmatrix}\bigr)$, a skew conference matrix, $CC^{\mathsf T}=3\,\idm$: $\Gamma=C\otimes\idm_2/\sqrt3$, one mode per party, is the ground state of $-i\sum_{X<Y}C_{XY}(c_X^\dagger c_Y-c_Y^\dagger c_X)$, two fermions on a tetrahedron with imaginary hoppings, $G=\tfrac12\idm-\tfrac{i}{2\sqrt3}C$. Thus $\nus=\tfrac32$, and no state has a larger load on $\mathcal N_4$. For $k\ge5$ let $J_1,\ldots,J_d$ be real antisymmetric matrices with $J_iJ_j+J_jJ_i=-2\delta_{ij}\idm$ (for instance the real forms of $i$ times Hermitian generators of a Clifford algebra) and $J(n)=\sum_in_iJ_i$ for $n\in\mathbb R^d$, so that $J(u)J(v)=-(u\cdot v)\,\idm+\sum_{i<j}(u_iv_j-u_jv_i)J_iJ_j$. Take
\begin{equation}
\Gamma=\frac1{\sqrt{k-1}}\sum_{X\neq Y}|X\rangle\langle Y|\otimes J(n_{XY}),
\label{eq:Sflat}
\end{equation}
with unit vectors $n_{XY}=n_{YX}$ and $|X\rangle$ the basis of the party index. This $\Gamma$ is antisymmetric, with $\Gamma_{XX}=0$, $\Gamma_{XY}\Gamma_{XY}^{\mathsf T}=\idm/(k-1)$ and $(\Gamma^2)_{XX}=-\idm$; it is pure if, for all $X\neq Y$, $\sum_Zn_{XZ}\cdot n_{ZY}=0$ and $\sum_Zn_{XZ}\wedge n_{ZY}=0$, the sums over $Z\neq X,Y$. \emph{Odd $k$}: label the parties by $\mathbb Z_k$ and let $n_{XY}=n_{X-Y}$, where $n_g=n_{-g}$ are $\frac{k-1}2$ unit vectors with mutual inner products $-\frac1{k-3}$ (their Gram matrix is positive definite). The substitution $Z\to X+Y-Z$ exchanges the two factors, so the wedge sums vanish; among the inner products the term $Z=\frac{X+Y}2$ equals $1$ and the other $k-3$ equal $-\frac1{k-3}$. \emph{Even $k\ge6$}: label the parties by $\mathbb Z_{k-1}\cup\{\infty\}$; between finite parties let $n_{XY}=n_{X-Y}$, where $n_g=n_{-g}$ are $\frac{k-2}2$ unit vectors with mutual inner products $-\frac2{k-4}$, the vertices of a regular simplex, $\sum_gn_g=0$; and let $n_{\infty X}=n_1$. Between finite parties the wedge sums vanish as before, the party $\infty$ adding $n_1\wedge n_1=0$, and the inner products add up to $1-(k-4)\frac2{k-4}+1=0$, the last term from $Z=\infty$. Between $\infty$ and $Y$ both sums pair $n_1$ with $\sum_{g\neq0}n_g=0$. (For $k=6$, $n_2=-n_1$ and $\Gamma=C\otimes J_1/\sqrt5$ with $C$ a symmetric conference matrix; in general the parties hold as many Majoranas as the $J_i$ have rows, four for $k=5$.)

\emph{Temperature.} The thermal state of Corollary~\ref{thm:norm} is the Gibbs state $\propto e^{-(\mathcal H-\mu\hat N)/k_BT}$ on the whole Fock space, with $\mathcal H-\mu\hat N$ quadratic, $\hat N$ the particle number and $\mu$ the chemical potential (pairing terms are allowed; it is the grand-canonical state when the particle number is conserved; there is no projection on a sector of fixed particle number or parity). It is a product over its eigenmodes, with $|\avg{i\eta\eta'}|=\tanh(\varepsilon_j/2k_BT)$ for the two Majoranas of the mode of quasiparticle energy $\varepsilon_j\ge0$ (without pairing, $\varepsilon_j=|e_j-\mu|$ for the single-particle energies $e_j$), so that $\|\Gamma\|_{\rm op}=\tanh(\varepsilon_{\max}/2k_BT)$. This is at most $a_k$ iff $k_BT\ge\varepsilon_{\max}/\ln\frac{1+a_k}{1-a_k}$, the bound of Corollary~\ref{thm:norm}. \emph{Optimality.} A pure $\Gamma$ is the ground state of $\varepsilon\sum_jd_j^\dagger d_j$, with $d_j$ the modes that annihilate it; every quasiparticle energy is $\varepsilon$ and the thermal covariance is $\tanh(\varepsilon/2k_BT)\,\Gamma$. For a flat state it is network entangled on $\mathcal N_k$ iff $\tanh(\varepsilon/2k_BT)>\frac{k-2}{k-1}$, that is $k_BT<\varepsilon/\ln(2k-3)$: the temperature bound is optimal for every $k\ge4$. For the tetrahedron this Hamiltonian is the hopping one above, whose single-particle levels are $\pm\sqrt3$: at zero chemical potential its Gibbs states are network entangled on $\mathcal N_4$ iff $k_BT<\sqrt3/\ln5$. For three sites with single-particle levels $-\varepsilon,\varepsilon,\varepsilon$ at zero chemical potential, the lowest orbital being uniform, every $\varepsilon_j=\varepsilon$ and the thermal covariance is $\tanh(\varepsilon/2k_BT)\,\Gamma_{W_3}$: network entangled iff $k_BT<\varepsilon/\ln4$, and genuinely multipartite entangled iff $\tanh(\varepsilon/2k_BT)>\tfrac13$, that is $k_BT<\varepsilon/\ln2$ (S5). \emph{The ensemble matters.} The bound concerns the Gibbs state on the whole Fock space. Projected on a sector of fixed particle number, or of fixed parity, the state is in general not Gaussian, and the bound can fail. For the same three sites with exactly one particle the state is $[(y^2-1)|W_3\rangle\langle W_3|+P_1]/(y^2+2)$, with $y=e^{\varepsilon/k_BT}$ and $P_1$ the projector on the one-particle sector, so $G=[\idm+\tfrac13(y^2-1)J]/(y^2+2)$, $Q_{ii}=-\tfrac13$, $Q_{i\ne j}=\tfrac{2(y^2-1)}{3(y^2+2)}$ and, by Eq.~\eqref{eq:closed}, $\nus=\tfrac13+\tfrac{4(y^2-1)}{3(y^2+2)}$, which exceeds one for $k_BT<\varepsilon/\ln2$: this canonical state is network entangled up to twice the temperature $\varepsilon/\ln4$ above which the grand-canonical state at zero chemical potential is not. Projected on odd parity, the state is $[(y^2-1)|W_3\rangle\langle W_3|+P_1+P_3]/(y^2+3)$, with $P_3$ the full state; its $Q$ is $\tfrac{y^2-1}{y^2+3}$ times that of $|W_3\rangle$, and $\nus=\tfrac{5(y^2-1)}{3(y^2+3)}$ exceeds one for $k_BT<2\varepsilon/\ln7$. The statements on the Haldane model below are for the thermal state of the infinite lattice at zero chemical potential.

\emph{A gap protects an overload.} Let every quasiparticle energy of $\mathcal H-\mu\hat N$ be at least $\Delta>0$, let $\Gamma_0$ be the covariance of its ground state, $\Gamma_T$ that of its Gibbs state, and $l=\tanh(\Delta/2k_BT)$. As above, $\Gamma_T=\bigoplus_j\tanh(\varepsilon_j/2k_BT)\,\Gamma_0^{(j)}$ over the eigenmodes, $\Gamma_0^{(j)}$ being the block of $\Gamma_0$ on mode $j$, of norm one, and $l\le\tanh(\varepsilon_j/2k_BT)<1$; so $\|\Gamma_T-\tfrac{1+l}2\Gamma_0\|_{\rm op}\le\tfrac{1-l}2$, and the same holds for the blocks on any region. On $\mathcal N_k$ the load is a norm with $\nus\le\|\cdot\|_{\rm op}/a_k$ [Eq.~\eqref{eq:norm}], hence, for any parties,
\begin{equation}
\nus(\Gamma_T)\ge\tfrac{1+l}2\,\nus(\Gamma_0)-\tfrac{1-l}{2a_k}:
\label{eq:Sgap}
\end{equation}
an overload $\nus(\Gamma_0)=\nu_0>1$ of the ground state persists as long as $l>(2+a_k^{-1}-\nu_0)/(\nu_0+a_k^{-1})$.

\emph{The Haldane model at finite temperature} ($\varphi=\pi/2$, $M\ge0$). The bands are $\pm|d(k)|$, so half filling is the chemical potential zero at every temperature. Let $\theta_i=k\cdot b_i$ for the three second-neighbor vectors $b_i$ around a hexagon, $b_1+b_2+b_3=0$, $x_i=\sin^2(\theta_i/2)$ and $y=\sum_ix_i\in[0,\tfrac94]$. Then $|d|^2=t^2(9-4y)+d_z^2$ with $|d_z|\le M+8t_2(x_1x_2x_3)^{1/2}\le M+8t_2(y/3)^{3/2}$. The resulting bound on $|d|^2$ is a convex function of $y$, hence largest at $y=0$ or at $y=\tfrac94$, and there it is attained, at $k=0$ and at a corner of the Brillouin zone: $\varepsilon_{\max}=\max\{(9t^2+M^2)^{1/2},\,M+3\sqrt3\,t_2\}$. For $t_2=0.4t$ this is $3t$ at $M=0$ and $2M_c=6\sqrt3\,t_2\simeq4.157t$ at the critical point $M_c=3\sqrt3\,t_2$, where the gap closes at the other corner. By Corollary~\ref{thm:norm}, which needs no gap, no three finite regions of the lattice, of any size, shape or position, are network entangled at $k_BT\ge\varepsilon_{\max}/\ln4$: $3t/\ln4\simeq2.164t$ at $M=0$ (rounded up to $2.2t$ in the main text) and $2M_c/\ln4\simeq2.999t$ at $M_c$. In the other direction, at $M=0$, $|d|\ge0.99t$ [(iv) of S4] and the hexagon has $\nus(\Gamma_0)\ge1.2157$, so for $k_BT\le0.39t$, where $l\ge\tanh(0.99/0.78)\ge0.8535$, Eq.~\eqref{eq:Sgap} gives $\nus(\Gamma_T)\ge1.4411\,l-0.2255\ge1.004$: the hexagon is network entangled, and so is every larger disc (Proposition~\ref{prop:mono}). At $M=0$ the hexagon and every larger disc around it (S4) are thus network entangled for $k_BT\le0.39t$, and no three regions are for $k_BT\ge2.2t$.

\medskip\noindent\textbf{S11. The flux criterion (Theorem~\ref{thm:fluxcrit})}\par\nobreak\smallskip\noindent
\emph{Setting.} The ring has parties $X_1,\dots,X_k$, $k\ge3$, and a source on each link $X_\ell X_{\ell+1}$ ($X_{k+1}=X_1$); the triangle is $k=3$. For a matrix $M$ with party blocks, $M^{[\theta]}$ is $M$ with $M_{X_kX_1}$ multiplied by $e^{i\theta}$ and $M_{X_1X_k}$ by $e^{-i\theta}$. A covariance with a nonzero block between non-neighbors has $\nus=\infty$ (S2); let $\Gamma$ have none. Three facts are used. The trace moves the flux: $\Tr(M^{[\theta]}N)=\Tr(MN^{[-\theta]})$. A unitary $\bigoplus_\ell e^{i\alpha_\ell}\idm_{X_\ell}$ moves the phase to any other link and keeps the product of the phases around the ring, so only the flux matters. The matrix $i\Gamma^{[\theta]}$ is Hermitian and its complex conjugate is $-i\Gamma^{[-\theta]}$, so its spectra at $\pm\theta$ are opposite and $\tau=\max_\theta\lambda_{\max}(i\Gamma^{[\theta]})=\max_\theta\|\Gamma^{[\theta]}\|_{\rm op}$; at $\theta=0$ it is $\|\Gamma\|_{\rm op}$.

\emph{Lower bound, $\nus\ge\tau$.} Let $(\nu,H_S,\Gamma^{(S)})$ be feasible for \eqref{eq:sdp}, whose sources are the $k$ links, and $u=\bigoplus_\ell u_\ell$ a unit vector. The $k$ flow bounds, evaluated on $u_\ell\oplus u_{\ell+1}$ for $\ell<k$ and on $e^{-i\theta}u_k\oplus u_1$, add up to $\nu+u^\dagger\,i\Gamma^{[\theta]}u\ge0$: the allocations of $X$ sum to $\nu\,\idm_X$ and $H_S$ has no block between parties; the block of $\Gamma$ on a link is carried by its source alone; and the blocks $\Gamma^{(S)}_{XX}$ sum to $\Gamma_{XX}$. Hence $\nu\ge-\lambda_{\min}(i\Gamma^{[\theta]})=\lambda_{\max}(i\Gamma^{[-\theta]})$ for every $\theta$.

\emph{Upper bound, $\nus\le\tau$.} A feasible point of the dual \eqref{eq:dual} may be taken with $(\Xi_S)_{XX}=Y_X$, after adding $\bigoplus_{X\in S}[Y_X-(\Xi_S)_{XX}]\PSD$ to $\Xi_S$. Let $Z$ be the Hermitian matrix with blocks $Z_{XX}=Y_X+i\Lambda_{XX}$, $Z_{XY}=(\Xi_S)_{XY}+i\Lambda_{XY}$ on the link $S=XY$, and zero between non-neighbors. Its two-party principal blocks on the links are $\Xi_S+i\Lambda_S\PSD$, the constraint of \eqref{eq:dual} conjugated; $\Tr Z=\sum_X\Tr Y_X=1$; and $\Tr(Z\,i\Gamma)=\langle\Lambda,\Gamma\rangle$, because ${\rm Re}\,Z$ is symmetric and ${\rm Im}\,Z=\Lambda$ on the blocks where $\Gamma\ne0$. Write $Z_{XX}=a_Xa_X^\dagger$ with $r=\max_Xm_X$ columns. A positive semidefinite block matrix has $Z_{XY}=a_XV_{XY}a_Y^\dagger$ with $\|V_{XY}\|_{\rm op}\le1$ (a congruence of the block of $Z+\epsilon\idm$ by the inverse square roots of its diagonal blocks, then $\epsilon\to0$, gives $Z_{XY}=Z_{XX}^{1/2}K_{XY}Z_{YY}^{1/2}$ with a contraction $K_{XY}$; then $a_X=Z_{XX}^{1/2}U_X$ with $U_XU_X^\dagger=\idm$, and $V_{XY}=U_X^\dagger K_{XY}U_Y$). $\Tr(Z\,i\Gamma)$ is affine in each $V_{XY}$ separately, the bound below uses only the diagonal blocks and the links of $Z$, not its positivity, and a contraction is the mean of two unitaries, $W_1{\rm diag}(\cos\vartheta_j)W_2^\dagger=\tfrac12\sum_\pm W_1{\rm diag}(e^{\pm i\vartheta_j})W_2^\dagger$, so it suffices to bound it for unitary $V_\ell=V_{X_\ell X_{\ell+1}}$. Then $b_1=a_1$ and $b_{\ell+1}=a_{\ell+1}(V_1\cdots V_\ell)^\dagger$ for $\ell<k$ give $Z_{X_\ell X_\ell}=b_\ell b_\ell^\dagger$, $Z_{X_\ell X_{\ell+1}}=b_\ell b_{\ell+1}^\dagger$ for $\ell<k$, and $Z_{X_kX_1}=b_k\Phi b_1^\dagger$, where $\Phi=V_1V_2\cdots V_k=\sum_je^{i\theta_j}w_jw_j^\dagger$ is the holonomy around the ring. With $z_j=\bigoplus_\ell b_\ell w_j$, the matrices $Z$ and $\sum_j(z_jz_j^\dagger)^{[\theta_j]}$ agree on the diagonal blocks and on the links, hence $\langle\Lambda,\Gamma\rangle=\sum_jz_j^\dagger\,i\Gamma^{[-\theta_j]}z_j\le\tau\sum_j\|z_j\|^2=\tau\,\Tr Z=\tau$, and strong duality (S2) gives $\nus\le\tau$. $\square$ Every Hermitian $Z$ of unit trace with positive semidefinite link blocks is dual feasible, and on these blocks an optimal one has rank one: $Z=(uu^\dagger)^{[-\theta]}$, with $u$ an eigenvector of $i\Gamma^{[\theta]}$ for its largest eigenvalue at the optimal flux.

\emph{Any odd operators.} Let $T=G+iK$ be the Gram matrix of a family of Hermitian odd operators, as in S9. If $Gv=0$ for a real $v$ then $v^\dagger Tv=0$, hence $Tv=0$: $T$ vanishes on the kernel of $G$, which is party local, so that $T^{[\theta]}$ vanishes there too, and we let $G\succ0$. The congruence by $G^{-1/2}$, real and party local, maps the lifted program onto \eqref{eq:sdp} for $\tilde\Gamma=-G^{-1/2}KG^{-1/2}$ [(a) of S9], and the two bounds hold for every real antisymmetric matrix without blocks between non-neighbors: $\nus(T)=\max_\theta\lambda_{\max}\bigl(G^{-1/2}\,iK^{[\theta]}G^{-1/2}\bigr)$. On a ring, the test of Theorem~\ref{thm:lift} is thus passed iff $T$ vanishes between non-neighbors and $G-iK^{[\theta]}\PSD$ for all $\theta$, that is, $G$ being block diagonal and after conjugation, iff $T^{[\theta]}\PSD$ for all $\theta$: the form of the test stated in Theorem~\ref{thm:lift} for the triangle; it holds for every $\rho\in\F_{\mathcal N}$. It also follows directly from the proof of necessity (S1): the pulled-back $\tilde O_\mu=U_X^\dagger O_\mu U_X$ splits like $\tilde\eta_a$ into two parts, each odd on one share of $X$; by (F2) parts on different sources have vanishing correlators; hence multiplying the parts of $X_k$ on the source $X_kX_1$ by $e^{-i\theta}$ turns $T$ into the Gram matrix of the new operators, which is $T^{[\theta]}$. With $b_X=\sum_{\mu\in I_X}u_\mu O_\mu$, $u^\dagger T^{[\theta]}u=\sum_X\avg{b_X^\dagger b_X}+2\,{\rm Re}\bigl[\sum_{\ell<k}\avg{b_{X_\ell}^\dagger b_{X_{\ell+1}}}+e^{i\theta}\avg{b_{X_k}^\dagger b_{X_1}}\bigr]$, and the phases of the $b_X$ and the flux give each term of the bracket the value $-|\cdot|$: $\sum_{\rm links}|\avg{b_X^\dagger b_Y}|\le\tfrac12\sum_X\avg{b_X^\dagger b_X}$ for all odd operators $b_X$ of the parties, every odd operator of a party being a complex combination of two Hermitian ones. For one mode per party on the triangle, $b_X=c_X$ and $b_X=c_X^\dagger$ give $2\sum_{i<j}|G_{ij}|\le\min(N,3-N)$, the threshold of the bound of S3. For a family that is orthonormal in the maximally mixed state, white noise gives $(1-p)T+p\,\idm$, so that $p_c=m/(1+m)$ with $m=\max[0,-\min_\theta\lambda_{\min}(T^{[\theta]})]$: on a ring every lifted network threshold is an eigenvalue problem.

\emph{Symmetric forms.} For a number-conserving state the mode-local change of basis to the eigenvectors of $i\sigma_y$ turns $i\Gamma$ into $(-Q)\oplus\bar Q$, so $\nus=\max_\theta\|Q^{[\theta]}\|_{\rm op}$: a number-conserving Gaussian state is a network state of the ring iff the matrix $\avg{c_i^\dagger c_j}$ vanishes between non-neighbors and, threaded by any flux, keeps its eigenvalues in $[0,1]$. On the triangle with the $C_3$ symmetry of S4, $Q_{AA}=Q_{BB}=Q_{CC}=Q_0$ and $Q_{AB}=Q_{BC}=Q_{CA}=F$, the flux spreads evenly over the three links and $\nus=\max_\vartheta\|Q_0+e^{i\vartheta}F+e^{-i\vartheta}F^\dagger\|_{\rm op}$, a matrix of a third of the size, with $\theta=3\vartheta$. \emph{Three modes.} Let $\theta_*$ attain the maximum in Eq.~\eqref{eq:fluxcrit} and let $v$ be a unit eigenvector of $i\Gamma^{[\theta_*]}$ whose eigenvalue has modulus $\nus$. In each party $X$ the real and imaginary parts of the component $v_X$ span a real subspace $V_X$, of dimension at most two, of the space of Majorana operators of $X$. A rotation $O_X$ of that space, implemented by a Gaussian unitary of $X$, maps $V_X$ into the span of the two Majorana operators of one mode $d_X$. The twist multiplies whole blocks by phases, so it commutes with $O=\bigoplus_XO_X$ and with the projector $\Pi$ on the three modes $d_X$: the vector $Ov=\Pi Ov$ is an eigenvector, with the same eigenvalue, of $\Pi\,i(O\Gamma O^{\mathsf T})^{[\theta_*]}\Pi$, the twisted covariance of the three modes. Their load is therefore at least $\nus(\Gamma)$ by Theorem~\ref{thm:fluxcrit}. For every choice of one mode per party the load of the three modes is at most $\nus(\Gamma)$, by Proposition~\ref{prop:mono} and the invariance of the SDP under party-local rotations (S3): $\nus(\Gamma)$ is the largest three-mode load. The three modes of a Gaussian state are in a Gaussian state, which Theorem~\ref{thm:main} decides. A party-local Gaussian unitary and discarding are Gaussian local channels, under which $E$ is non-increasing (S2): these operations alone bring the whole overload of the state into three modes. For a number-conserving state $v$ can be taken in one block of $(-Q)\oplus\bar Q$: it is a single-particle wavefunction $\psi$, the eigenvector of the flux-threaded matrix $\avg{c_i^\dagger c_j}$ whose eigenvalue is farthest from $\tfrac12$, at the flux where this distance is largest. Each party's mode is the part of $\psi$ on its own sites, $d_X\propto\sum_{j\in X}\psi_jc_j$. On a longer ring without covariance between non-neighbors the same argument gives one mode per party. For the Haldane discs of S4 at $M=0$ the three orbitals have $93\%$ of their weight on the central hexagon. \emph{Scope.} Without a loop no phase is left: for sources on the links of a tree, $\nus=\|\Gamma\|_{\rm op}$ for every $\Gamma$ supported on the links. With several loops the unitaries of the links leave several holonomies, which need not commute; a maximum over one phase per loop is then a lower bound on $\nus$. \emph{Checks.} Equation~\eqref{eq:fluxcrit} reproduces every certified network load of S4 within its bracket, and $p_c=m/(1+m)$ reproduces the three-arc lifted thresholds of S9 within their brackets.

\medskip\noindent\textbf{S12. Topological quantization (Theorem~\ref{thm:quant})}\par\nobreak\smallskip\noindent
\emph{Setting.} The sectors are $X_0=A$, $X_1=B$, $X_2=C$, with indices modulo three; $e_j$ is the projector on the modes of $X_j$, $\omega=e^{2\pi i/3}$ and $g=\sum_j\omega^je_j$. For a Hermitian involution $\Theta$ on a Hilbert space $\bigoplus_j\mathcal H_j$ let $\Theta_{\rm d}=\sum_je_j\Theta e_j$, $\Upsilon=\sum_je_j\Theta e_{j+1}$,
\begin{align}
\Theta(t)&=\Theta_{\rm d}+e^{it}\Upsilon+e^{-it}\Upsilon^\dagger=\sum_kc_{-k}(t)\,g^k\Theta g^{-k},\nonumber\\
c_k(t)&=\tfrac13\bigl[1+2\cos\bigl(t-\tfrac{2\pi k}3\bigr)\bigr],
\label{eq:twist}
\end{align}
and $L(\Theta)=\max_t\|\Theta(t)\|_{\rm op}$. The second form gives $\|\Theta(t)-\Theta(t')\|_{\rm op}\le2|t-t'|$ and $|L(\Theta)-L(\Theta')|\le\tfrac53\|\Theta-\Theta'\|_{\rm op}$; the operators $\Theta(\tfrac{2\pi m}3)=g^{-m}\Theta g^m$ are involutions and $\Upsilon=\tfrac13\sum_m\omega^{-m}\Theta(\tfrac{2\pi m}3)$, so $\|\Upsilon\|_{\rm op}\le1$. For the pure Gaussian state of the plane with covariance $\Gamma$ take $\Theta=i\Gamma$ on the Majorana space: the unitary $e_0+e^{it}e_1+e^{2it}e_2$ conjugates $\Theta(t)$ into $i\Gamma^{[3t]}$, the flux being spread evenly over the three links. A Gaussian unitary $W$ on finitely many sites acts on $\Gamma$ as an orthogonal matrix $O_W$ that differs from the identity by a matrix of finite rank, and gives $\Theta_W=O_W\,i\Gamma\,O_W^{\mathsf T}$. In the state $W|\psi\rangle$ the disc of radius $R$ has the covariance $1_RO_W\Gamma O_W^{\mathsf T}1_R$, with $1_R$ the projector on its modes, so by Theorem~\ref{thm:fluxcrit} the load of its three sectors is $\max_t\|1_R\Theta_W(t)1_R\|_{\rm op}$ ($1_R$ commutes with the $e_j$, so the twist of the compression is the compression of the twist). It increases with $R$ to $\nu_\infty(W)=L(\Theta_W)$: the norm of a compression grows with the projector and, as $1_R\to\idm$ strongly, tends to $\|\Theta_W(t)\|_{\rm op}$ for every $t$, and the supremum over $R$ commutes with the maximum over $t$. For a number-conserving state $i\Gamma$ is unitarily equivalent, sector by sector, to $\Theta\oplus(-\bar\Theta)$ with $\Theta=2G^{\mathsf T}-\idm$ on the one-particle space (S8), so that $L(i\Gamma)=L(\Theta)$; a number-conserving $W$ acts on this $\Theta$ as a unitary that differs from the identity by an operator of finite rank.

\emph{The floor.}
\begin{lemma}[flux identity]\label{lem:fluxid}
Every Hermitian involution $\Theta$ obeys $\Theta_{\rm d}\Upsilon+\Upsilon\Theta_{\rm d}=-\Upsilon^{\dagger2}$, $\Theta_{\rm d}^2+\Upsilon\Upsilon^\dagger+\Upsilon^\dagger\Upsilon=\idm$ and
\begin{equation}
\Theta(t)^2=\idm+h(t)\,\Upsilon^2+\overline{h(t)}\,\Upsilon^{\dagger2},\qquad h(t)=e^{2it}-e^{-it}.
\label{eq:fluxid}
\end{equation}
\end{lemma}
\noindent\emph{Proof.} The operators $\Theta_{\rm d}$, $\Upsilon$, $\Upsilon^\dagger$ shift the sector index by $0$, $-1$, $+1$, and $\Upsilon^{\dagger2}$ shifts it like $\Upsilon$. The two identities are the parts of $(\Theta_{\rm d}+\Upsilon+\Upsilon^\dagger)^2=\idm$ with shifts $-1$ and $0$. Expanding $\Theta(t)^2$ and using them gives \eqref{eq:fluxid}. $\square$
\begin{lemma}\label{lem:tc}
For the ground state of a gapped local quadratic Hamiltonian (couplings of finite range, on a lattice with a bounded number of modes per unit area), $\Upsilon^2$ is trace class, for $\Theta=i\Gamma$ and for every $\Theta_W$.
\end{lemma}
\noindent\emph{Proof.} $\Upsilon^2=-\sum_j\Gamma_{X_jX_{j+1}}\Gamma_{X_{j+1}X_{j+2}}$. For $x$, $y$, $x'$ in three different sectors, $d(x,y)+d(y,x')\ge\sin(\theta/2)\max(|x|,|x'|)$, with $\theta$ the smallest opening angle: the direction of $x$ is at an angle at least $\theta/2$ from one edge of its sector, so the sector beyond that edge lies at an angle at least $\theta/2$ from this direction, hence at distance at least $|x|\sin(\theta/2)$ from $x$; it contains $y$ or $x'$, and $d(x,y)+d(y,x')\ge d(x,x')$; likewise from $x'$. The gap and the finite range give $|\Gamma_{xy}|\le c\,e^{-d(x,y)/\xi}$ (Combes--Thomas estimate), so the entries of $\Upsilon^2$ are bounded by $c'e^{-\mu(|x|+|x'|)}$ with $\mu=\sin(\theta/2)/4\xi$, half of each exponent being kept for the sum over $y$. The sum of the moduli of these entries is finite and bounds the trace norm. The difference $\Theta_W-i\Gamma$ has finite rank. $\square$
\begin{lemma}[index]\label{lem:index}
Let $\Theta$ be a Hermitian involution with $\Upsilon^2$ trace class, and $\mathcal I(\Theta)=\int_0^{2\pi}\Tr\bigl[\Theta'(t)\bigl(\idm-\Theta(t)^2\bigr)\bigr]dt$. (a) $\mathcal I(\Theta)=-4\pi\,{\rm Im}\Tr\Upsilon^3$. (b) $\mathcal I(\mathsf W\Theta\mathsf W^\dagger)=\mathcal I(\Theta)$ for every unitary $\mathsf W$ that differs from the identity by an operator of finite rank. (c) $\mathcal I(i\Gamma)=-4\,\ChM$ for the ground state of a gapped local quadratic Hamiltonian. (d) If $\mathcal I(\Theta)\neq0$, then $0$ is an eigenvalue of $\Theta(t_0)$ for some $t_0$.
\end{lemma}
\noindent\emph{Proof.} (a) By \eqref{eq:fluxid}, $\Tr[\Theta'(\idm-\Theta^2)]=2\,{\rm Im}[(e^{3it}-1)\Tr\Upsilon^3]$, because $\Tr(\Upsilon\Upsilon^{\dagger2})=\Tr(\Upsilon^\dagger\Upsilon^2)=0$ by the block structure. (b) The unitaries that equal the identity outside a given finite-dimensional subspace form a connected group (complex unitaries: an orthogonal $O_W$ of determinant $-1$ is included). Along a smooth path in it $\delta\Theta(t)$ has finite rank, and the cyclicity of the trace gives $\delta\Tr[\Theta'(\idm-\Theta^2)]=\partial_t\Tr[\delta\Theta\,(\idm-\Theta^2)]$, whose integral over a period vanishes. (c) $\Upsilon=2\sum_jP_{X_jX_{j+1}}$ with $P=\tfrac12(\idm+i\Gamma)$, so $\Tr\Upsilon^3=24\Tr(P_{AB}P_{BC}P_{CA})$, and $\ChM=24\pi\,{\rm Im}\Tr(P_{AB}P_{BC}P_{CA})$ (S8). (d) Let $f(x)=x-x^3/3-\tfrac23\,{\rm sgn}\,x$. If every $\Theta(t)$ is invertible, $f$ is analytic near the spectra, with $f(\pm1)=f'(\pm1)=0$. The gap of $\Theta(t)$ is then uniform in $t$, by continuity on a compact interval, and $f(x)=(x^2-1)^2\varphi(x)$ with $\varphi$ analytic near the spectra. Thus $f(\Theta)=(\Theta^2-\idm)^2\varphi(\Theta)$ is trace class, $\Theta(t)^2-\idm$ being smooth in trace norm by \eqref{eq:fluxid} and $\varphi(\Theta(t))$ in operator norm (Riesz integral). Differentiating the two factors and using the cyclicity of the trace, each term containing a trace-class factor, gives $\tfrac d{dt}\Tr f(\Theta)=\Tr[\Theta'f'(\Theta)]=\Tr[\Theta'(\idm-\Theta^2)]$, so that $\mathcal I=\Tr f(\Theta(2\pi))-\Tr f(\Theta(0))=0$. By \eqref{eq:fluxid} $\Theta(t)^2-\idm$ is compact, so a $\Theta(t_0)$ that is not invertible has the eigenvalue $0$, isolated and of finite multiplicity. $\square$ The same argument counts the crossings: the eigenvalues of $\Theta(t)$ near zero are analytic in $t$, each change of sign from positive to negative (negative to positive) raises (lowers) $\Tr f(\Theta)$ by $\tfrac43$, and between the jumps the derivative is as above. Hence $\mathcal I(\Theta)=-\tfrac43$ times the net number of eigenvalues that cross zero downwards for $t\in[0,2\pi]$; by (c) this net number is $\ChM$ per period $2\pi/3$ of $t$, that is, per flux quantum.
\begin{proposition}[floor]\label{prop:floor}
Let $\Theta$ be a Hermitian involution with $\Upsilon^2$ trace class and $\mathcal I(\Theta)\neq0$. Then $L(\Theta)>\tfrac54$.
\end{proposition}
\noindent\emph{Proof.} \emph{Floor.} Let $\Theta(t_0)v=0$ with $\|v\|=1$, $z=\langle v,\Upsilon^2v\rangle$ and $p(t)=\|\Theta(t)v\|^2=1+2\,{\rm Re}[h(t)z]$. As $p\ge0=p(t_0)$, also $p'(t_0)=0$. These two real equations give $z=-(2e^{-2it_0}+e^{it_0})/[2(1-\cos\tau)]$ with $\tau=3t_0$, and $\cos\tau\neq1$ because $p=1$ where $h=0$. With $\delta=t-t_0$,
\begin{equation}
p=1-\frac{2\cos2\delta-\cos\delta+\cos(2\delta+\tau)-2\cos(\delta+\tau)}{1-\cos\tau}.
\label{eq:pzero}
\end{equation}
Take $\cos\delta=-\tfrac14$ and the sign of $\sin\delta$ such that $\sin\delta\sin\tau\le0$. The numerator equals $-\tfrac32-\tfrac38\cos\tau+\tfrac52\sin\delta\sin\tau$, so
\begin{equation}
L(\Theta)^2\ \ge\ p\ \ge\ 1+\frac{12+3\cos\tau}{8(1-\cos\tau)}\ \ge\ \frac{25}{16},
\label{eq:floor}
\end{equation}
with equality in the last step only for $\cos\tau=-1$. \emph{No equality.} Suppose $L(\Theta)=\tfrac54$. Then every zero mode has $\cos3t_0=-1$. As $\Theta(t+\tfrac{2\pi}3)=g^{-1}\Theta(t)g$, it suffices to treat $\mathcal K=\ker\Theta(\pi)$, which has finite dimension. Let $\Sigma=\Upsilon+\Upsilon^\dagger$ and $\Omega=i(\Upsilon-\Upsilon^\dagger)$, so that $\Theta(0)=\Theta_{\rm d}+\Sigma$, $\Theta(\pi)=\Theta_{\rm d}-\Sigma$ and $\Theta(\pi+s)=\Theta_{\rm d}-\cos s\,\Sigma-\sin s\,\Omega$. For $v\in\mathcal K$, \eqref{eq:pzero} gives $p=\tfrac{25}{16}=\|\Theta(t)^2\|_{\rm op}$ at $t=\pi\pm\arccos(-\tfrac14)$, so $v$ is an eigenvector of $\Theta(t)^2$ there. With \eqref{eq:fluxid} and $h=-\tfrac98\mp\tfrac{3\sqrt{15}}8i$ at these two values, this gives $\Upsilon^2v=\Upsilon^{\dagger2}v=-\tfrac14v$. Lemma~\ref{lem:fluxid} gives $\{\Theta(\pi),\Omega\}=-i(\Upsilon^2-\Upsilon^{\dagger2})$, hence $\Theta(\pi)\Omega v=0$: $\Omega\mathcal K\subset\mathcal K$. The operators $\Theta(\pi\pm\tfrac\pi3)=\tfrac14[\Theta(0)+3\Theta(\pi)]\mp\tfrac{\sqrt3}2\Omega$ are involutions, so $[\Theta(0)+3\Theta(\pi)]^2+12\,\Omega^2=16$ and $\{\Theta(0)+3\Theta(\pi),\Omega\}=0$. On $v\in\mathcal K$ the first identity reads $12\,\Omega^2v=15v-3\Theta(\pi)\Theta(0)v$. As $\Omega^2v\in\mathcal K$ and $\Theta(\pi)\Theta(0)v\perp\mathcal K$, $\Theta(\pi)\Theta(0)v=0$. Thus $\Omega^2=\tfrac54$ on $\mathcal K$, $\Theta(0)\mathcal K\subset\mathcal K$, and the second identity gives $\{\Theta(0),\Omega\}=0$ on $\mathcal K$. The involution $\Theta(0)|_{\mathcal K}$ exchanges the eigenspaces $\pm\tfrac{\sqrt5}2$ of $\Omega|_{\mathcal K}$, which therefore has zero signature. The eigenvalue $0$ of $\Theta(\pi)$ is isolated and of finite multiplicity, $\Theta(\pi+s)$ is analytic in $s$ with derivative $-\Omega$ at $s=0$, and $\Omega$ preserves $\mathcal K$: by perturbation theory the eigenvalues of $\Theta(\pi+s)$ near zero are $-\tau_is+O(s^2)$, with $\tau_i=\pm\tfrac{\sqrt5}2$ the eigenvalues of $\Omega|_{\mathcal K}$, so every crossing is transversal. There is no other zero mode in $(\tfrac{2\pi}3,\tfrac{4\pi}3)$. As in Lemma~\ref{lem:index}(d), with the part of $f(\Theta)$ outside these eigenvalues continuous at $t=\pi$ (Riesz projector), $\int_{2\pi/3}^{4\pi/3}\Tr[\Theta'(\idm-\Theta^2)]dt$ is minus the jump of $\Tr f(\Theta(t))$ at $t=\pi$, which is $\tfrac43\sum_i{\rm sgn}\,\tau_i=0$. The three gauge periods contribute equally, so $\mathcal I(\Theta)=0$, a contradiction. $\square$

\noindent\emph{Proof of the first statement of Theorem~\ref{thm:quant}.} By Lemmas~\ref{lem:tc} and \ref{lem:index}(b,c), $\Theta_W$ has $\Upsilon^2$ trace class and $\mathcal I(\Theta_W)=-4\,\ChM\neq0$, and Proposition~\ref{prop:floor} gives $\nu_\infty(W)=L(\Theta_W)>\tfrac54$. $\square$

\emph{The value for insulators.} Let $P=G^{\mathsf T}$ be the projector on the occupied states of a periodic insulator (couplings of finite range, finitely many orbitals per cell), on the one-particle space $\mathcal H=\bigoplus_j\mathcal H_j$, with $|P(x,y)|\le c\,e^{-d(x,y)/\xi}$ and $\Theta=2P-\idm$. If $P=0$ or $P=\idm$ the state is a product and $\nu_\infty=1$; let $0\neq P\neq\idm$. Let $V$ be the inclusion of $\mathcal H_P=P\mathcal H$ in $\mathcal H$, $V_j=e_jV$, and
\begin{align}
\mathcal B&=V^\dagger gV=PgP|_{\mathcal H_P},\nonumber\\
E_j&=V_j^\dagger V_j=\tfrac13\bigl(\idm+\omega^{-j}\mathcal B+\omega^j\mathcal B^\dagger\bigr)\PSD,
\label{eq:junctionB}
\end{align}
with $\sum_jE_j=\idm$. The $E_j$ are positive exactly when the numerical range of $\mathcal B$ lies in the triangle $\Delta$ with vertices $1,\omega,\omega^2$. For such an operator $\mathcal B$ on a Hilbert space $\mathcal G$ let $M_{\mathcal B}(t)$ be the operator on $\mathcal G\otimes\mathbb C^3$ with entries $\tau_{ij}(t)E_i^{1/2}E_j^{1/2}$, where $\tau_{jj}=1$ and $\tau_{j,j+1}=e^{it}=\overline{\tau_{j+1,j}}$, and let $\ell(\mathcal B)=\max_t\|2M_{\mathcal B}(t)-\idm\|_{\rm op}$. This function is invariant under unitary equivalence, and $\ell(\mathcal B_1\oplus\mathcal B_2)=\max[\ell(\mathcal B_1),\ell(\mathcal B_2)]$.
\begin{lemma}[the load is a function of $\mathcal B$]\label{lem:loadB}
If $V$ is an isometry into $\bigoplus_j\mathcal H_j$ and $\mathcal B=V^\dagger gV$, then $L(2VV^\dagger-\idm)=\ell(\mathcal B)$.
\end{lemma}
\noindent\emph{Proof.} The polar decompositions $V_j=Y_jE_j^{1/2}$ give $\Theta(t)=Y[2M_{\mathcal B}(t)-\idm]Y^\dagger-(\idm-YY^\dagger)$ with the partial isometry $Y=\bigoplus_jY_j$. Its initial space reduces $M_{\mathcal B}(t)$, which vanishes on the complement. At $t=0$ both operators are involutions. So both loads equal the larger of $1$ and the supremum over $t$ of the norm of $2M_{\mathcal B}(t)-\idm$ on that initial space. $\square$
\begin{lemma}[$\mathcal B$ far from the apex]\label{lem:Binf}
The operator $\mathcal B$ of \eqref{eq:junctionB} is essentially normal, its essential spectrum lies in the perimeter $\partial\Delta$, and its Fredholm index is $\pm\Ch$.
\end{lemma}
\noindent\emph{Proof.} For distinct $i,j,l$ the product $E_iE_jE_l=V_i^\dagger(e_iPe_j)(e_jPe_l)V_l$ is compact, as in Lemma~\ref{lem:tc}. Let $x$, $y$ and $z=1-x-y$ be the images of $E_i$, $E_j$, $E_l$ modulo compact operators. Then $xyz=xzy=0$, that is $xyx=x^2y$. The left side is self-adjoint, so $y$ commutes with $x^2$, hence with $x$. The three images are commuting positive elements with sum $1$ and product $0$, so their joint spectrum consists of probability vectors with a vanishing entry, and the image of $\mathcal B$ is normal with spectrum in $\partial\Delta$. Let $u$ be a continuous function of the polar angle about the apex, of modulus one and degree one, with $|\arg(\bar u\,\omega^j)|\le\tfrac\pi3$ on sector $j$. The commutator $[P,u]$ is compact, so $\mathcal B-(Pg\bar uP)(PuP)$ is compact. The first factor has real part at least $\tfrac12$ on $\mathcal H_P$, hence index zero. The index of $PuP$ on $\mathcal H_P$ depends only on the degree of $u$: a homotopy $u_s$ of such functions keeps $[P,u_s]$ compact and $Pu_sP$ Fredholm. For the phase of the position about a point it is $\pm\Ch$, the Chern number of the filled bands: this is the index theorem of Refs.~\cite{Bellissard1994,Avron1994} for one orbital per site of the square lattice and for the continuum, and Corollary~6.3.2 of Ref.~\cite{Prodan2016} for Hamiltonians of finite range with several orbitals per cell, in lattice coordinates and for every configuration, hence for a periodic one. In these coordinates the phase is again a function of degree $\pm1$ of the direction, up to a function that vanishes at infinity, whose compression is compact. Thus ${\rm ind}\,\mathcal B=\pm\Ch$. The index of $\mathcal B-\lambda$ is constant on the interior of $\Delta$, which contains $0$ and no point of the essential spectrum, and vanishes outside $\Delta$; if $\Ch\neq0$ the essential spectrum is therefore all of $\partial\Delta$, since a proper closed subset would leave the interior and the exterior connected. $\square$
\begin{lemma}[realization]\label{lem:real}
Let $\mathcal B'$ on $\mathcal H_P$ have its numerical range in $\Delta$, with $\mathcal B'-\mathcal B$ compact. Then $\inf_W\nu_\infty(W)\le\ell(\mathcal B')$, the infimum being over number-conserving Gaussian unitaries on finitely many sites.
\end{lemma}
\noindent\emph{Proof.} (i) There are orthonormal $\eta_n\in\mathcal H_j$ with $\sum_n\|P\eta_n\|^2<\infty$: translate a unit vector of $(\idm-P)\mathcal H$ far into sector $j$ along a sparse sequence, apply $e_j$ and orthonormalize. The translates $\varphi_n$ lie in $(\idm-P)\mathcal H$ by periodicity; for a sparse enough sequence $\sum_n\|(\idm-e_j)\varphi_n\|^2<\infty$ and the Gram matrix of the $e_j\varphi_n$ is within $\tfrac12$ of the identity. As $Pe_j\varphi_n=-P(\idm-e_j)\varphi_n$, $\sum_n\|Pe_j\varphi_n\|^2<\infty$, and the symmetric orthonormalization preserves this, the product of a Hilbert--Schmidt operator and a bounded one being Hilbert--Schmidt. Let $\Pi_j$ project on their span. Then $\tilde V_j=(\idm-\Pi_j)V_j$ differs from $V_j$ by a Hilbert--Schmidt operator, and its range is orthogonal to the infinite-dimensional range of $\Pi_j$. Its polar isometry therefore extends to an isometry $Y_j:\mathcal H_P\to\mathcal H_j$ with $\tilde V_j=Y_j|\tilde V_j|$, and $|\tilde V_j|-E_j^{1/2}$ is compact. So $V_j-Y_jE_j^{1/2}$ is compact. (ii) Let $E_j'$ be given by \eqref{eq:junctionB} for $\mathcal B'$, and $V'=\sum_jY_jE_j'^{1/2}$. Then $V'$ is an isometry, $V'^\dagger gV'=\mathcal B'$, and $V'-V$ is compact. The projector $P'=V'V'^\dagger$ has $L(2P'-\idm)=\ell(\mathcal B')$ by Lemma~\ref{lem:loadB}. (iii) The operator $V'V^\dagger+(\idm-P')(\idm-P)$ differs from the identity by a compact operator. It maps $P\mathcal H$ unitarily onto $P'\mathcal H$, and $(\idm-P)\mathcal H$ into $(\idm-P')\mathcal H$ by $T_2=(\idm-P')(\idm-P)$, of index zero because the whole operator and its first block have index zero. As $T_2^\dagger T_2=(\idm-P)-(\idm-P)(P'-P)(\idm-P)$, the modulus of $T_2$ differs from the identity by a compact operator, and its polar part, corrected on a space of finite dimension, is a unitary that differs from $T_2$ by a compact operator. Replacing the second block by it gives a unitary $\mathsf W$ with $\mathsf W-\idm$ compact and $\mathsf WP\mathsf W^\dagger=P'$. (iv) The operators $\idm+1_r(\mathsf W-\idm)1_r$ converge to $\mathsf W$ in norm. Their polar unitaries act on the disc of radius $r$ and converge to $\mathsf W$, so the loads of the rotated states converge to $L(2P'-\idm)$ by \eqref{eq:twist}. $\square$
\begin{lemma}[models]\label{lem:models}
(a) If $N$ is normal with spectrum in $\partial\Delta$, then $\ell(N)=1$. (b) For every $\varepsilon>0$ there are operators $\mathcal B_\pm$ on a separable Hilbert space, with numerical range in $\Delta$, essentially normal with essential spectrum $\partial\Delta$, of index $\pm1$ and with $\ell(\mathcal B_\pm)\le\tfrac54+\varepsilon$.
\end{lemma}
\noindent\emph{Proof.} (a) By the spectral theorem $M_N(t)$ is a direct integral of matrices $[\tau_{ij}\sqrt{p_ip_j}]$ with $p$ a probability vector with a vanishing entry. For such a matrix the twist is a conjugation by a diagonal unitary, so $2M_N(t)-\idm$ is unitarily equivalent to the involution $2M_N(0)-\idm$. (b) \emph{A family over the disc.} Let ${\rm clip}(s)=\max[-1,\min(1,s)]$. For $|\zeta|\le1$ put $x=\tfrac14[1+3\,{\rm clip}(\sqrt2\,{\rm Re}\,\zeta)]\in[-\tfrac12,1]$, $d=\pi-\arccos\tfrac x{1+x}$, $\varphi=\pi+d\,{\rm clip}(\sqrt2\,{\rm Im}\,\zeta)$, $a=\sqrt{(1+x)/2}$, $b=\sqrt{(1-x)/2}$ and $w_0=(1,0)$, $w_1=(a,b)$, $w_2=(a,e^{i\varphi}b)$. Let $f_l=3^{-1/2}\sum_j\omega^{jl}|j\rangle$ and $V_\zeta=\sum_l(f_l\otimes w_l)\langle l|$, an isometry from $\mathbb C^3$ into $\mathbb C^3\otimes\mathbb C^2$, with sectors $e_j=|j\rangle\langle j|\otimes\idm$. As $gf_l=f_{l+1}$, \eqref{eq:twist} gives $\Theta(t)=\sum_m|f_m\rangle\langle f_m|\otimes\sum_lc_l(t+\tfrac{2\pi m}3)\,q_l$ with $q_l=2w_lw_l^\dagger-\idm=\mathbf r_l\cdot\sigma$. The unit vectors $\mathbf r_l$ have $\mathbf r_0\cdot\mathbf r_1=\mathbf r_0\cdot\mathbf r_2=x$ and $\mathbf r_1\cdot\mathbf r_2=y$ with $y=x^2+(1-x^2)\cos\varphi$, and $2x^2-1\le y\le x$ because $\cos\varphi\le\tfrac x{1+x}$. As $\sum_lc_l=\sum_lc_l^2=1$, $(\sum_lc_lq_l)^2=1+2(y-x)c_1c_2$, and $c_1c_2=\tfrac19(4\cos^2t-2\cos t-2)\ge-\tfrac14$. Hence
\begin{equation}
L(2V_\zeta V_\zeta^\dagger-\idm)^2=1+\tfrac12(x-y)\ \le\ 1+\tfrac12(1+x-2x^2)\ \le\ \tfrac{25}{16}.
\label{eq:model}
\end{equation}
For $|\zeta|=1$ one has $y=x$, because then $x=1$, or $x=-\tfrac12$ and $\varphi=\pi$, or $\cos\varphi=\tfrac x{1+x}$. Then $\Theta(t)^2=\idm$ for all $t$, so $\Upsilon^2=0=\Upsilon^{\dagger2}$ by \eqref{eq:fluxid}: the products $E_iE_jE_l$ of distinct factors vanish in both cyclic orders, and $\mathcal B_\zeta=V_\zeta^\dagger gV_\zeta$ is normal with spectrum in $\partial\Delta$, as in Lemma~\ref{lem:Binf}. Moreover $\mathcal B_\zeta=\sum_l\beta_l|l+1\rangle\langle l|$ with $\beta_0=\beta_2=a\ge\tfrac12$ and $\beta_1=a^2+b^2e^{-i\varphi}$. As $\zeta$ runs once around the unit circle, $\beta_1$ runs once around zero: it equals $1$ and $-\tfrac12$ where $x=1$ and $x=-\tfrac12$, and lies in the upper and lower half-planes on the two arcs in between. \emph{Quantization.} On $\ell^2(\mathbb N_0)$ let $S_n$ be the weighted shift $S_ne_m=\min(1,\tfrac{m+1}n)^{1/2}e_{m+1}$. Then $\|S_n\|_{\rm op}\le1$, $S_n-S_1$ has finite rank and $\|[S_n^\dagger,S_n]\|_{\rm op}=\tfrac1n$. Apply the formulas above to ${\rm Re}\,S_n$ and ${\rm Im}\,S_n$ by the continuous functional calculus: $x_n$, $d_n$, $a_n$, $b_n$ are functions of ${\rm Re}\,S_n$, and $\varphi_n=\pi+d_n^{1/2}\,{\rm clip}(\sqrt2\,{\rm Im}\,S_n)\,d_n^{1/2}$. The columns $(\idm,0)$, $(a_n,b_n)$, $(a_n,e^{i\varphi_n}b_n)$ are isometries from $\ell^2$ into $\ell^2\otimes\mathbb C^2$, and with them in place of $w_0,w_1,w_2$ one obtains an isometry $V_n$. The compression $\mathcal B_n=V_n^\dagger gV_n=\sum_l\beta_{l,n}\otimes|l+1\rangle\langle l|$, with $\beta_{0,n}=\beta_{2,n}=a_n$ and $\beta_{1,n}=a_n^2+b_ne^{-i\varphi_n}b_n$, has its numerical range in $\Delta$. \emph{Norm.} In the $C^*$-algebra of bounded sequences of operators modulo the sequences that tend to zero in norm, the class of $(S_n)$ is a normal element $\mathsf s$ of norm at most one, and the class of the twisted operators $(\Theta_n(t))$ is the continuous function $\zeta\mapsto\Theta_\zeta(t)$ of $\mathsf s$. By \eqref{eq:model}, $\limsup_n\|\Theta_n(t)\|_{\rm op}\le\tfrac54$ for each $t$, and by the Lipschitz bound below \eqref{eq:twist}, $\limsup_nL(2V_nV_n^\dagger-\idm)\le\tfrac54$. This load is $\ell(\mathcal B_n)$ by Lemma~\ref{lem:loadB}. \emph{Index.} Fix $n$. Modulo compact operators $S_n$ is the unilateral shift, whose image is unitary with spectrum the unit circle, and the image of every operator above is the corresponding function on $|\zeta|=1$ evaluated at it: each lies in the $C^*$-algebra generated by the shift and is a Toeplitz operator with that symbol, up to a compact operator. So $\mathcal B_n$ is essentially normal with essential spectrum in $\partial\Delta$, and its index is $2\,{\rm ind}\,a_n+{\rm ind}\,\beta_{1,n}=-1$, by the index theorem for Toeplitz operators with continuous symbol \cite{Douglas1998}. The essential spectrum is all of $\partial\Delta$ because the index is not zero. Replacing $S_n$ by $S_n^\dagger$ gives index $+1$. $\square$

\noindent\emph{Proof of the second statement of Theorem~\ref{thm:quant}.} By the Brown--Douglas--Fillmore theorem \cite{Brown1973,Davidson2010}, two essentially normal operators on separable Hilbert spaces of infinite dimension with the same essential spectrum and the same index function, $\lambda\mapsto{\rm ind}(\,\cdot-\lambda)$ off that spectrum, are unitarily equivalent modulo compact operators. Let $\mathcal B_0$ be a model operator with the essential spectrum and the index function of $\mathcal B$, and with numerical range in $\Delta$. There is then a unitary $U$ from $\mathcal H_P$ onto the space of the model such that $\mathcal B'=U^\dagger\mathcal B_0U$ differs from $\mathcal B$ by a compact operator; no property of $U$ is needed, since $\ell(\mathcal B')=\ell(\mathcal B_0)$, and Lemma~\ref{lem:real} gives $\inf_W\nu_\infty(W)\le\ell(\mathcal B_0)$. If $\Ch=0$, Lemma~\ref{lem:Binf} gives ${\rm ind}(\mathcal B-\lambda)=0$ off the essential spectrum. Take for $\mathcal B_0$ the diagonal normal operator whose eigenvalues, each of infinite multiplicity, are dense in the essential spectrum of $\mathcal B$: it has the same essential spectrum, its spectrum lies in $\partial\Delta$ and its index function vanishes. Lemma~\ref{lem:models}(a) gives $\inf_W\nu_\infty(W)\le1$, and $L\ge1$ always. If $\Ch\neq0$, the index $k$ of $\mathcal B$ is not zero, its essential spectrum is $\partial\Delta$ and its index function is $k$ inside $\Delta$ and $0$ outside (Lemma~\ref{lem:Binf}); the direct sum $\mathcal B_0$ of $|k|$ copies of $\mathcal B_+$ or of $\mathcal B_-$ has the same data. Lemma~\ref{lem:models}(b) gives $\inf_W\nu_\infty(W)\le\tfrac54+\varepsilon$ for every $\varepsilon>0$, and the first statement gives the reverse inequality, also for Gaussian unitaries that do not conserve the number. $\square$

\emph{Remarks.} (a) The infimum is over Gaussian unitaries on finitely many sites, which rotate the covariance; a non-Gaussian unitary can erase covariance (S9) and change the load. The proof gives existence, through the equivalence modulo compact operators; numerics indicate the sizes: for the Haldane model 12 sites bring discs of up to 1776 sites to $1.2505$, and 24 sites to $1.25016$ (Fig.~\ref{fig:haldane}, S4). (b) For superconductors the first statement holds, and the second is open: its proof uses number-conserving unitaries. Per period of the flux $3t$, the net number of eigenvalues of $\Theta(t)$ that cross zero is $\ChM$ (Lemma~\ref{lem:index}). The symmetry $\overline{\Theta(t)}=-\Theta(-t)$ of $\Theta=i\Gamma$ pairs the crossings at $t$ and $-t$, with equal directions, so for odd $\ChM$ an odd number of them sits at a fixed point of $t\to-t$ where $\Theta(t)$ is not an involution, such as $t=\pi$, where the twist is a sign. (c) For three modes, one per party, the states $|\psi_x\rangle=\bigl[\sqrt{(1+x)/2}+\sqrt{(1-x)/6}\,(c_1^\dagger c_2^\dagger+c_2^\dagger c_3^\dagger+c_1^\dagger c_3^\dagger)\bigr]|0\rangle$ interpolate between the vacuum ($x=1$) and $|\Pi\rangle$ of Eq.~\eqref{eq:dimer} ($x=-\tfrac12$), both of load one. Up to party-local Gaussian unitaries they are the diameter ${\rm Im}\,\zeta=0$ of the family of Lemma~\ref{lem:models}, so $\nus^2=1+\tfrac12(1+x-2x^2)$. The largest load, $\tfrac54$, is reached at $x=\tfrac14$, where $|\psi_x\rangle\propto|0\rangle+\tfrac{1+\sqrt5}2|\Pi\rangle$. (d) The unitaries $W$ are joint operations of the three parties, not LOSR, and the Gaussian-LOSR monotone $E$ can change under them. For $\ChM\neq0$ the theorem bounds $E$ on the whole orbit of the state: the overload of large discs exceeds $\tfrac14$ in every $W|\psi\rangle$. Hence no Gaussian unitary on finitely many sites maps a state whose discs are network states onto $|\psi\rangle$, its inverse being such a unitary. The infimum of $\nu_\infty$ is constant on the orbit: it is an invariant of these reversible operations and bounds the monotone $E$ from below along the orbit; whether it is itself monotone under LOSR is open. Local irreversible operations at the junction bring the load below $\tfrac54$. Discarding is LOSR: without the six sites of the central hexagon the Haldane discs of 396 and 1776 sites at $M=0$ have load $1.016$, against $1.295$. No operation on these six sites does better: it leaves the state of the other sites unchanged, whose load is a lower bound (Proposition~\ref{prop:mono}), and replacing the six sites by maximally mixed modes attains it. A unitary on a region keeps its correlations with the rest, which discarding cuts. (e) Every identity of this section was checked numerically on random involutions and on the family.

\end{document}